\documentclass[pra,aps,superscriptaddress,onecolumn,floatfix,notitlepage,longbibliography]{revtex4-2}

\usepackage{amsmath} \usepackage{amsfonts} \usepackage{amssymb} \usepackage{bm}
\usepackage{mathrsfs} \usepackage{graphicx} \usepackage{xcolor} \usepackage{xspace}
\usepackage{laussy}
\usepackage{enumitem}
\usepackage[colorlinks, linkcolor=magenta, citecolor=magenta, urlcolor=blue]{hyperref}
\hypersetup{pdftitle={Violation of classical inequalities in space (and time)},
  pdfauthor={Daniel E. Salazar and Fabrice P. Laussy}}
\usepackage{dsfont}
\makeatletter
\NewCommandCopy\csit@mathbb\mathbb
\DeclareRobustCommand{\mathbb}[1]{\ifx1#1\mathds{1}\else\csit@mathbb{#1}\fi}
\makeatother

\begin{document}

\title{Violation of classical inequalities in space (and time)}

\author{Daniel E. Salazar}
\author{Fabrice P.~Laussy}
\email{fabrice.laussy@gmail.com}
\affiliation{Instituto de Ciencia de Materiales de Madrid ICMM-CSIC, 28049 Madrid, Spain}

\date{\today}

\begin{abstract}
  We study the violation of Cauchy--Schwarz inequalities (CSI) and
  Bell inequalities (BI) for structured spatial fields, focusing on
  bimodal (Schmidt rank~2) interference of Laguerre- and
  Hermite-Gaussian beams. We provide sufficient and necessary
  conditions for their violation, relating the rates of change of
  amplitudes and phases of the fields, which compete for the CSI and
  cooperate for the BI. The violation cannot be read from the profile of
  the beam, but depends on how the photons are distributed between the
  modes. The photons must be entangled with each other, although this
  is not sufficient for the CSI: fields with the same intensity
  profile and the same first-order coherence can violate them strongly
  or not at all.  At the nodes of the modes, the spatial CSI reduce to the
  naked two-mode structure, which maximizes correlations, which thus
  get diluted by their spatial distribution. For the BI, the nodes are
  not special: space gives them other routes to their largest
  violation, and their landscapes reveal the coherence between
  localized pairs.  We provide various quantifiers for the amount
  and/or extent of violations and study both global and local
  structures. Strong constraints follow from the bimodal character:
  locally, CSI violation generically occurs in a cone of directions
  around each point, while the BI can be violated in all directions.
  Although CSI violation can occur almost everywhere with a uniform
  intensity, or everywhere and homogeneously, a field that is both
  uniform and homogeneous cannot violate them at all, in contrast to
  multimode fields. We also show how time and polarization enter this
  picture.
\end{abstract}

\maketitle

\vspace{-2\baselineskip}
{\small\tableofcontents}

\section{Introduction}
\label{sec:0HpDfR}
\subsection{General theory}
\label{sec:0fsIq}

For two bosonic modes~$a$ and~$b$ in second quantization, we always
have that
\begin{equation}
  \label{eq:0I8aJ}
  |\langle a^\dagger b\rangle|^2\le\langle a^\dagger a\rangle\,\langle b^\dagger b\rangle\,,
\end{equation}
i.e., the mutual (first-order) coherence $\langle a^\dagger b\rangle$
of the two modes cannot exceed, in modulus, the geometric mean of
their populations $\langle a^\dagger a\rangle$ and
$\langle b^\dagger b\rangle$. This follows from the Cauchy--Schwarz
inequality~\cite{steele_book04a} for the vectors
$a|\psi\rangle$ and $b|\psi\rangle$ of a Hilbert space.  The same
applies to intensities
\begin{equation}
  \label{eq:0HQeVR}
  \langle \ud{a}a\ud{b}b\rangle^2 \le \langle (\ud{a}a)^2\rangle\,\langle (\ud{b}b)^2\rangle\,,
\end{equation}
which is the Cauchy--Schwarz inequality for the two vectors
$n_a|\psi\rangle$ and $n_b|\psi\rangle$ with $n_a\equiv\ud{a}a$ and
$n_b\equiv\ud{b}b$. However, the intensity correlations measured by
photodetection should be normally ordered~\cite{glauber63b}: each
detection absorbs a photon, so that a second detection in the same
mode finds one photon less. The inequality to second order should
therefore read~\cite{reid86a,mandel_book95a}
\begin{equation}
  \label{eq:0Igmc}
  \langle a^\dagger a\,b^\dagger b\rangle^2\le\langle a^{\dagger 2}a^2\rangle\,\langle b^{\dagger 2}b^2\rangle\,,
\end{equation}
i.e.,
$\langle n_an_b\rangle^2\le\langle n_a(n_a-1)\rangle\,\langle
n_b(n_b-1)\rangle$, which is stricter than Eq.~(\ref{eq:0HQeVR}), with
the rhs being reduced by
$\langle n_a^2\rangle\langle n_b\rangle+\langle n_a\rangle\langle
n_b^2\rangle-\langle n_a\rangle\langle n_b\rangle$.  This is because
the pairs of photons detected in the same mode are always made of two
distinct photons, unlike $\langle n_a^2\rangle$
and~$\langle n_b^2\rangle$, each of which, as
$\langle n^2\rangle=\langle n(n-1)\rangle+\langle n\rangle$, also
includes each photon of its mode paired with itself---an unphysical
process at the quantum level since one photon cannot be detected
twice.  Mathematically, Eq.~(\ref{eq:0Igmc}) is not a Cauchy--Schwarz
inequality in a Hilbert space: it compares the norms of three
different vectors, $ab|\psi\rangle$, $a^2|\psi\rangle$ and
$b^2|\psi\rangle$, and not the inner product of two vectors with their
norms. Therefore, Eq.~(\ref{eq:0Igmc}) is not assured and can be
violated~\cite{reid86a}. One can indeed have quantum fields for which
the cross-correlation between intensities,
$\langle a^\dagger a\,b^\dagger b\rangle$, exceeds the geometric mean
of the local autocorrelations~$\langle a^{\dagger 2}a^2\rangle$ and
$\langle b^{\dagger 2}b^2\rangle$.  This means that pairs over two
modes from such fields can be more correlated than pairs local to
those modes.  For two photons, Eq.~(\ref{eq:0Igmc}) reads
$|\Psi^{(2)}_{ab}|^2\le|\Psi^{(2)}_{aa}|\,|\Psi^{(2)}_{bb}|$, in terms
of their amplitudes $\Psi^{(2)}_{aa}\equiv\langle0|a^2|\psi\rangle$,
$\Psi^{(2)}_{ab}\equiv\langle0|ab|\psi\rangle$ and
$\Psi^{(2)}_{bb}\equiv\langle0|b^2|\psi\rangle$. This would follow
from Cauchy--Schwarz if the matrix of these amplitudes were Hermitian
and positive semidefinite, as is that of the first-order correlators
in Eq.~(\ref{eq:0I8aJ}), but it is complex symmetric and the
inequality fails in general. Equation~(\ref{eq:0Igmc}) is nevertheless
called a Cauchy--Schwarz inequality~(CSI) because it becomes one for
classical intensities,
$\langle I_aI_b\rangle^2\le\langle I_a^2\rangle\,\langle
I_b^2\rangle$, as random variables rather than vectors in a Hilbert
space, and normally-ordered correlators are the moments of these
intensities for any state with a positive
Glauber~$P$~\cite{clauser74b,reid86a}.  Violation of Eq.~(\ref{eq:0Igmc}) is
thus a signature of nonclassicality, which is what makes it
significant. It is a popular criterion, in particular because it can
be expressed straightforwardly for the also popular Glauber
correlators~\cite{glauber63a}:
\begin{equation}
  \label{eq:0HEvOR} 
  \left[g^{(2)}_{ab}\right]^2 \le g^{(2)}_{aa}\, g^{(2)}_{bb}
\end{equation}
(when satisfied). For violation, it is a necessary condition that the
Glauber~$P$ function be not positive~\cite{reid86a}, but it is not
sufficient~\cite{vogel08a,miranowicz10a}, i.e., CSI violated $\implies$ no
positive $P$.  A violation also requires
\begin{equation}
  \label{eq:0HFxbR}
  g^{(2)}_{ab}>\min\!\left(g^{(2)}_{aa},g^{(2)}_{bb}\right)\,,
\end{equation}
since
$g^{(2)}_{aa}g^{(2)}_{bb}\ge[\min(g^{(2)}_{aa},g^{(2)}_{bb})]^2$: this
is a necessary condition for violation, not a bound that always holds
(two independent thermal modes have
$g^{(2)}_{ab}=1<2=g^{(2)}_{aa}=g^{(2)}_{bb}$).  As a particular
notable case, local antibunching violates CS: if one mode is
antibunched, e.g., $g^{(2)}_{aa}=0$, while
$\langle n_an_b\rangle\neq0$, then the rhs is zero and CSI are
automatically violated.  Conversely,
$g^{(2)}_{ab}>\max(g^{(2)}_{aa},g^{(2)}_{bb})$ is sufficient for a
violation. In the symmetric case $g^{(2)}_{aa}=g^{(2)}_{bb}$, the two
conditions coincide and the CSI reads simply
$g^{(2)}_{ab}\le g^{(2)}_{aa}$~\cite{kheruntsyan12a}: it is violated
as soon as the cross-correlation exceeds the autocorrelation. The
magnitude of the violation is bounded too: since Eq.~(\ref{eq:0HQeVR})
always holds and
$\langle n^2\rangle=\langle n(n-1)\rangle+\langle n\rangle$, the
ratio~$R$ of the two sides of Eq.~(\ref{eq:0Igmc})---the factor by
which it is violated---satisfies
\begin{equation}
  \label{eq:0HC6CR}
  R \;\le\; \left(1+\frac{1}{\langle n_a\rangle\, g^{(2)}_{aa}}\right)\left(1+\frac{1}{\langle n_b\rangle\, g^{(2)}_{bb}}\right),
\end{equation}
so that as both $\langle n_a\rangle g^{(2)}_{aa}$ and
$\langle n_b\rangle g^{(2)}_{bb}$ get large, $R\to1$ and the violation
disappears: one needs antibunching and/or low occupancy.

There are various ways in which the two-mode CSI can appear to reduce
to a single mode, starting with the degenerate case~$a=b$. Then, the
normal ordered $\langle\ud{a}\ud{b}ab\rangle$ reduces to the rhs of
Eq.~(\ref{eq:0Igmc}) and CSI are thus saturated, and, therefore, never
violated. One can also compare the fluctuations of one mode with
another one which is coherent, which thus serves as a reference, with
$g^{(2)}_{bb}=1$ and $g^{(2)}_{ab}=1$, so that Eq.~(\ref{eq:0HEvOR})
gives $\langle\ud{a}a\rangle^2\le\langle a^{\dagger 2}a^2\rangle$,
i.e.,
\begin{equation}
  \label{eq:0IZaO}
  1\le g^{(2)}_{aa}\,.
\end{equation}
The violation of Eq.~(\ref{eq:0IZaO}) is the celebrated
``antibunching''~\cite{paul82a,teich88a}. The same comparison can be
made with an internal reference, from the same mode probed at a remote
point of its internal structure, in the case of space and/or time: the
two points are then the same field at two positions or two times,
rather than two modes. In the expected case where distant points of
the same field nevertheless become uncorrelated, Eq.~(\ref{eq:0IZaO})
is recovered. This is often the case in time, since the correlations
of a stationary field eventually decay. In space, if considering few
modes as we shall do in the following, long-range correlations can
persist with distances, and the two-point CSI then probes the spatial
structure rather than the single-mode statistics. Regardless of its
single-mode reduction, CSI always compares two \emph{detection
  points}, and our earlier presentation makes it explicit by having
those two points be directly the two modes of the inequality. But the
detection could be considering two other points, not so directly
related or mapped to two modes, e.g., the position and/or time of the
detection, e.g., two points in spacetime. The nature of what defines
the two points---whether they differ by their mode, their position,
their time, their frequency---is a secondary point.  Writing out the
coordinates explicitly---taking time as an example---the CSI between
the two points reads, for stationary fields, for the same mode
reduction just discussed and for two modes:
\begin{subequations}
  \label{eq:0OI1Ll}
  \begin{align}
    g^{(2)}(\tau)&{}\le g^{(2)}(0)\,,\label{eq:0I8NV}\\
    [g^{(2)}_{ab}(\tau)]^2&\le g^{(2)}_{aa}(0)\,g^{(2)}_{bb}(0)\,,\label{eq:0ISHu}
  \end{align}
\end{subequations}
with
$g^{(2)}_{ab}(\tau)\equiv\langle\ud{a}(t)\ud{b}(t+\tau)b(t+\tau)a(t)\rangle/(\langle\ud{a}a\rangle\langle\ud{b}b\rangle)$
and $g^{(2)}(\tau)\equiv g^{(2)}_{aa}(\tau)$.
Equation~(\ref{eq:0ISHu}) is the general case, two modes at two times;
Eq.~(\ref{eq:0HEvOR}) is its case $\tau=0$, and Eq.~(\ref{eq:0I8NV})
its degenerate case $a=b$ (after taking the square root, since
$g^{(2)}\ge0$). The single-mode temporal CSI, Eq.~(\ref{eq:0I8NV}), is
saturated at $\tau=0$ and violated by the other meaning attributed to
antibunching: $g^{(2)}(\tau)>g^{(2)}(0)$. This other, equally common,
definition of antibunching~\cite{paul82a,teich88a} is not equivalent
to the violation of Eq.~(\ref{eq:0IZaO}),
$g^{(2)}(0)<1$~\cite{teich88a,zou90a}. As the correlations decay,
$g^{(2)}(\tau\to\infty)=1$ and it reduces to Eq.~(\ref{eq:0IZaO}), the
mode at a much later time playing the role of the independent
reference. The same structure holds in space, between positions
$\mathbf r_1$ and $\mathbf r_2$, and in general between two spacetime
points $x_1=(\mathbf r_1,t_1)$ and $x_2=(\mathbf r_2,t_2)$ of the
field,
\begin{equation}
  \label{eq:0IE0L}
  [G^{(2)}(x_1,x_2)]^2\le G^{(2)}(x_1,x_1)\,G^{(2)}(x_2,x_2)\,,
\end{equation}
saturated as $x_2\to x_1$: this is the form this work is ultimately
concerned with, and chiefly in space (we consider spacetime in
Section~\ref{sec:0HxdSR}). Neither position nor time is an additional
mode: they label the points, of which there are always two.

Regarding the limitations of CSI, they involve only the diagonal
elements $p(n_a,n_b)=\langle n_a n_b|\rho|n_a n_b\rangle$ and up to
its first two factorial moments (no phase, no quantum coherence,
etc.).  They thus provide only a partial account of the field's
quantum attributes. In particular, CSI violations are
mode-decomposition dependent, i.e., they depend on which basis one is
considering. For instance, $\left|1,1\right\rangle$ violates CSI
maximally, but through a beam splitter~(BS), it becomes
$\left(\left|20\right\rangle-\left|02\right\rangle\right)/\sqrt{2}$
which does not violate them. The same state, probed through different
modes, thus results in different CSI standing. In contrast, other
important inequalities that became the landmark of quantum weirdness,
namely, Bell inequalities~(BI)~\cite{bell64a}, combine measurements in
several such bases and thus also involve the coherence
$\langle a^{\dagger 2}b^2\rangle$ between both photons being in one
mode or in the other~\cite{reid86a}. They therefore usefully
complement the CSI picture, although neither implies the other in
general. For a pure pair, however, a violation of the CSI does imply
that the BI can also be violated, with suitable analyzers, while the
converse is not true (Sec.~\ref{sec:0nuXc}). This greater propensity
for violation of the BI comes from the fact that their
measurement requires extra degrees of freedom, which
define them: a Bell test compares at least two measurements for each
observer, and with a single one no BI can be violated, whatever the
state. Analyzers chosen to suit the source are thus part of the
test. They make the BI a property of the pair, more than of the
modes it is prepared in, whereas the CSI are a
property of the pair in these modes. Changing the two modes leaves the
largest violation of the BI unchanged but can change $R$ by orders of magnitude.  This
makes the older CSI the more demanding of the two and we shall
therefore give them more attention. A way out of such excessive
flexibility is to fix the configuration of angles over the entire
landscape, which is what we shall do in the following. Two additional
reasons make the CSI more interesting and appealing. First, they are
simpler to implement, relying only on the three coincidence rates of
Eq.~(\ref{eq:0Igmc}), whereas the BI need the two modes to be brought
to interfere, with a stable phase, and the pairs to be post-selected
with one photon per observer. Second, between nearby points, the CSI
are violated to second order in their separation and the BI to fourth
order only, and not at all with fixed analyzers
(Sec.~\ref{sec:0nuXc}).  Ironically, the BI predate the CSI as far as
violations are concerned (1964 with Bell~\cite{bell64a}, and 1972 in
the laboratory~\cite{freedman72a}, vs 1974 with
Clauser~\cite{clauser74b}).

We will focus on two underlying modes~$a$ and~$b$, although those have
a spatial structure and this is how we introduce space in the
description~\cite{arXiv_zubizarretacasalengua24a}. This allows us to
turn to correlations over the continuum of space, although we are
still dealing with two modes, as well as over the continuum of time,
because this is a free parameter in quantum theory. The rationale for
two modes is that this particular case is the simplest, remains of
fundamental interest and, more importantly, is also the one that
optimizes correlations~\cite{arXiv_karavelas26a}. In the context of
violation of classical inequalities, we follow the continuous mapping
of S\'anchez Mu\~{n}oz \emph{et al.}~\cite{sanchezmunoz14b} to study
landscapes of violations. For the BI, light from the two modes is sent
through two balanced beam splitters, one for each mode, so that each
observer (Alice and Bob) receives light from both. The two paths
received by each observer are then recombined on a beam splitter of
adjustable transmittance, as in two-particle
interferometry~\cite{horne89a,rarity90a}. The probability of obtaining
a given pair of outputs depends on the transmittances of the final
beam splitters. With their mixing angles $\vartheta_{\mathrm A}$
and~$\vartheta_{\mathrm B}$, and assigning $\pm1$ to the two outputs
of either analyzer, the observables of Ref.~\cite{sanchezmunoz14b}
read
\begin{equation}
  \label{eq:bell-observables}
  A_{\vartheta_{\mathrm A}}=\sigma_z\cos2\vartheta_{\mathrm A}+\sigma_x\sin2\vartheta_{\mathrm A}\,,\qquad
  B_{\vartheta_{\mathrm B}}=\sigma_z\cos2\vartheta_{\mathrm B}-\sigma_x\sin2\vartheta_{\mathrm B}\,,
\end{equation}
where $\sigma_z$ and~$\sigma_x$ are the Pauli matrices in the basis of
the two paths. For instance, $\vartheta_{\mathrm A}=0$ distinguishes
the two modes, while $\vartheta_{\mathrm A}=\pi/4$ distinguishes their
symmetric and antisymmetric combinations. The Bell correlator is
$E_{\mathrm B}(\vartheta_{\mathrm A},\vartheta_{\mathrm B})=\langle
A_{\vartheta_{\mathrm A}}\otimes B_{\vartheta_{\mathrm B}}\rangle$,
i.e., the difference of the probabilities of like and unlike outputs,
or $(C_{++}+C_{--}-C_{+-}-C_{-+})/(C_{++}+C_{--}+C_{+-}+C_{-+})$ in
terms of the four coincidence rates~$C$. The CHSH~\cite{clauser69a}
combination of four such correlators is
\begin{equation}
  \label{eq:bell-chsh}
 S=E_{\mathrm B}(\vartheta_{\mathrm A},\vartheta_{\mathrm B})-E_{\mathrm B}(\vartheta_{\mathrm A},\vartheta'_{\mathrm B})+E_{\mathrm B}(\vartheta'_{\mathrm A},\vartheta_{\mathrm B})+E_{\mathrm B}(\vartheta'_{\mathrm A},\vartheta'_{\mathrm B})\,,\qquad |S|\le2\,.
\end{equation}
The bound follows for local hidden variables since for each
realization of the variables either $B=B'$ or $B=-B'$, so that
$A(B-B')+A'(B+B')=\pm2$. Quantum mechanics allows $|S|$ up to
$2\sqrt2$. As in Ref.~\cite{sanchezmunoz14b},
we keep the settings
$(\vartheta_{\mathrm A},\vartheta'_{\mathrm A},\vartheta_{\mathrm
  B},\vartheta'_{\mathrm B})=(0,\pi/4,\pi/8,3\pi/8)$ throughout the
spatial landscapes. The corresponding Bell operator is
$\sqrt2(\sigma_z\otimes\sigma_z-\sigma_x\otimes\sigma_x)$, whose two
terms account for the imbalance of like and unlike paths and the
coherences between them, respectively.

In Secs.~\ref{sec:0InDT} and~\ref{sec:0IEEz}, we review earlier
violations in space and briefly describe the general multimode spatial
case.

\subsection{Violations in space or time}
\label{sec:0InDT}

Notwithstanding their limitations, CSI violations remain a popular
landmark of quantum phenomenology ever since their first demonstration
by Clauser~\cite{clauser74b}.  They have been thoroughly studied in a
variety of platforms ranging from cold atomic
gases~\cite{kuzmich03a,du08a} to natural~\cite{diedrich87a} and
artificial atoms (quantum dots)~\cite{peiris15a}, passing by matter
waves~\cite{kheruntsyan12a}, optomechanical
resonators~\cite{riedinger16a}, superconducting
qubits~\cite{bozyigit11a}, Josephson junctions~\cite{westig17a} and
sonic black holes~\cite{denova14a}, among others.  The temporal CSI of
light has been the most investigated one, providing evidence for the
nonclassical character of the optical field~\cite{loudon80a}, which
has not always been obvious~\cite{jaynes63a}. This is by violating a
CSI in the form of Eq.~(\ref{eq:0I8NV}) that Kimble \emph{et
  al.}~\cite{kimble77a} demonstrated the granularity of the light
field and pioneered the field of single-photon sources.  The two-mode
CSI, Eq.~(\ref{eq:0ISHu}), can be violated, e.g., by the time-ordered
photons of a cascade, whose cross-correlation peaks at the delay of
the cascade above the geometric mean of the autocorrelations. This is
the case of the sidebands of resonance fluorescence, as was observed
with atoms~\cite{aspect80a,schrama92a} and quantum
dots~\cite{ulhaq12a}. The biexciton--exciton
cascade~\cite{moreau01a,regelman01a}, also in quantum dots, is another
compelling mechanism~\cite{delvalle13a}. A more refined look at the
emission of resonance fluorescence shows that CSI violation is
stronger for virtual-state (so-called ``leapfrog'') assisted
processes~\cite{sanchezmunoz14b}, as was observed with a quantum dot,
with $R\approx60$~\cite{peiris15a}.

In space, where antibunching also
exists~\cite{leberrerousseau79a,kolobov99a}, almost all the activity
relates to biphotons generated by spontaneous parametric
down-conversion (SPDC) pairs. Besides this case, to which we return in
Sec.~\ref{sec:0IEEz}, few other precedents stand out. Kheruntsyan
\emph{et al.}~\cite{kheruntsyan12a} did observe CSI violations between
atoms scattered from two cold-atomic Bose--Einstein condensates~(BEC)
passing through each other, in which case they correlated atoms with
collinear or opposite (back-to-back) momenta in a halo around the BEC,
with distances as far as 6~cm.  In contrast to our two-mode theory, in
their case the inequality is \emph{multimode}, and they had to
integrate the atomic densities over various regions of (momentum)
space because auto and cross-correlations differ in width. The
``two-points'' of CSI then become ``two areas'', but as we said, what
constitutes the ``two'' entities matters little. The price is however
the feebleness of the violation, which they found in excess of unity
as $C\approx 1.08$ only when integrating over six hundred azimuthal
modes.  This was later improved in a subsequent
experiment~\cite{hodgman17a} by two orders of magnitude, relying
chiefly on the small occupation of modes, and thus releasing the
Eq.~(\ref{eq:0HC6CR}) constraint. In the opposite, macroscopic regime,
where this constraint leaves little room, a violation was nevertheless
observed with bright twin beams from four-wave
mixing~\cite{marino08a}.  For the BI, a similar treatment to that of
Sec.~\ref{sec:0fsIq}, for the orbital angular momentum (OAM), has been
made by Leach \emph{et al.}~\cite{leach09a} and applied to
imaging~\cite{jack09a,moreau19b}.

\subsection{SPDC biphoton violations}
\label{sec:0IEEz}

The main chapter of spatial CSI correlations has been written on the
specific problem of SPDC biphotons~\cite{monken98a,walborn10a}, which
has been actively developed in the early 2000s in particular from
Brazil~\cite{nogueira01a,nogueira02a,caetano03a,nogueira04a}. This
includes the two-photon interference of transverse
modes~\cite{walborn03a}, later realized with Laguerre-Gaussian
modes~\cite{nagali09a,karimi14a}.  With applications such as
imaging~\cite{defienne24a} in mind, much attention was given to the
homogeneity of the beam, e.g., to implement sub-shot-noise
imaging~\cite{brida10a} where homogeneity is a resource, while
structure is a distraction.  To do so, such sources are operated in
the high Schmidt number
$K\sim\left(\frac{\text{transverse extent of }\mathcal W}{\text{width
      of }\Phi}\right)^{2}$~\cite{law04a,edgar12a} (with $\mathcal W$
the transverse profile of the pump and $\Phi$ the phase-matching
function), up to hundreds, while the homogeneous case they strive for
requires the $K\to\infty$ limit.  In our case, we take the opposite
approach, characterizing the mode structures that maximize
nonclassicality: the low Schmidt rank case of two modes, where the
violation depends on \emph{where} the two detectors are. While these
experiments violate the CSI everywhere, we have spatially structured
violations.
At the two-photon level, in the thin-crystal limit, the Monken \emph{et al.}~\cite{monken98a} transfer theorem brings the pump profile $\mathcal W$, propagated to the detection plane~$Z$, at the \emph{mean} transverse coordinate:
\begin{equation}
  \label{eq:0HPhVR}
  \Psi^{(2)}(\mathbf r_1,\mathbf r_2)\propto\mathcal W\!\left(\frac{x_1+x_2}{2},\ \frac{y_1+y_2}{2},\ Z\right)\big(\mathbf H_1\mathbf V_2+\mathbf V_1\mathbf H_2\big)\,.
\end{equation}
The coincidence and local rates are then
\begin{equation}
  \label{eq:0HxOvR}
  G^{(2)}(\mathbf r_1,\mathbf r_2)=2\left|\mathcal W\!\left(\frac{x_1+x_2}{2},\frac{y_1+y_2}{2},Z\right)\right|^2,\qquad G^{(2)}(\mathbf r_i,\mathbf r_i)=2\left|\mathcal W(x_i,y_i,Z)\right|^2
\end{equation}
so that the ratio of the two sides of Eq.~(\ref{eq:0IE0L}) is
$R=|\mathcal W(\tfrac{\mathbf r_1+\mathbf r_2}{2})|^4/\big(|\mathcal
W(\mathbf r_1)|^2|\mathcal W(\mathbf r_2)|^2\big)$: the CSI are
violated wherever $\ln|\mathcal W|$ is concave between the two points,
which for a Gaussian pump is everywhere off the diagonal,
$R=e^{|\mathbf r_1-\mathbf r_2|^2/w^2}$, homogeneously (a function of
$\mathbf r_1-\mathbf r_2$ only) and with no other structure than the
pump's. Its diagonal,
$\Psi^{(2)}(\mathbf r,\mathbf r)\propto\mathcal W(\mathbf r)$, is the
pump image, whereas for a rank-2 beam it is $2\phi_a\phi_b$, vanishing
on the nodes of either mode, where $R$ diverges, which only
  recovers the naked two-mode structure (Sec.~\ref{sec:0Xuu0}).  The two-photon
wavefront is then processed to be transformed into:
\begin{equation}
  \label{eq:0HzR1R}
  \Psi^{(2)}(\mathbf r_1,\mathbf r_2)\propto\mathcal W\!\left(\frac{x_1+x_2}{2},\ \frac{y_1-y_2}{2},\ Z\right)\big(\mathbf H_1\mathbf V_2+(-1)^{\nu}\mathbf V_1\mathbf H_2\big)
\end{equation}
where $\nu=0$ for Caetano and Souto Ribeiro~\cite{caetano03a} but
becomes $\nu=1$ for Nogueira \emph{et al.}~\cite{nogueira04a}.  In
both cases, the authors have flipped the sign of one photon's $y$
coordinate (with a Dove prism and a beam splitter,
respectively). Depending on the parity of $\mathcal{W}$, this makes
the function odd (Nogueira) or even (Caetano), which is compensated by
the polarization, as the Bose symmetry constrains the amplitude under
the combined exchange
$(\mathbf r_1,\sigma_1)\leftrightarrow(\mathbf r_2,\sigma_2)$. So the
antisymmetry can come from the polarization and the spatial kernel is
then free to be antisymmetric with the state still perfectly
bosonic. Polarization can be swept out of the picture with
$G^{(2)}=\sum_{\sigma_1\sigma_2}|\Psi^{(2)}_{\sigma_1\sigma_2}|^2$. The
homogeneity is only along $y$, so this is only half-spatial:
\begin{equation}
  \label{eq:0HZyHR}
  G^{(2)}(\mathbf r_1,\mathbf r_2)=2\left|\mathcal W\!\left(\frac{x_1+x_2}{2},\frac{y_1-y_2}{2},Z\right)\right|^2,\qquad G^{(2)}(\mathbf r_i,\mathbf r_i)=2\left|\mathcal W(x_i,0,Z)\right|^2\,.
\end{equation}
Both now have that at the same (transverse) positions $y_1=y_2$, their
functions are identically zero. That is where their CSI
violations come from, and how it gets enforced everywhere, with no
spatial structure, since cross correlations will \emph{not} be zero.
Nogueira \emph{et al.}~\cite{nogueira04a} get this from their odd
spatial pump profile, obtained by their $\pi$ shift of half of a
Gaussian, turning it into an
  odd, $\mathrm{HG}_{01}$-like mode. Caetano and Souto
Ribeiro~\cite{caetano03a} achieve it by blocking the pump with a wire.
This is homogeneous in the sense that they can displace both detectors
together, and the result remains the same. In our case, the positions
of the detectors determine everything. What a rank-2 beam can and
cannot do in this respect---violate everywhere, with a uniform
intensity, or homogeneously---is the object of Sec.~\ref{sec:0H4PBR}.

\section{Two-Mode Spatial Inequalities}
\label{sec:0HjT6R}

\subsection{Cauchy--Schwarz inequalities}
\label{sec:0Xuu0}

Following Eq.~(\ref{eq:0IE0L}), for a pure two-photon state, where
$G^{(2)}(\mathbf r_i,\mathbf r_j)=|\Psi_{ij}|^2$ with
$\Psi_{ij}\equiv\Psi^{(2)}(\mathbf{r}_i,\mathbf{r}_j)$ the two-photon
amplitude between the detection points, the CSI violation in space
reads:
\begin{equation}
  \label{eq:0H0tzR}
  \lvert \Psi^{(2)}(\mathbf{r}_1,\mathbf{r}_2)\rvert^2 \;>\; \lvert \Psi^{(2)}(\mathbf{r}_1,\mathbf{r}_1)\rvert\,\lvert \Psi^{(2)}(\mathbf{r}_2,\mathbf{r}_2)\rvert\,,\quad\text{i.e.,}\quad\lvert\Psi_{12}\rvert^2>\lvert\Psi_{11}\Psi_{22}\rvert\,.
\end{equation}
A typical quantifier for the amount of violation is the ratio~$R$ of
the two sides of Eq.~(\ref{eq:0IE0L}), which then reads
\begin{equation}
  \label{eq:0I1yV}
  R\equiv\frac{\big[G^{(2)}(\mathbf{r}_1,\mathbf{r}_2)\big]^2}{G^{(2)}(\mathbf{r}_1,\mathbf{r}_1)\,G^{(2)}(\mathbf{r}_2,\mathbf{r}_2)}=\frac{\lvert\Psi_{12}\rvert^4}{\lvert\Psi_{11}\Psi_{22}\rvert^2}\,,
\end{equation}
which is one at saturation and exceeds one iff the CSI is violated. It
is the factor by which the inequality is
violated~\cite{srivathsan13a}. Sometimes, the square root is
used instead~\cite{kheruntsyan12a}.

If there is a single mode---or, equivalently, by Titulaer and
Glauber~\cite{titulaer66a}, if the field is first-order coherent---the
correlators factorize: with
$\hat\Psi(\mathbf{r})=\phi(\mathbf{r})\hat a$,
$G^{(2)}(\mathbf{r}_1,\mathbf{r}_2)=|\phi(\mathbf{r}_1)\phi(\mathbf{r}_2)|^2\langle\hat
a^{\dagger2}\hat a^2\rangle$, so that $R=1$ between any two points
where $G^{(2)}\neq0$ and the CSI are saturated everywhere, whatever
the state: spatial CS is a witness of the mode structure, not of the
state alone.  The simplest nontrivial case is that of two modes, to
which we now devote our attention. It is also the richest one, e.g.,
it makes the azimuthal Hanbury Brown--Twiss effect display nonlocal
correlations~\cite{arXiv_karavelas26a} that are quickly lost for broad
(multimode) spectra~\cite{maganaloaiza16a}.  Let us thus consider
$\hat\Psi(\mathbf{r})=\sum_{m=1}^{K}\phi_m(\mathbf{r})\hat a_m$ with
$K=2$, two modes, i.e.:
\begin{equation}
  \label{eq:0H87VR}
  \hat\Psi(\mathbf{r})\equiv\phi_a(\mathbf{r})\hat a+\phi_b(\mathbf{r})\hat b. 
\end{equation}
Note that where one mode vanishes, the field reduces to the other
mode. Namely, at a node of~$\phi_a$,
$\hat\Psi(\mathbf r_1)=\phi_b(\mathbf r_1)\hat b$, and at a node
of~$\phi_b$, $\hat\Psi(\mathbf r_2)=\phi_a(\mathbf r_2)\hat a$. Two
detectors on nodes of different modes thus directly measure the modes
themselves: every correlator of the field at these two points, of any
order and for any state, is that of the modes, up to some factors of
$\phi_b(\mathbf r_1)$ and~$\phi_a(\mathbf r_2)$, which furthermore
cancel in normalized quantities, so that the spatial CSI between such
cross-nodal points reduce to those of the two modes,
$R=\langle\hat a^\dagger\hat a\hat b^\dagger\hat
b\rangle^2/(\langle\hat a^{\dagger2}\hat a^2\rangle\langle\hat
b^{\dagger2}\hat b^2\rangle)$, whatever the profiles. This naked
two-mode structure is the opposite extreme of the single mode above,
where the state did not matter: here the profiles do not.  In the
general case, on the other hand, both modes contribute at each point
and their amplitudes interfere: for
$\left|\psi\right\rangle=\left|1_a,1_b\right\rangle$,
  \begin{subequations} \label{eq:SunAug2020212PMCEST2026} \begin{align}
    \Psi^{(2)}(\mathbf{r}_1,\mathbf{r}_2)&=\left\langle0\right|\hat\Psi(\mathbf{r}_2)\hat\Psi(\mathbf{r}_1)\left|1_a,1_b\right\rangle\\
                                         &=\left\langle0\right|\big(\phi_a(\mathbf{r}_{2})\hat
                                           a+\phi_b(\mathbf{r}_{2})\hat
                                           b\big)\big(\phi_a(\mathbf{r}_{1})\hat
                                           a+\phi_b(\mathbf{r}_{1})\hat b\big)\left|1_a,1_b\right\rangle\\
                                         &=\phi_a(\mathbf{r}_1)\phi_b(\mathbf{r}_2)+\phi_b(\mathbf{r}_1)\phi_a(\mathbf{r}_2) \end{align} \end{subequations}
and, in particular,
$\Psi^{(2)}(\mathbf{r}_i,\mathbf{r}_i)=2\phi_a(\mathbf{r}_i)\phi_b(\mathbf{r}_i)$. Introducing
the notation
\begin{equation} \label{eq:SunAug2020558PMCEST2026}
  \alpha_i\equiv\phi_a(\mathbf{r}_i)\quad\text{and}\quad
  \beta_i\equiv\phi_b(\mathbf{r}_i) \end{equation}
we thus have
$\Psi^{(2)}(\mathbf{r}_1,\mathbf{r}_2)=\alpha_1\beta_2+\alpha_2\beta_1$
and $\Psi^{(2)}(\mathbf{r}_i,\mathbf{r}_i)=2\alpha_i\beta_i$.  The
modulus square gives us the $G^{(2)}$:
\begin{equation}
  \label{eq:0HICBR}
  G^{(2)}(\mathbf{r}_1,\mathbf{r}_2)=|\alpha_1\beta_2+\alpha_2\beta_1|^2,\qquad G^{(2)}(\mathbf{r}_i,\mathbf{r}_i)=4|\alpha_i\beta_i|^2\,.
\end{equation}
The classical bound is $[G^{(2)}_{12}]^2\le G^{(2)}_{11}G^{(2)}_{22}$,
so violation reads
$|\alpha_1\beta_2+\alpha_2\beta_1|^4>16\,|\alpha_1\beta_1|^2|\alpha_2\beta_2|^2$,
or, taking the square root:
\begin{equation}
  \label{eq:0HUBnR}
  |\alpha_1\beta_2+\alpha_2\beta_1|^2>4\,|\alpha_1\beta_1\alpha_2\beta_2|.
\end{equation}
Now, let us call $p\equiv \alpha_1\beta_2$ and
$q\equiv \alpha_2\beta_1$ the amplitudes for pair delocalization. The
rhs above is the product $pq=\alpha_1\beta_1\alpha_2\beta_2$, so CSI
violation in terms of pair amplitudes reads $|p+q|^2>4|pq|$, better
written as
\begin{equation}
  \label{eq:0Hhb9R}
\big|\tfrac{p+q}{2}\big|>\sqrt{|pq|}\,,
\end{equation}
i.e., violation occurs when the arithmetic mean (modulus) of the two
pair-delocalization amplitudes exceeds their geometric mean
(modulus). This inequality---of the arithmetic and geometric
means---always holds for distinct positive real numbers. Cauchy obtained it from
  the same identity as his own
inequality~\cite{kichenassamy20a}, which would evolve, with Bunyakovsky
and Schwarz, into the general version whose classical form quantum mechanics so
nonchalantly violates.  Let us assume $|q|\neq0$ (not being at a node
of the field), so that we can divide by $|q|^2$, and calling
\begin{equation}
  \label{eq:0IfGJ}
 t\equiv
 p/q=\frac{\alpha_1\beta_2}{\alpha_2\beta_1}=\frac{\phi_a(\mathbf{r}_1)\phi_b(\mathbf{r}_2)}{\phi_a(\mathbf{r}_2)\phi_b(\mathbf{r}_1)}\,,
\end{equation}
CSI violations are now equivalent to
\begin{equation}
  \label{eq:0HmWSR}
  |1+t|^2>4|t|.
\end{equation}
The parameter $t$ is complex. Writing it as $t=|t|e^{i\theta_t}$ 
\begin{equation}
  \label{eq:0HijeR}
  |1+t|^2=(1+|t|\cos\theta_t)^2+(|t|\sin\theta_t)^2=1+|t|^2+2|t|\cos\theta_t\,.
\end{equation}
By completion of the square with $-4|t|$ and using
$1-\cos\theta_t=2\sin^2(\theta_t/2)$, we have
$|1+t|^2-4|t|=(1-|t|)^2-4|t|\sin^2(\theta_t/2)$ and thus the CSI
criterion becomes:
\begin{equation}
  \label{eq:0HyQiR}
  (1-|t|)^2>4|t|\sin^2(\theta_t/2)\,.
\end{equation}
Writing the modes in polar form,
$\phi_a(\mathbf{r})=|\phi_a(\mathbf{r})|\exp\big(i\theta_a(\mathbf{r})\big)$
and likewise
for~$\phi_b$, we can then express
$|t|=\frac{|\phi_b(\mathbf{r}_2)/\phi_a(\mathbf{r}_2)|}{|\phi_b(\mathbf{r}_1)/\phi_a(\mathbf{r}_1)|}$
and $\arg
t=\big[\theta_b(\mathbf{r}_2)-\theta_a(\mathbf{r}_2)\big]-\big[\theta_b(\mathbf{r}_1)-\theta_a(\mathbf{r}_1)\big]$.
Introducing
\begin{equation}
  \label{eq:0HdwGR}
  \Lambda(\mathbf{r})\equiv\ln\big|\phi_b(\mathbf{r})/\phi_a(\mathbf{r})\big|\quad\text{and}\quad \varphi(\mathbf{r})\equiv\theta_b(\mathbf{r})-\theta_a(\mathbf{r})\,,
\end{equation}
with $\Delta$ the variations of the quantities from point
$\mathbf{r}_1$ to $\mathbf{r}_2$, we then have
\begin{equation}
  \label{eq:0He1NR}
  \ln|t|=\Delta\Lambda\,,\quad \arg t=\Delta\varphi
\end{equation}
so that, dividing Eq.~(\ref{eq:0HyQiR}) by $|t|\neq0$ and using $|t|+|t|^{-1}-2=2\cosh\Delta\Lambda-2=4\sinh^2(\Delta\Lambda/2)$, the CSI violation reads:
\begin{equation}
  \label{eq:0Ha0bR}
  \sinh^2\!\big(\tfrac{\Delta\Lambda}{2}\big)>\sin^2\!\big(\tfrac{\Delta\varphi}{2}\big)\,.
\end{equation}
This admits other formulations: with
$\sinh^2(u/2)=\tfrac12(\cosh u-1)$, $\sin^2(v/2)=\tfrac12(1-\cos v)$
and $|\cosh(x+iy)|^2=\cosh^2x-\sin^2y$, two additional equivalent
forms are
\begin{equation}
  \label{eq:0IoQZ}
  \text{CSI violated}\iff
  \cosh\Delta\Lambda+\cos\Delta\varphi>2\quad\Longleftrightarrow\quad\big|\cosh(\zeta/2)\big|>1\,,
\end{equation}
where $\zeta\equiv\ln t=\Delta\Lambda+i\,\Delta\varphi$ is the
variation, from $\mathbf{r}_1$ to $\mathbf{r}_2$, of the complex
log-ratio $\ln\big(\phi_b(\mathbf{r})/\phi_a(\mathbf{r})\big)$ of the
modes. The boundary of violation is then explicit,
$|\Delta\Lambda|=\operatorname{arccosh}(2-\cos\Delta\varphi)$, running
from $0$ at $\Delta\varphi=0$ to $\ln(3+2\sqrt2)$ at
$\Delta\varphi=\pi$. Since $\cosh(\zeta/2)=(1+t)/(2\sqrt t)$, the
second form is Eq.~(\ref{eq:0Hhb9R}) again, and the violation ratio
takes the compact form
\begin{equation}
  \label{eq:0IirY}
  R=\lvert\cosh(\zeta/2)\rvert^4=\Big(\frac{\cosh\Delta\Lambda+\cos\Delta\varphi}{2}\Big)^{2}\,,
\end{equation}
so that Eq.~(\ref{eq:0IoQZ}) is also equivalent to
$R>1$: the violation ratio is the squared mean of a hyperbolic cosine
of the amplitude contrast, never below one, and of a trigonometric
cosine of the phase change, never above one.

It might be of interest to notice how the violation ratio compares the
two-fermion amplitude of the pair,
$\Psi^-_{12}\equiv\alpha_1\beta_2-\alpha_2\beta_1=p-q$, to the bosonic
one,
$\Psi_{12}=p+q$. Since
\begin{equation}
  \label{eq:0XVVG}
  \Psi_{11}\Psi_{22}-\Psi_{12}^2=4pq-(p+q)^2=-(p-q)^2=-\big(\Psi^-_{12}\big)^2\,,
\end{equation}
then $R^{-1/2}=|1-\xi^2|$ with
$\xi\equiv\Psi^-_{12}/\Psi_{12}=(t-1)/(t+1)=\tanh(\zeta/2)$ the
fermionic-to-bosonic amplitude ratio, so that
$1-\xi^2=\operatorname{sech}^2(\zeta/2)$ and this is
Eq.~(\ref{eq:0IirY}) again. The condition for violation is for
the square of this ratio, $\xi^2$, to lie inside
the disk with center one and radius one.   For real amplitudes, the CSI are
violated iff $0<|\xi|<\sqrt2$. Therefore violation is \emph{not}
driven by the fermionic amplitude. Since
$1-\xi^2=\Psi_{11}\Psi_{22}/\Psi_{12}^2$, the distance of $\xi^2$ from
unity measures the same-point coincidence amplitudes against the cross
one. The pair can give one click at each point in two ways: the photon
of mode~$a$ at $\mathbf{r}_1$ and that of mode~$b$ at $\mathbf{r}_2$,
with amplitude~$p$, or the other way round, with amplitude~$q$, as
measured by the pair-delocalization amplitudes. The detectors cannot
tell these apart, so the two amplitudes interfere, adding for bosons,
$\Psi_{12}=p+q$, and subtracting for fermions, $\Psi^-_{12}=p-q$. The
violation is largest, $R\to\infty$, at $\xi^2=1$, i.e., $pq=0$, when
one of the two ways is closed. This happens only when one of the
detectors sits on a node of one of the modes, e.g.,
$\phi_b(\mathbf{r}_1)=0$, so that $q=0$. A click there can only come
from the other mode: there is no exchange interference,
$\Psi^-_{12}=\pm\Psi_{12}$, and bosons and fermions cannot be told
apart; with one photon per mode, that detector never records two
photons, while the cross coincidences remain. Exchange interference,
of either sign, brings the inequality back. Fully constructive, $p=q$
and $\xi=0$, the two points see the modes in the same proportion, as
with a single mode, and the CSI are saturated. Fully destructive, it
depletes the cross coincidence $\Psi_{12}=p+q$ itself, down to
$\Psi_{12}=0$ and $R=0$ for $p=-q$, a spatial counterpart of the
Hong--Ou--Mandel dip. For real amplitudes, $0<\xi^2<1$ is $pq>0$,
condition~\ref{it:0I02W}, and $1<\xi^2<2$ is $pq<0$,
condition~\ref{it:0IVdF}, whose bound $\xi^2=2$, i.e.,
$t=-(3\pm2\sqrt2)$, is the threshold of Eq.~(\ref{eq:0HtztR}). This
differs from the biphotons of
Sec.~\ref{sec:0IEEz}~\cite{nogueira04a,caetano03a}, whose measured
spatial amplitude vanishes at equal transverse positions---by its
antisymmetry for Nogueira \emph{et al.}, the polarization carrying the
symmetry, and by the shadow of the wire for Caetano and Souto Ribeiro,
whose amplitude is symmetric---so that $\Psi_{ii}=0$ at every point
and the CSI are violated everywhere: here the measured amplitude is
always the bosonic one, $\Psi^-_{12}$ being only the amplitude that
two fermions would have in the same modes.

Arguably the most physical reading is from Eq.~(\ref{eq:0Ha0bR}),
which is the form we shall use.  CSI violation occurs when the change
in the log of the ratio of the field amplitudes
$\ln|\phi_b(\mathbf{r})/\phi_a(\mathbf{r})|$ is larger, in absolute
value, than the change of the phase difference of the fields. If those
changes are very small (e.g., because points are very close), and say
that at $\mathbf{r}_1$, the two fields $\phi_a$ and
$\phi_b$ are equal (same amplitude and same phase), then if at a
neighboring point
$\mathbf{r}_2$, their
$\big|\ln|\phi_b(\mathbf{r}_2)/\phi_a(\mathbf{r}_2)|\big|$ is larger
than their relative phase
$|\theta_b(\mathbf{r}_2)-\theta_a(\mathbf{r}_2)|$, then CSI are
violated.  Since the amplitude contrast
$\Delta\Lambda$ enters through a hyperbolic function, unbounded, while
the phase difference
$\Delta\varphi$ enters through a trigonometric one, bounded by one,
then the former always works towards the violation while the latter
can only oppose it, and only up to a point. It is a necessary and
sufficient condition. Since $\sinh^2(x/2)>x^2/4$ for
$x\neq0$ and $\sin^2(y/2)\leq y^2/4$ for all
$y$, the simpler condition
\begin{equation}
  \label{eq:0HFjlR}
  |\Delta\Lambda|>|\Delta\varphi|
\end{equation}
implies Eq.~(\ref{eq:0Ha0bR}): it is sufficient for CSI violation
between the two points, whatever the departures, and for small ones,
$|\Delta\Lambda|\ll1$ and $|\Delta\varphi|\ll1$, where both sides
reduce to their quadratic approximations, it is also necessary to
leading order.

Equation~(\ref{eq:0Ha0bR}) has strong conclusions: 
\begin{enumerate}[label=C\arabic*]
\item If $|\phi_b|\propto|\phi_a|$, then its lhs is zero and CSI are
  never violated. This is the case of LG $\pm\ell$ beams.\label{it:0Ifi0}
\item If the fields have the same phase at the two points—in
  particular if they are real-valued and with the same sign—CSI are
  violated everywhere their amplitude differs.\label{it:0I02W}
\item If the fields are real and of opposite sign at the two points,
  then its rhs is 1 and amplitudes must differ
  accordingly.\label{it:0IVdF}
\item In the general case, with non-constant amplitudes and with
  fields having a phase—which phase fights against CSI violations—the
  fact that distances go through the hyperbolic form and phase not,
  means that CSI violation is guaranteed for $|\sinh(\Delta\Lambda/2)|>1$,
  i.e.,
  \begin{equation}
    \label{eq:0HtztR}
    |\Delta\Lambda|>2\ln(1+\sqrt2)\approx1.76\,,
  \end{equation}
  so, if the ratio of the two mode amplitudes,
  $|\phi_b/\phi_a|$,\label{it:0WZnM} changes by more than a factor
  $(1+\sqrt2)^2\approx5.83$ (or by less than its reciprocal) from one
  point to the other, CSI are violated between them whatever the
  phases.
\end{enumerate}
There are various ways to derive those results. For instance,
\ref{it:0Ifi0} follows from the fact that, if the two modes have the
same spatial profile,
$|\phi_a(\mathbf{r})/\phi_b(\mathbf{r})|=\mathrm{const}$, then
$|t|=1$.  Since $|1+t|^2\le(1+|t|)^2$, which is~$4$ for $|t|=1$, and
thus $4|t|=4$, the violation \emph{never} occurs. The violation is
possible for $|t|\neq1$. The condition~\ref{it:0WZnM} is the worst
case $\Delta\varphi=\pi$ of~\ref{it:0IVdF}, and any other phase change
needs less amplitude contrast,
$|\Delta\Lambda|>\operatorname{arccosh}(2-\cos\Delta\varphi)$, down to
none for $\Delta\varphi=0$ (condition~\ref{it:0I02W}).

\subsection{Bell inequalities}
\label{sec:0nuXc}

The other way of interrogating the spatial correlations of the pair is
by testing the BI. While the CSI compare the rate of pair
delocalization to that of pair localization, the BI require
measurements in different bases~\cite{reid86a}. We apply the test of
Sec.~\ref{sec:0fsIq} with the two windows of detection now in space
rather than in frequency: the light shared between the two observers
is that collected coherently at the two points $\mathbf r_1$
and~$\mathbf r_2$.  Thus, the points of collection are kept fixed when
changing the measurement basis. This is to be distinguished from a
measurement in the original mode basis, $\phi_a$ and~$\phi_b$, as in
the projections onto superpositions of OAM modes of
Refs.~\cite{mair01a,leach09a,jack09a}.

For equal, narrow collection windows and with the propagation phases
compensated, the Fock pair, conditioned on one photon per observer,
reads
\begin{equation}
  \label{eq:bell-pair}
  \ket{\psi}_{\mathrm{AB}}=
  \frac{\Psi_{11}\ket{\mathbf r_1,\mathbf r_1}_{\mathrm{AB}}+\Psi_{12}(\ket{\mathbf r_1,\mathbf r_2}_{\mathrm{AB}}+\ket{\mathbf r_2,\mathbf r_1}_{\mathrm{AB}})+\Psi_{22}\ket{\mathbf r_2,\mathbf r_2}_{\mathrm{AB}}}{\sqrt{\mathcal N}}\,,\qquad
  \mathcal N=|\Psi_{11}|^2+|\Psi_{22}|^2+2|\Psi_{12}|^2\,.
\end{equation}
Here the kets label the point of collection of the photon received by
each observer. We assume equal collection factors and coherent
propagation to the two analyzers. The expectation value of the Bell
operator of Sec.~\ref{sec:0fsIq} in Eq.~(\ref{eq:bell-pair}) gives the
spatial counterpart of Eq.~(17) of Ref.~\cite{sanchezmunoz14b},
\begin{equation}
  \label{eq:bell-spatial}
  |S|=\sqrt2\,\frac{\big|\,|\Psi_{11}-\Psi_{22}|^2-4|\Psi_{12}|^2\,\big|}{|\Psi_{11}|^2+|\Psi_{22}|^2+2|\Psi_{12}|^2}\,.
\end{equation}
The notable difference with $R$, Eq.~(\ref{eq:0I1yV}), is the interference
of the two amplitudes for pair localization, through the term
$\operatorname{Re}(\Psi_{11}^*\Psi_{22})$. There need not be any pair
delocalization to violate the BI: for $\Psi_{12}=0$ and
$\Psi_{11}=-\Psi_{22}\ne0$ the violation is largest, $|S|=2\sqrt2$,
although $R=0$. At points where $\mathcal N=0$ the normalized Bell
correlator is undefined, since no pair is collected.

There is also a distinction between whether a pair can violate the BI
and whether it does so with a given choice of analyzers. For the pure
state~(\ref{eq:bell-pair}), its two Schmidt coefficients give a maximum
CHSH value~\cite{gisin91a}, over all local projective measurements, of
\begin{equation}
  \label{eq:bell-max}
  |S|_{\max}=2\sqrt{1+\frac{4|\Psi_{11}\Psi_{22}-\Psi_{12}^2|^2}{\mathcal N^2}}
  =2\sqrt{1+\frac{4|p-q|^4}{\mathcal N^2}}\,.
\end{equation}
Indeed, for a state with normalized Schmidt coefficients $s_1,s_2$,
the two largest squared singular values of the Pauli correlation
tensor are $1$ and~$4s_1^2s_2^2$, and here $s_1s_2=|p-q|^2/\mathcal N$
since $\Psi_{11}\Psi_{22}=4pq$. The entanglement of the collected pair
is thus controlled by the fermionic amplitude~$p-q$, while $p+q$
enters the cross coincidences. In particular, since $R>1$ requires
$p\ne q$, wherever the CSI are violated, the BI could be violated with
suitable settings.  The BI can be written in terms of the same
  contrasts as the CSI, together with those of the product of the
  modes instead of their ratio,
\begin{equation}
  \label{eq:0nk1q}
  \Lambda_+(\mathbf{r})\equiv\ln\big|\phi_a(\mathbf{r})\phi_b(\mathbf{r})\big|\quad\text{and}\quad \varphi_+(\mathbf{r})\equiv\theta_a(\mathbf{r})+\theta_b(\mathbf{r})\,,
\end{equation}
so that $\Psi_{22}/\Psi_{11}=e^{\Delta\Lambda_++i\Delta\varphi_+}$. Since $|p\pm q|^2=2|pq|(\cosh\Delta\Lambda\pm\cos\Delta\varphi)$ and $|\Psi_{11}|^2+|\Psi_{22}|^2=8|pq|\cosh\Delta\Lambda_+$, Eqs.~(\ref{eq:bell-max}) and~(\ref{eq:bell-spatial}) become
\begin{equation}
  \label{eq:0naZS}
  |S|_{\max}=2\sqrt{1+\left[\frac{\cosh\Delta\Lambda-\cos\Delta\varphi}{2\,(\cosh\Delta\Lambda_++\sqrt R)}\right]^2}
\end{equation}
and
\begin{equation}
  \label{eq:0nYqP}
  |S|=\sqrt2\,\frac{\big|\cosh\Delta\Lambda_+-\cos\Delta\varphi_+-2\sqrt R\big|}{\cosh\Delta\Lambda_++\sqrt R}\,,
\end{equation}
with $\sqrt R=(\cosh\Delta\Lambda+\cos\Delta\varphi)/2$ from
Eq.~(\ref{eq:0IirY}). The phase enters Eq.~(\ref{eq:0naZS}) with the
opposite sign to Eq.~(\ref{eq:0IirY}): it opposes the violation of the
CSI, while for the BI both contrasts work towards it, and either one
suffices. The imbalance~$\Delta\Lambda_+$ of the two amplitudes for
pair localization, which the CSI ignore, can only
reduce~$|S|_{\max}$. Between nearby points,
$|S|_{\max}-2\approx(\Delta\Lambda^2+\Delta\varphi^2)^2/64$, so that
the BI can be violated in every direction but to fourth order only in
the separation, whereas
$R-1\approx(\Delta\Lambda^2-\Delta\varphi^2)/2$ is of second
order. With the fixed settings, on the other hand, $|S|\to\sqrt2$ as
the two points merge, the collected pair becoming a product state, so
that the BI are then not violated between nearby points in any
direction.  The landscapes below are for the fixed settings of
Eq.~(\ref{eq:bell-spatial}). With these, a violation of the CSI need
not come with one of the BI, and, in fact, in most of the landscapes
it does not. The maximum of Eq.~(\ref{eq:bell-max}) requires
measurements adapted to the pair collected at each pair of points: not
only the transmittances of the two analyzers but also a phase between
their two paths, the observables of Eq.~(\ref{eq:bell-observables})
alone not being enough. The CSI between two points leave no such
freedom, which for the BI is part of the test itself
(Sec.~\ref{sec:0fsIq}). Of course, if such a freedom were granted,
e.g., by recombining the two points in the same way, CSI could also be
violated and without bound, the underlying ``resource'' being
ultimately the entangled pair.  For the fixed choice of angles, we
follow again Ref.~\cite{sanchezmunoz14b}. While this choice is not the
one that maximizes the extent of BI violation, it is the one with the
best angles at the nodes, where the CSI violation is the largest, and
the gain in coverage of the maps of Figs.~\ref{fig:0YC13}
and~\ref{fig:0Hk2qR} remains moderate anyway (from $\approx5\%$ to
$\approx8\%$ or~$\approx9\%$ for the LG$_1$, LG$_{\pm2}$ vortices and
from $\approx 24\%$ to~$\approx 27\%$ for HG beams, in both cases
always well below the extent of CSI violation, at~$53\%$ and $69\%$ of the area of these maps,
respectively). Therefore, although the BI can be
violated almost everywhere, under the natural constraint of such a fixed
configuration of the analyzers, they become instead much more difficult
to violate than their CSI counterpart.  Note also that for
Ref.~\cite{sanchezmunoz14b} too, one could increase the extent of BI
violations by adapting the analyzers, although violations might not be
guaranteed everywhere as this follows from having a pure pair, such as
our Fock pair, which is not guaranteed from a dynamical source.

Bell-type nonlocal behavior has also been imaged~\cite{moreau19b}. We
address the two inequalities together for the vortex and dipole pairs
that follow (Secs.~\ref{sec:0HXsbR} and~\ref{sec:0H0FGR}), and return
to the CSI alone for other states.

\subsection{Vortex pairs}
\label{sec:0HXsbR}

We now turn to particular geometries, starting with
vortices~\cite{allen92a}, which have pioneered the interest in
multiphoton spatial correlations of bimodal structured
beams~\cite{arXiv_zubizarretacasalengua24a}, starting with the
discovery of azimuthal bunching, i.e., bosons do not favor clustering
at the same position, but distribute themselves around the rim of the
donut they form. Since this feature of the intensity is ruled by the
phase, the question of their abiding by Cauchy--Schwarz inequalities
is a central one.  For vortex pairs
$\mathrm{LG}_\ell=\sqrt{2/(\pi|\ell|!)}\,(\sqrt2\,r/w)^{|\ell|}e^{i\ell\theta}e^{-r^2/w^2}/w$
with the same~$|\ell|$, however, since their moduli are the same,
$|\phi_a|=|\phi_b|$, there is \emph{never} violation, as follows from
condition~\ref{it:0Ifi0} above.

\begin{figure}[htbp]
  \centering
  \includegraphics[width=3.375in,height=.70\textheight,keepaspectratio]{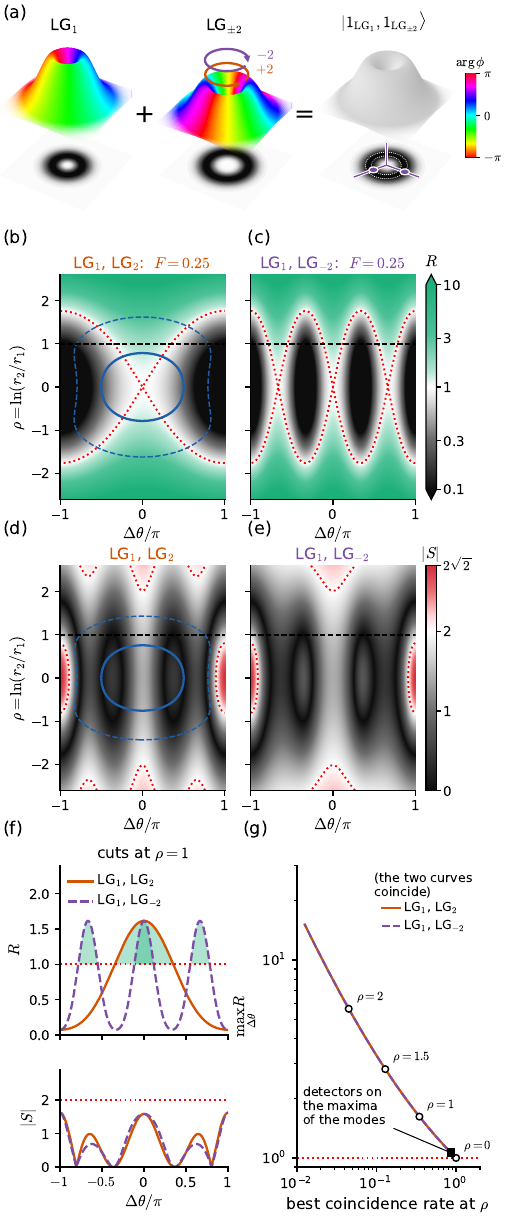}
  \caption{CSI and BI for the modes $\mathrm{LG}_1$ and~$\mathrm{LG}_{\pm2}$,
    for the Fock pair. (a)~The two modes, with height~$|\phi|$, hue
    the phase~$\arg\phi$ and, on the floor, the densities~$|\phi|^2$
    of different radii, as required for violation with vortices. The
    phase of~$\mathrm{LG}_{+2}$ is shown ($-2$ winds the other
    way). Violation is maximum when the relative phase of the two
    modes is the same at the two detection points, $\Delta\varphi=0$,
    in which case the log-ratio~$\rho\equiv \ln(r_2/r_1)$ determines
    the amount of violation; the optimum-phase case
    for~$\mathrm{LG}_{-2}$ with detectors (purple disks) on the maxima
    of the modes (dotted circles), $r_1=w/\sqrt2$ and $r_2=w$, is
    shown on the right, on the one-photon density
    $(|\phi_a|^2+|\phi_b|^2)/2$ of the Fock pair, without relative
    phase (gray); purple lines: the directions
    $\Delta\theta=0,\pm2\pi/3$ from the first detector, where
    $\Delta\varphi=0$. (b),~(c)~$R$ in the plane of $\Delta\theta$
    and~$\rho$, for $\mathrm{LG}_1$ with $\mathrm{LG}_2$ (b) and with
    $\mathrm{LG}_{-2}$ (c), with, in~(b), the best coincidence rate of
    two detectors at that $(\Delta\theta,\rho)$,
    Eqs.~(\ref{eq:0gwL0})--(\ref{eq:0gXfp}) (blue: $50\%$ (solid) and
    $10\%$ (dashed) of its largest value at $\rho=0$,
    $\Delta\theta=0$; dotted red: the separatrix $R=1$; $F$: the
    fraction of the detected pairs that violate the CSI, i.e., of all
    the coincidences that a camera records at once, wherever the two
    photons land, the share found at pairs of points where $R>1$,
    Eq.~(\ref{eq:0YXMQ}); one in four for both pairs).
    (d),~(e)~$|S|$ for the same pairs with the fixed settings, from
    Eq.~(\ref{eq:bell-lg-map}), in red where the BI are violated,
    gray to black where they hold, with the separatrix $|S|=2$
    (red dotted). Blue in~(d): the cross coincidence rate at the
    radius~(\ref{eq:bell-lg-radius}), at the same fractions as in~(b).
    (f)~The cuts at
    $\rho=1$ (dashed lines in~(b)--(e),
    with $R$ above and $|S|$ below; the shaded green regions
    violate CSI). (g)~The largest~$R$
    over~$\Delta\theta$ at a given~$\rho$, against the best
    coincidence rate at that~$\rho$ with $\Delta\varphi=0$, relative
    to its largest value (square: the detectors on the maxima of the
    two modes, $\rho=\frac12\ln2$), with $\rho$ along the curve: the
    same for the two pairs, whose moduli are the same.}
  \label{fig:0YC13}
\end{figure}

For vortex pairs with different~$\ell$, since
$\Lambda=(|\ell_b|-|\ell_a|)\ln r$ and $\varphi=(\ell_b-\ell_a)\theta$
up to constants, so that
$\Delta\Lambda=(|\ell_b|-|\ell_a|)\ln(r_2/r_1)$, and
$\Delta\varphi=(\ell_b-\ell_a)(\theta_2-\theta_1)$, there is now a
radial contrast which favors violation, while the azimuthal
phase goes against it, according to
$R=\big[\big(\cosh[(|\ell_b|-|\ell_a|)\ln(r_2/r_1)]+\cos[(\ell_b-\ell_a)(\theta_2-\theta_1)]\big)/2\big]^2$.
Note that for $\ell_b=-\ell_a$, the previous case is recovered as a
particular case with $R=\cos^4[\ell_a(\theta_2-\theta_1)]\le1$ (for
$\ell_a=\ell_b$, the modes coincide, so the state is $|2\rangle$ of a
single mode and $R=1$ everywhere).  Hence, for any pair of charges,
the CSI are violated between two points if and only if their radii
differ by more than a threshold set by their angular separation: with
$\rho\equiv\ln(r_2/r_1)$, violation occurs iff
$|\rho|>\operatorname{arccosh}\big(2-\cos[(\ell_b-\ell_a)(\theta_2-\theta_1)]\big)/\big||\ell_b|-|\ell_a|\big|$. The
threshold vanishes where the relative phase is the same at the two
points, $(\ell_b-\ell_a)(\theta_2-\theta_1)=0\bmod2\pi$, so that any
difference of radii then violates, and it is largest,
$\ln(3+2\sqrt2)/\big||\ell_b|-|\ell_a|\big|$, where the relative phase
is opposite. In the plane of radial contrast $\rho$ and angular
separation~$\Delta\theta$, the CSI thus hold in a band around equal
radii, $r_1=r_2$, whose width oscillates with the angle between zero
and a factor $(3+2\sqrt2)^{1/||\ell_b|-|\ell_a||}$ in $r_2/r_1$, and
are violated everywhere outside this band. No choice of charges
removes the band: $|\ell_b|\neq|\ell_a|$ implies $\ell_b\neq\ell_a$,
so the relative phase always reaches~$\pi$ somewhere, and the band
only narrows as $\big||\ell_b|-|\ell_a|\big|$ grows. This is shown in
Figs.~\ref{fig:0YC13}(b) and~(c) for $\mathrm{LG}_1$ with
$\mathrm{LG}_{\pm2}$ (see also Sec.~\ref{sec:0HlNPR} for
$\mathrm{LG}_0$ with~$\mathrm{LG}_3$). The sign of the charge
  only moves the violation in~$\Delta\theta$: with the same moduli,
  the two pairs have the same best coincidence rate and the same
  largest~$R$ at each~$\rho$ (Fig.~\ref{fig:0YC13}(g)), and as many
  violating pairs, the single violating window of~$\mathrm{LG}_2$
  being replaced by three windows three times narrower
  with~$\mathrm{LG}_{-2}$ (Fig.~\ref{fig:0YC13}(f)). Once the optimum phase
configuration is arranged (aligned for $+2$, also at
$\Delta\theta=\pm2\pi/3$ for $-2$), $R$ depends on the radii of the
two detectors only through their ratio~$\rho$, so the two detectors
can still be moved in or out at a fixed ratio without changing $R$,
but this changes the rate of coincidences, which is proportional to
$G^{(2)}(\mathbf r_1,\mathbf r_2)$.
  Writing the radii as $r_{1,2}\equiv\bar r\,e^{\mp\rho/2}$, with
  $\bar r\equiv\sqrt{r_1r_2}$ their geometric mean, the coincidences
  of the Fock pair factorize as
  \begin{equation}
    \label{eq:0gwL0}
    G^{(2)}(\mathbf r_1,\mathbf r_2)=\frac{2^{|\ell_a|+|\ell_b|+4}}{\pi^2\,|\ell_a|!\,|\ell_b|!\,w^4}\Big(\frac{\bar r}{w}\Big)^{2(|\ell_a|+|\ell_b|)}e^{-4(\bar r/w)^2\cosh\rho}\,\sqrt R\,,
  \end{equation}
  with $\sqrt R=(\cosh\Delta\Lambda+\cos\Delta\varphi)/2$ as
  above. The mean radius~$\bar r$ determines how often the pairs are
  detected; for a given~$\rho$ (and whatever~$\Delta\theta$),
  the optimum coincidences are obtained for~$\bar r^2={(|\ell_a|+|\ell_b|)\,w^2}/({4\cosh\rho})$
  which, by substituting it into Eq.~(\ref{eq:0gwL0}),
  gives the rate as proportional to:
  \begin{equation}
    \label{eq:0gXfp}
    \max_{\bar r}G^{(2)}(\mathbf r_1,\mathbf r_2)\propto\sqrt R/(\cosh^{|\ell_a|+|\ell_b|}\rho)\,.
  \end{equation}
   For instance, at
  $\rho=\frac12\ln(|\ell_b|/|\ell_a|)$, the mean radius~$\bar r$
  places the two detectors on the maxima of the intensities of the two
  modes, $r_{1,2}^2=|\ell_{a,b}|w^2/2$, and, for $\mathrm{LG}_1$
  and~$\mathrm{LG}_{\pm2}$, gives a violation of~$R=1.06$ only, but
  for a coincidence rate~$86\%$ of the optimum (that obtained at
  $\rho=0$, both detectors at $r=\sqrt3\,w/2$, where there is,
  however, no violation). For $\mathrm{LG}_1$
  and~$\mathrm{LG}_{\pm2}$, the rate is thus traded against the
  violation, as shown in Fig.~\ref{fig:0YC13}(g): it increases to
  $R=1.62$ for $35\%$ of the optimum rate at $\rho=1$ and $R=5.67$ at
  $4.5\%$ for $\rho=2$. We also plot where this best rate is $50\%$ and~$10\%$ of its
    largest value, as solid and dashed blue lines in
  Fig.~\ref{fig:0YC13}(b).  While we have discussed optimizing
  cross coincidences, note that measuring~$R$ also requires both
  coincidences at the same point, $G^{(2)}(\mathbf r_i,\mathbf r_i)$,
  which can be much rarer than those between the two points especially
  in case of large violations: for $\mathrm{LG}_1$
  and~$\mathrm{LG}_{\pm2}$ at $\rho=2$, those at the inner detector
  come about fifty times less often than
    those between the two detectors. Where to place the
  detectors for the best precision on~$R$, rather than for the most
  coincidences, is therefore a problem that we have left far from
  completely solved, but which can be pursued along the lines
  previously described, and that would become truly essential for,
  say, an experimental implementation.

Let us now look at the BI for the same vortices. The modulus ratio of the
pair-localization amplitudes and their phase difference, i.e., $\Delta\Lambda_+$ and~$\Delta\varphi_+$, are given by
\begin{equation}
  \label{eq:bell-lg-diag}
  \ln\left|\frac{\Psi_{22}}{\Psi_{11}}\right|
  = (|\ell_a|+|\ell_b|)\rho-4(\bar r/w)^2\sinh\rho\,,\qquad
  \arg(\Psi_{11}^*\Psi_{22})=(\ell_a+\ell_b)\Delta\theta\,.
\end{equation}
Unlike $R$, the BI in Eq.~(\ref{eq:bell-spatial}) depend also on the
mean radius~$\bar r$ and on the sum of the charges (the CSI only involve
their differences). For given $(\Delta\theta,\rho)$, the largest violation attainable
in Eq.~(\ref{eq:bell-max}) is found for equal moduli of $\Psi_{11}$
and~$\Psi_{22}$, since this minimizes $\mathcal N/|pq|$. This fixes
\begin{equation}
  \label{eq:bell-lg-radius}
  \bar r^2=\frac{(|\ell_a|+|\ell_b|)w^2}{4}\frac{\rho}{\sinh\rho}\,,
\end{equation}
with its limiting value at $\rho=0$. This radius differs, at nonzero
$\rho$, from that of largest coincidences, given above
Eq.~(\ref{eq:0gXfp}).  Equation~(\ref{eq:bell-spatial}) then reduces
to
\begin{equation}
  \label{eq:bell-lg-map}
  |S|=\sqrt2\,\frac{\big|1-\cos[(\ell_a+\ell_b)\Delta\theta]-2\sqrt R\big|}{1+\sqrt R}\,.
\end{equation}
The sum of the charges ($3$ and~$-1$ for the two pairs) now enters
alongside their difference ($1$ and~$-3$). In contrast to the CSI,
changing the sign of one charge no longer merely compresses the
landscape in angle [Fig.~\ref{fig:0YC13}(b--e)].

At $\Delta\theta=0$, the two amplitudes for pair localization are in
phase and $|S|=2\sqrt2\sqrt R/(1+\sqrt R)$, so that while the CSI are
violated for any nonzero~$\rho$, one needs $R>(1+\sqrt2)^2$ for the BI
with these fixed settings, i.e.,
$|\rho|>\operatorname{arccosh}(1+2\sqrt2)$ for either pair.  This
leaves windows of CSI violation but none of BI violation in the cut at
$\rho=1$ [Fig.~\ref{fig:0YC13}(f)]. At large~$|\rho|$ it is the
delocalized pair that prevails, approaching the Bell state
$(\ket{\mathbf r_1,\mathbf
    r_2}_{\mathrm{AB}}+\ket{\mathbf r_2,\mathbf
    r_1}_{\mathrm{AB}})/\sqrt2$, which violates both inequalities
($R=9.11$ and $|S|=2.12$ at $\rho=2.3$, $\Delta\theta=0$).  As for the
CSI, there is a price to pay in coincidences: at the BI threshold
along $\Delta\theta=0$, the cross rate is a mere $1.5\%$ of the
optimum rate of Fig.~\ref{fig:0YC13}(b).

An altogether different violation is found at equal radii on opposite
sides of the beam ($\Delta\theta=\pi$). For both pairs the phase change
makes $p=-q$ and $\Psi_{12}=0$, while the sum of the charges makes
$\Psi_{11}=-\Psi_{22}$. Thus $R=0$ and $|S|=2\sqrt2$: the two photons
are collected together at either point, with a phase of~$\pi$ between
these alternatives. Recombining the paths at each observer reveals this
coherence, which the CSI cannot probe. The red regions about these
points in Figs.~\ref{fig:0YC13}(d) and~(e) are therefore of a different
origin from those at large~$|\rho|$. In particular, opposite vortices
($\ell_b=-\ell_a$), which never violate the CSI, have
$\Psi_{11}=\Psi_{22}$ at equal radii: where $\Psi_{12}=0$, their Bell
state has the opposite relative sign to the one above, giving $S=0$
with the fixed settings but $|S|_{\max}=2\sqrt2$.

The result also illustrates the distinction with the OAM measurement of
Ref.~\cite{jack09a}. For the opposite vortices, the one-photon-per-arm
component obtained by splitting the original beam is
$(\ket{+\ell,-\ell}_{\mathrm{AB}}+\ket{-\ell,+\ell}_{\mathrm{AB}})/\sqrt2$
in the original mode basis. Projections onto balanced superpositions
of the two OAM modes, of angular orientations $\theta_{\mathrm A}$
and~$\theta_{\mathrm B}$, with the complementary orientation shifted
by $\pi/(2|\ell|)$, give $E_{\mathrm B}=\cos[2\ell(\theta_{\mathrm A}-\theta_{\mathrm B})]$.
The four settings $\pi(0,2,1,3)/(8|\ell|)$ give $S=2\sqrt2$ (the four
cosines are $1/\sqrt2$, $-1/\sqrt2$, $1/\sqrt2$ and~$1/\sqrt2$,
respectively). They are optimal since in the doubled angular variable
the two analyzer directions of Bob are orthogonal, and those of Alice
are aligned with their difference and sum. 

\subsection{Dipole pairs}
\label{sec:0H0FGR}

\begin{figure}[htbp]
  \centering
  \includegraphics[width=3.375in,height=.70\textheight,keepaspectratio]{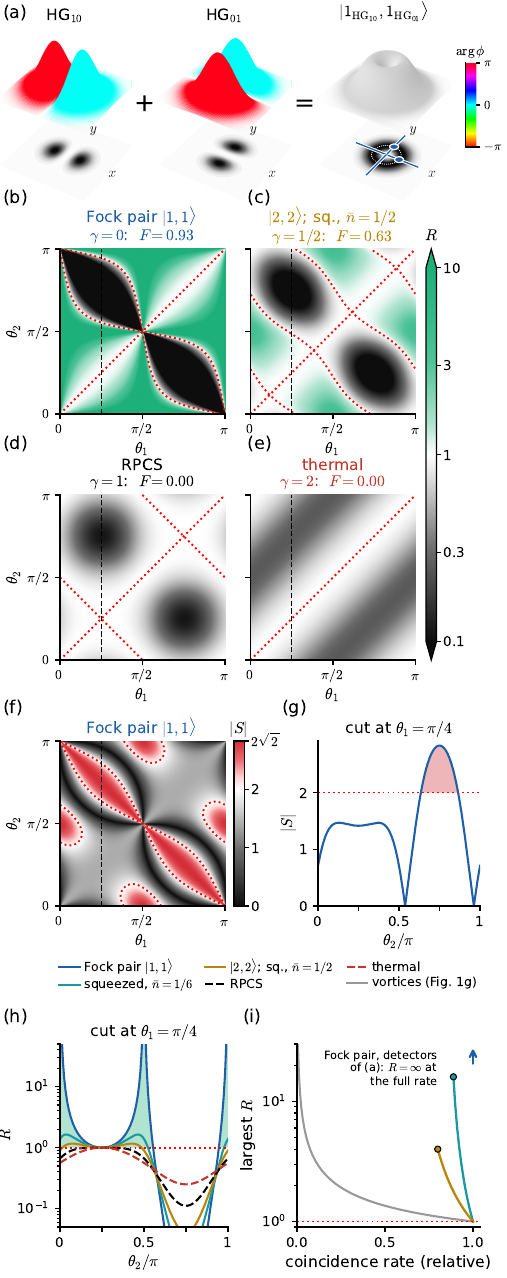}
  \caption{Violation of CSI (and, for the Fock pair, BI) of two dipoles, $u\propto\cos\theta$ and
    $v\propto\sin\theta$, in the plane of the angles of the two
    detectors, for four states: (b)~the Fock pair
    $\left|1,1\right\rangle$ ($\gamma=0$),
    (c)~$\left|2,2\right\rangle$ or the squeezed vacuum with
    $\bar n=1/2$ ($\gamma=1/2$), (d)~random-phase coherent
    states~(RPCS) ($\gamma=1$) and (e)~thermal states ($\gamma=2$),
    with~$\gamma$ the parameter of Eq.~(\ref{eq:0gYMG}) and~$F$ the
    fraction of the detected pairs that violate the CSI, as in
    Fig.~\ref{fig:0YC13}, in green. Gray to black is where they are
    satisfied. Red here is saturation of the inequalities, $R=1$,
    which includes the diagonal $\theta_1=\theta_2$ for all these
    states and, for random-phase coherent states, the lines
    $\theta_1+\theta_2=\pi/2$ and~$3\pi/2$. As $\gamma$ grows, the
    violation retreats to the neighborhood of the nodal lines
    $\theta_i=0,\pi/2$, where $R$ is capped by~$1/\gamma^2$, and it is
    gone at $\gamma=1$. Dashed lines: the cut $\theta_1=\pi/4$
    of~(g) and~(h). (a)~The two modes, with height~$|\phi|$, hue the
    phase~$\arg\phi$ and, on the floor, the density~$|\phi|^2$, and
    their Fock pair $\left|1_a,1_b\right\rangle$, whose one-photon
    density $(|\phi_a|^2+|\phi_b|^2)/2$ (floor; height its square
    root) carries no phase between the modes (gray).  Detectors (blue
    disks) on the maxima of the two modes, at $\theta_1=0$ and
    $\theta_2=\pi/2$ with $r_1=r_2=w/\sqrt2$ (dotted circle), where
    $R=\infty$ at the largest coincidence rate, when each detector
    sits on a node of the other mode; blue lines: the nodal cross
    $\theta_i=0,\pi/2$, where $R=\infty$.
    (f)~$|S|$ for the Fock pair at equal radii and with the fixed settings,
    Eq.~(\ref{eq:bell-hg-map}), with the same colors as in
    Fig.~\ref{fig:0YC13}(d,e). (g)~The cut at $\theta_1=\pi/4$,
    with BI violations shaded red. (h)~$R$ along the cut
    $\theta_1=\pi/4$, for these states and the two-mode squeezed
    vacuum with $\bar n=1/6$ ($\gamma=1/4$).  (i)~The largest~$R$
    against the coincidence rate, relative to its largest value, over
    the positions that no other beats on both counts (the best radii
    are always $r_1=r_2=w/\sqrt2$, the radial factor being the same in
    all the coincidences): up to $R=1/\gamma^2$, the naked
      two-mode value, at $2/(2+\gamma)$ of that rate, against the
    vortices of Fig.~\ref{fig:0YC13}(g) (gray).}
  \label{fig:0Hk2qR}
\end{figure}

We now consider still a donut as the final geometry from where to
detect light, but now composed of two dipoles, as shown in
Fig.~\ref{fig:0Hk2qR}.  For HG pairs, $\phi_a=u$ and $\phi_b=v$ real,
the pair amplitudes of Sec.~\ref{sec:0Xuu0},
$p=u(\mathbf r_1)v(\mathbf r_2)$ and $q=u(\mathbf r_2)v(\mathbf r_1)$,
are real (with also $\Psi_{ii}=2u_iv_i$ and $\Psi_{12}=p+q$), so that
$t=p/q$ is real: $\Delta\varphi=0$ or $\pi$ according to the sign of
$pq$, and conditions~\ref{it:0I02W} (in quadrants 1 and 3 of
$(\theta_1,\theta_2)$ labeled as
$\begin{smallmatrix} 2&1\\3&4 \end{smallmatrix}$) and~\ref{it:0IVdF}
(in quadrants 2 and 4) apply.  Explicitly, from Eq.~(\ref{eq:0I1yV})
with $\Psi_{11}\Psi_{22}=4pq$ and $\Psi_{12}=p+q$:
\begin{equation}
  \label{eq:0HusgR}
  R=\frac{(p+q)^4}{16\,p^2q^2}=\frac{(1+t)^4}{16\,t^2}\,.
\end{equation}
The sign of $pq$ is crucial:
\begin{itemize}
\item if $pq>0$, then this is the arithmetic-to-geometric-mean ratio
  again and CSI are violated always, unless $p=q$, where they are
  saturated.
\item if $pq<0$ however, i.e., $|pq|=-pq$, then we deal with
  $-4pq < (p+q)^2$ and we have to solve $p^2 + 6pq + q^2 > 0$, or,
  equivalently, $t^2 + 6t + 1 > 0$. The roots are
  $t = -(3 \pm 2\sqrt2)$ and the inequality fails (the CSI is obeyed)
  for
\begin{equation}
  \label{eq:0Hi5xR}
  -\delta_S^2 \le t \le -\delta_S^{-2}
\end{equation}
where $\delta_S \equiv 1+\sqrt2$ is the silver ratio.
\end{itemize}
In the concrete case of
$u=\mathrm{HG}_{10}\propto x\,e^{-r^2/w^2}$ and
$v=\mathrm{HG}_{01}\propto y\,e^{-r^2/w^2}$
(Fig.~\ref{fig:0Hk2qR}), since $p=x_1y_2 e^{-(r_1^2+r_2^2)/w^2}$ and
$q=x_2y_1 e^{-(r_1^2+r_2^2)/w^2}$, calling
$G\equiv e^{-(r_1^2+r_2^2)/w^2}$ the part which factors out, we have
$p-q=(x_1y_2-x_2y_1)G= \left|\begin{smallmatrix} x_1 & y_1\\ x_2 &
    y_2 \end{smallmatrix}\right|G $ and
$p+q=(x_1y_2+x_2y_1)G= \left\Vert\begin{smallmatrix} x_1 & y_1\\ x_2 &
    y_2 \end{smallmatrix}\right\Vert G$ (single bars for the
  determinant, double bars for the permanent) so that $G$ neatly
cancels and from trigonometric identities such as
$\cos\theta_1\sin\theta_2-\cos\theta_2\sin\theta_1=\sin(\theta_2-\theta_1)$,
we get, again with cancellation of $r$,
$p-q\propto\sin(\theta_2-\theta_1)$ and
$p+q\propto\sin(\theta_1+\theta_2)$, and thus
$t=p/q=\tan\theta_2/\tan\theta_1$. With
  $4pq=G^2r_1^2r_2^2\sin2\theta_1\sin2\theta_2$, Eq.~(\ref{eq:0HusgR}) gives, for this case:
\begin{equation}
  \label{eq:0HyF8R}
  R=\frac{\sin^4(\theta_1+\theta_2)}{\sin^2 2\theta_1\,\sin^2 2\theta_2}\,.
\end{equation}

With $16p^2q^2=[(p+q)^2-(p-q)^2]^2$, i.e., $\sin2\theta_1\sin2\theta_2=\sin^2(\theta_1+\theta_2)-\sin^2(\theta_1-\theta_2)$, this is
\begin{equation}
  \label{eq:0HalHR}
  R=\left(1-\frac{\sin^2(\theta_1-\theta_2)}{\sin^2(\theta_1+\theta_2)}\right)^{-2}
\end{equation}
which exceeds unity (violates CSI) iff
$0<\frac{\sin^2(\theta_1-\theta_2)}{\sin^2(\theta_1+\theta_2)}<2$.
The lower bound is a trivial violation everywhere unless saturated: it
fails only if $\sin^2(\theta_1-\theta_2)=0$, where the CSI is
saturated, which happens when $\theta_1=\theta_2\mod\pi$.  The upper
bound is the particular case of the general Eq.~(\ref{eq:0Hi5xR}), for
$t=p/q$:
\begin{equation}
  \label{eq:0HppsR}
  \sin^2(\theta_1-\theta_2)<2\sin^2(\theta_1+\theta_2)\,.
\end{equation}
Violations thus occur around (but not on) the diagonal, where photons
are detected at nearby angles, whatever their distances from the
center. Only in quadrants 2 and~4 are they restricted. With the
fermionic-to-bosonic ratio introduced after Eq.~(\ref{eq:0IirY}), here
$\xi=(p-q)/(p+q)=\sin(\theta_2-\theta_1)/\sin(\theta_1+\theta_2)$,
Eq.~(\ref{eq:0HalHR}) is $R=(1-\xi^2)^{-2}$ and Eq.~(\ref{eq:0HppsR})
is $|\xi|<\sqrt2$. The inequalities saturate at
$\sin(\theta_1-\theta_2)=0$, i.e., $\theta_1=\theta_2\mod\pi$, and the
violation is infinite at $\sin2\theta_1\sin2\theta_2=0$, i.e., on the
nodal cross where one detector sits at $\theta_i=0\mod\pi/2$.  We thus
satisfy CSI (and saturate them) when bosons are aligned, although this
is impossible for dipoles (the coincidences at
$\theta_1=\theta_2=\theta$ going as $\sin^22\theta$), and we violate
them maximally when they are perpendicular along the axes of the
dipoles, where they want to be found.  Unlike vortices, which trade
the violation against the coincidence rate (Sec.~\ref{sec:0HXsbR}),
dipoles thus show that CSI violation need not be due to pushing
particles in some exotic or unnatural state but can instead occur when
they most satisfy their natural inclinations.
Figure~\ref{fig:0Hk2qR}(b) shows the region of CSI violations for the
Fock pair of the two dipoles, $\left|1_u,1_v\right\rangle$, in the
$(\theta_1,\theta_2)$ plane, the radial distances being irrelevant.
The bowtie boundary around the antidiagonal that separates the
violated from satisfied regions for dipoles (HG) is given by the
equation:
\begin{equation}
  \label{eq:0Hk2qR}
  \theta_2=\arctan(-(\sqrt2\mp1)^2\tan\theta_1)\,.
\end{equation}

Figure~\ref{fig:0Hk2qR} shows the CSI geometry of the
dipoles and how they constitute the ideal configuration for their
violation on a donut, as opposed to vortices. In particular, one can
get maximum (infinite) violation at the maximum detection rate.  This
is because each detector then sits on a node of the other dipole: the naked
two-mode structure of Sec.~\ref{sec:0Xuu0}, which the dipoles offer at the largest rate
because the nodal line of each runs through the maxima of the other.

For the BI of the dipole Fock pair, the same choice $r_1=r_2=w/\sqrt2$ as in
Fig.~\ref{fig:0Hk2qR}(a) gives a common radial factor to the three
amplitudes: $\Psi_{ii}\propto\sin2\theta_i$ and
$\Psi_{12}\propto\sin(\theta_1+\theta_2)$. Equation~(\ref{eq:bell-spatial})
then reads
\begin{equation}
  \label{eq:bell-hg-map}
  |S|=\sqrt2\,\frac{\big|[\sin2\theta_1-\sin2\theta_2]^2-4\sin^2(\theta_1+\theta_2)\big|}{\sin^22\theta_1+\sin^22\theta_2+2\sin^2(\theta_1+\theta_2)}\,.
\end{equation}
The advantage of dipoles over vortices carries over to the BI
[Fig.~\ref{fig:0Hk2qR}(f)]: with the detectors on the maxima of the
modes, $(\theta_1,\theta_2)=(0,\pi/2)$, one has both $R=\infty$ and
$|S|=2\sqrt2$ at the largest cross coincidence rate. The entire nodal
cross does not, however, maximize the BI as it does the CSI, as there
remains an amplitude for pair localization at a detector off the
nodes. Conversely, along the antidiagonal $\theta_1+\theta_2=\pi$
(e.g., $\theta_1=\pi/4$, $\theta_2=3\pi/4$), it is the delocalized
amplitude that vanishes and the two localized ones that are opposite,
so $|S|=2\sqrt2$ at $R=0$ wherever pairs are collected. On the diagonal the state factorizes in the collection basis, so
there is no violation of BI.
The different extents of the violations can be seen by comparing
the cuts of the Fock pair in Fig.~\ref{fig:0Hk2qR}(g) and~(h).

\subsection{Other quantum states}
\label{sec:0X2TM}

We have considered Fock states up to now, and did so because they are
the most correlated quantum states. In this Section, we show that this
is the case and by how much they exceed other classes of important
states.

Whatever the quantum state, CSI are probing the two-photon structure.
This is captured by the density matrix for two photons in two modes,
i.e., in the basis~$\ket{2,0}$, $\ket{1,1}$ and~$\ket{0,2}$ with
matrix elements
\begin{equation}
  \label{eq:0WSdH}
  \rho^{(2)}\equiv\frac1{2{\mathcal P}}
  \begin{pmatrix}
    \langle\hat a^{\dagger2}\hat a^2\rangle
    & \sqrt2\langle\hat a^\dagger\hat b^\dagger\hat a^2\rangle
    & \langle\hat b^{\dagger2}\hat a^2\rangle\\[1ex]
    \sqrt2\langle\hat a^{\dagger2}\hat a\hat b\rangle
    & 2\langle\hat a^\dagger\hat a\,\hat b^\dagger\hat b\rangle
    & \sqrt2\langle\hat b^{\dagger2}\hat a\hat b\rangle\\[1ex]
    \langle\hat a^{\dagger2}\hat b^2\rangle
    & \sqrt2\langle\hat a^\dagger\hat b^\dagger\hat b^2\rangle
    & \langle\hat b^{\dagger2}\hat b^2\rangle
  \end{pmatrix},
\end{equation}
where $\mathcal P\equiv\tfrac12\langle\hat N(\hat N-1)\rangle$---with
$\hat N\equiv\hat a^\dagger\hat a+\hat b^\dagger\hat b$---is the mean
number of pairs. If the states have no phase between the modes, i.e.,
are unchanged
  by opposite phase shifts of the two modes,
  $\hat a\to\hat a\,e^{i\theta}$ and $\hat b\to\hat b\,e^{-i\theta}$,
  as are Fock, thermal, random-phase coherent and two-mode squeezed
  states, then $\rho^{(2)}$
reduces to a mixture of Fock states:
\begin{equation}
  \label{eq:0WW3l}
  \rho^{(2)}=\frac{C_{2,0}\left|2,0\right\rangle\left\langle2,0\right|+2C_{1,1}\left|1,1\right\rangle\left\langle1,1\right|+C_{0,2}\left|0,2\right\rangle\left\langle0,2\right|}{C_{2,0}+2C_{1,1}+C_{0,2}}\,.
\end{equation}
with $C_{i,j}\equiv\langle\hat a^{\dagger i}\hat a^i\hat
  b^{\dagger j}\hat b^j\rangle$ the normally ordered correlators of the
  two modes.
Only the two-photon component matters. Coherences between other total
numbers of photons do not enter. In particular, vacuum and single
photons mixed with the state only change $\mathcal P$, but this
cancels in~$R$. States with more than two photons enter through their
pairs only.

In terms of~$\rho^{(2)}$, the $G^{(2)}$ correlator is
the average of the projector to the detected points:
\begin{equation}
  \label{eq:0XOuJ}
  G^{(2)}(\mathbf r_1,\mathbf r_2)=\mathcal P\,\Tr\big[\rho^{(2)}\ketbra{\mathbf r_1,\mathbf r_2}{\mathbf r_1,\mathbf r_2}\big]\,,
\end{equation}
where
$\ket{\mathbf r_1,\mathbf r_2}\equiv\hat\Psi^\dagger(\mathbf
r_1)\hat\Psi^\dagger(\mathbf r_2)\ket{0}
=\sqrt2\,\alpha_1^*\alpha_2^*\ket{2,0}+(p+q)^*\ket{1,1}+\sqrt2\,\beta_1^*\beta_2^*\ket{0,2}$,
with $\hat\Psi$ of Eq.~(\ref{eq:0H87VR}) and $p$, $q$ the
pair-delocalization amplitudes of Eq.~(\ref{eq:0Hhb9R}), is the state
of one photon at~$\mathbf r_1$ and one at~$\mathbf r_2$ within the two
modes. These states are not normalized and decompose the
identity twice, i.e.,
$\iint\ketbra{\mathbf r_1,\mathbf r_2}{\mathbf r_1,\mathbf
  r_2}\,d\mathbf r_1d\mathbf r_2=2\mathbb{1}$, so that
$G^{(2)}/(2\mathcal P)$ is the probability density for the positions
of two indistinguishable photons:
$\iint G^{(2)}\,d\mathbf r_1d\mathbf r_2=2\mathcal P=\langle\hat
N(\hat N-1)\rangle$.

We now show that a mixture never beats its best pure-state component.
Let us write $\rho^{(2)}$ as a mixture of pure two-photon states,
$\rho^{(2)}=\sum_k\mu_k\left|\chi_k\right\rangle\left\langle\chi_k\right|$ 
with
$\left|\chi_k\right\rangle=\chi_{k,20}\left|2,0\right\rangle+\chi_{k,11}\left|1,1\right\rangle+\chi_{k,02}\left|0,2\right\rangle$
(this could be in terms of the eigenvectors or any other
decomposition):
\begin{equation}
  \label{eq:0WcP7}
  G^{(2)}(\mathbf r_1,\mathbf r_2)=\mathcal P\sum_k\mu_k\,\big|\Psi_k(\mathbf r_1,\mathbf r_2)\big|^2\,,
\end{equation}
where $\Psi_k$${}=\left\langle\mathbf r_1,\mathbf
  r_2|\chi_k\right\rangle$ is the two-photon amplitude of
$\left|\chi_k\right\rangle$
\begin{equation}
  \label{eq:0XSyO}
    \Psi_k(\mathbf r_1,\mathbf r_2)\equiv\sqrt2\,\chi_{k,20}\,\alpha_1\alpha_2+\chi_{k,11}\,(p+q)+\sqrt2\,\chi_{k,02}\,\beta_1\beta_2\,.
\end{equation}
We now have
$G^{(2)}=\sum_kG^{(2)}_k$ of which each component, whatever the
decomposition chosen, has a degree of CSI violation
$R_k\equiv[G_k^{(2)}(\mathbf r_1,\mathbf r_2)]^2/[G_k^{(2)}(\mathbf
r_1,\mathbf r_1)G_k^{(2)}(\mathbf r_2,\mathbf
r_2)]$. Writing $G^{(2)}_{ij}$ for $G^{(2)}(\mathbf r_i,\mathbf
r_j)$ and $G^{(2)}_{k,ij}$ for $G_k^{(2)}(\mathbf r_i,\mathbf
r_j)$, we can rewrite
$G^{(2)}_{12}=\sum_k\sqrt{R_k}\sqrt{G^{(2)}_{k,11}G^{(2)}_{k,22}}$,
whose rhs is bounded by
$\big(\max_k\sqrt{R_k}\big)\sum_k\sqrt{G^{(2)}_{k,11}G^{(2)}_{k,22}}$.
Now using the standard CSI over the sum (not the spatial one),
$\sum_k\sqrt{G^{(2)}_{k,11}G^{(2)}_{k,22}}\le\sqrt{\sum_kG^{(2)}_{k,11}}\sqrt{\sum_kG^{(2)}_{k,22}}$,
and since the sum
over~$k$ is the mixture, the rhs is
$\sqrt{G^{(2)}_{11}}\sqrt{G^{(2)}_{22}}$ so that finally:
\begin{equation}
  \label{eq:0WAPN}
  R(\mathbf r_1,\mathbf r_2)\le\max_kR_k(\mathbf r_1,\mathbf r_2)\,.
\end{equation}
This shows that no state violates the CSI, at given points, by more
than its most-violating pure pair. Let us thus focus first on such a
pure two-photon pair
$\left|\chi\right\rangle=\chi_{20}\left|2,0\right\rangle+\chi_{11}\left|1,1\right\rangle+\chi_{02}\left|0,2\right\rangle$,
in which case $\Psi_{ij}\equiv\Psi(\mathbf r_i,\mathbf r_j)=\mathbf
v_i^{\mathsf T}\mathbf M\,\mathbf v_j$, with
  $\mathbf v_i\equiv(\alpha_i,\beta_i)^{\mathsf T}$, where
\begin{equation}
  \label{eq:0XgGq}
  \mathbf M\equiv\begin{pmatrix}\sqrt2\,\chi_{20}&\chi_{11}\\\chi_{11}&\sqrt2\,\chi_{02}\end{pmatrix},
\end{equation}
is a symmetric bilinear form. In this way
$\Psi_{11}\Psi_{22}-\Psi_{12}^2=\det\mathbf M\
\big(\Psi^-_{12}\big)^2$ where $\Psi^-_{12}\equiv\det\mathbf
V=\alpha_1\beta_2-\alpha_2\beta_1=p-q$, with
  $\mathbf V\equiv(\mathbf v_1\ \mathbf v_2)$ the matrix of these
  columns, is the two-fermion
amplitude. For the Fock pair previously considered, $\mathbf
M=\big(\begin{smallmatrix}0&1\\1&0\end{smallmatrix}\big)$ and
$\det\mathbf
M=-1$, which recovers the result
$\Psi_{11}\Psi_{22}-\Psi_{12}^2=-(\Psi^-_{12})^2$ of
Eq.~(\ref{eq:0XVVG}). Here we have the general case where
\begin{equation}
  \label{eq:0Wd1u}
  \sqrt{R}=\frac{|\Psi_{12}|^2}{|\Psi_{11}\Psi_{22}|}=\left|1+\det\mathbf M\left(\frac{\Psi^-_{12}}{\Psi_{12}}\right)^{\!2}\right|^{-1},
\end{equation}
which generalizes
$\sqrt{R}=1/|1-\xi^2|$ to any superposition of pairs, which is all
that is needed as only pairs enter. The condition for violation
  is itself unchanged: since a quadratic form of two variables
  factorizes into two linear ones, the amplitude of any pure pair can
  be written
  $\Psi(\mathbf r_1,\mathbf r_2)=u(\mathbf r_1)v(\mathbf r_2)+u(\mathbf r_2)v(\mathbf r_1)$,
  with $u$ and~$v$ two linear combinations of $\phi_a$ and~$\phi_b$
  that are in general not orthogonal, and as the derivation of
  Sec.~\ref{sec:0Xuu0} makes no use of the orthogonality of the modes,
  Eqs.~(\ref{eq:0Ha0bR}) and~(\ref{eq:0IirY}) hold as they stand, with
  $\Lambda$ and~$\varphi$ of Eq.~(\ref{eq:0HdwGR}) taken for $v/u$
  instead of $\phi_b/\phi_a$.  Applying the triangle inequality
(which is a sort of CSI) to Eq.~(\ref{eq:0Wd1u}), we arrive at:
\begin{equation}
  \label{eq:0XF5e}
  \frac1{1+\mathcal K|\xi|^2}\le\sqrt R\le\frac1{1-\mathcal K|\xi|^2}\,,
\end{equation}
with $\xi\equiv\Psi^-_{12}/\Psi_{12}$ as for the Fock pair, the
  upper bound holding where $\mathcal K|\xi|^2<1$,
where
\begin{equation}
  \label{eq:0XQOO}
  \mathcal K\equiv|\det\mathbf M|=\big|\chi_{11}^2-2\chi_{20}\chi_{02}\big|\,.
\end{equation}
is the concurrence~\cite{hill97a,wootters98a} between the two
photons. 
This comes about from the Takagi decomposition~\cite{paskauskas01a,houde24a}
of the symmetric
matrix~$\mathbf{M}$ into the superposition
$(\lambda_1\left|2_{w_1},0\right\rangle+\lambda_2\left|0,2_{w_2}\right\rangle)/\sqrt2$
of two orthonormal modes~$w_{1,2}$. Then:
\begin{equation}
  \label{eq:0WCdI}
  \mathcal K=\lambda_1\lambda_2\in[0,1]\,,
\end{equation}
with
$\mathcal{K}=0$ iff both photons are in one mode (in which case
$R=1$ everywhere) and $\mathcal K=1$ iff
$\lambda_1=\lambda_2$, i.e., iff the state is the Fock pair
$\left|1_u,1_v\right\rangle$ of two orthonormal modes $u,v=(w_1\pm
iw_2)/\sqrt2$. Since the concurrence measures the degree of
entanglement between the two photons, this relates CSI violation to
entanglement, as was previously reported~\cite{wasak14a}. Our
connection establishes both a more qualitative and quantitative link
between the two, as it shows that i) the violation is bounded
  through the ratio~$|\xi|^2$ of the coincidences that two fermions
  would give in the same two modes to those of the bosons, and that ii) this is
weighted by the concurrence. If the concurrence is maximum (Fock
states), then the upper bound is reached wherever
  $t>0$, where $\xi$ is real, and the lower one wherever
  $|t|=1$.

We can now give the degree of violation for mixed states, i.e.,
providing the counterpart of Eq.~(\ref{eq:0Wd1u}) which is for
Eq.~(\ref{eq:0XSyO}), now for the mixed state~(\ref{eq:0WW3l}),
first without phase coherence between the modes (diagonal pair
states). In this case Eqs.~(\ref{eq:0WcP7}) and~(\ref{eq:0WW3l}) give
$G^{(2)}(\mathbf r_1,\mathbf
r_2)=C_{2,0}\,|\alpha_1\alpha_2|^2+C_{0,2}\,|\beta_1\beta_2|^2+C_{1,1}\,|p+q|^2$
and
$ G^{(2)}(\mathbf r_i,\mathbf
r_i)=C_{2,0}\,|\alpha_i|^4+C_{0,2}\,|\beta_i|^4+4C_{1,1}\,|\alpha_i\beta_i|^2$,
with only $C_{1,1}$ carrying the interference $|p+q|^2$ of the Fock
pair. In terms of their logarithmic amplitude ratio $\Lambda$ and
phase difference $\varphi$, Eq.~(\ref{eq:0HdwGR}) leads to
\begin{equation}
  \label{eq:0W9Bb}
  \sqrt R=\frac{C_{2,0}\,e^{-2\bar\Lambda}+C_{0,2}\,e^{2\bar\Lambda}+2C_{1,1}\big(\cosh\Delta\Lambda+\cos\Delta\varphi\big)}
  {\sqrt{\big(C_{2,0}\,e^{-2\Lambda_1}+C_{0,2}\,e^{2\Lambda_1}+4C_{1,1}\big)\big(C_{2,0}\,e^{-2\Lambda_2}+C_{0,2}\,e^{2\Lambda_2}+4C_{1,1}\big)}}\,,
\end{equation}
this time also involving the mean
$\bar\Lambda\equiv(\Lambda_1+\Lambda_2)/2$ between the local
$\Lambda_i\equiv\ln|\phi_b(\mathbf{r}_i)/\phi_a(\mathbf{r}_i)|$.  This
expression simplifies considerably under the condition
$C_{0,2}C_{2,0}\neq0$---i.e., cases where each mode has some
probability of holding two photons or more---to:
\begin{equation}
  \label{eq:0Xwav}
  \sqrt R=\frac{\gamma\cosh(2\bar\Lambda')+\cosh\Delta\Lambda+\cos\Delta\varphi}
  {\sqrt{\big(\gamma\cosh2\Lambda'_1+2\big)\big(\gamma\cosh2\Lambda'_2+2\big)}}\,,
\end{equation}
where $\Lambda'\equiv\Lambda+\frac14\ln(C_{0,2}/C_{2,0})$ is a
shifted~$\Lambda$ when furthermore $C_{2,0}\neq C_{0,2}$, and
\begin{equation}
  \label{eq:0gYMG}
  \gamma\equiv{\sqrt{C_{2,0}C_{0,2}}}/{C_{1,1}}  
\end{equation}
is a pair-to-split ratio of the photon pairs held by a single mode to
those split between the two modes (exactly so for balanced modes,
$C_{2,0}=C_{0,2}$).  It is a CSI for the modes
themselves. Equation~(\ref{eq:0Xwav}) is in fact more general since we
are considering now mixed cases and even $\ket{1,1}$, which has both
$C_{2,0}$ and~$C_{0,2}=0$, holds as the limit $\gamma\to0$, so that
the restriction really excludes states of the
type~$\ket{1}\otimes(\mathrm{anything\ else})$, or swapping modes.
Since $\gamma={1}/{\sqrt{R_{ab}}}$ with
$R_{ab}\equiv{C_{1,1}^2}/({C_{2,0}C_{0,2}})=[g^{(2)}_{ab}]^2/(g^{(2)}_{aa}g^{(2)}_{bb})$
the CSI ratio, we have a clear mapping between the two-mode CSI
condition and its spatial projection through the mode profiles. The
geometry of this relationship leads to interesting properties. First,
the spatial violation is at most that of the modes~$a$ and~$b$.  For
$\gamma<1$:
\begin{equation}
  \label{eq:0Wbha}
  R\le\frac1{\gamma^2}=R_{ab}\,,
\end{equation}
with equality reached when each detector sits on a node of a
different mode, i.e., reduces to the bimodal case, which requires
modes with separate nodes: for vortices of opposite charges, whose
moduli are equal, $R\le1$ whatever~$\gamma$. This extreme is the naked
two-mode structure announced after Eq.~(\ref{eq:0H87VR}), here in
  terms of the correlators of the modes: with each detector on a node of a different mode,
$G^{(2)}(\mathbf r_1,\mathbf r_2)=C_{1,1}|\phi_b(\mathbf
r_1)\phi_a(\mathbf r_2)|^2$,
$G^{(2)}(\mathbf r_1,\mathbf r_1)=C_{0,2}|\phi_b(\mathbf r_1)|^4$ and
$G^{(2)}(\mathbf r_2,\mathbf r_2)=C_{2,0}|\phi_a(\mathbf r_2)|^4$, so
that $R=R_{ab}$ exactly, whatever the profiles and the state. For the
Fock pair, $R_{ab}=\infty$, and a single detector on a node already
makes~$R$ infinite, since
$G^{(2)}(\mathbf r,\mathbf r)=4|\phi_a\phi_b|^2$ vanishes there. For
  the other states, a single node is not enough: a detector on a node
  of~$\phi_b$ sees only mode~$a$, and
  $G^{(2)}(\mathbf r,\mathbf r)=C_{2,0}|\phi_a(\mathbf r)|^4$ is the
  bunching of that mode alone, which vanishes only if $C_{2,0}=0$,
  while the other detector, off the nodes of~$\phi_a$, still sees both
  modes: the naked structure needs both detectors on nodes, of
  different modes. The
divergences of~$R$ on the nodal lines in the figures are all of this
kind. The spatial profile modulates this extreme. The condition
$\gamma=1$ is the threshold, where CSI are saturated. Higher values
of~$\gamma$ mean no violation. The random-phase coherent states~(RPCS)
can saturate CSI at points where $\Delta\varphi=0$
and~$\Lambda'_1=-\Lambda'_2$, i.e., same phase and ratio of amplitudes
at the two points being one the inverse of the other. For thermal
light, $\gamma=2$ and there is no violation anywhere, and saturation
only between points where the two modes are in the same
ratio~$\phi_b/\phi_a$, coincident points included.  In contrast, to
have divergence of $R$ (infinite violation) one needs~$C_{2,0}$ and/or
$C_{0,2}$ to be zero, i.e., at most one photon in one of the modes,
linking again CSI violation to antibunching. Nodal lines of the modes
alone are not sufficient for extreme violation, this must come from
the bimodal structure.  For other states, $R$ is bounded, e.g.,
$(1+1/2\bar n)^2$ for two-mode squeezed vacuum and $n^2/(n-1)^2$ for
$\left|n,n\right\rangle$.  The way other states dissolve the CSI
structure is shown in Fig.~\ref{fig:0Hk2qR} for a case that still
violates the CSI ($\ket{2,2}$ or the squeezed vacuum with
$\bar n=1/2$, which give the same result, in panel~(c)) and mixed
states that do not (RPCS and thermal in panels~(d) and~(e)).

For mixed states, the mixture lemma~(\ref{eq:0WAPN}) settles the case
of pairs that are not entangled. Such a pair state is a mixture of
pairs with both photons in one mode, each with $\det\mathbf M_k=0$, so
that Eq.~(\ref{eq:0Wd1u}) gives $R_k=1$ wherever they are detected,
and Eq.~(\ref{eq:0WAPN}) then gives $R\le1$ everywhere: \emph{the CSI
  can be violated only by entangled pairs}, whatever the modes and the
two points. Entanglement is not sufficient, however: the vortex pair
$\left|1_{+\ell},1_{-\ell}\right\rangle$ is as entangled as the dipole
pair, with $\mathcal K=1$ for both, and never violates the CSI.

In the case of diagonal states, Eq.~(\ref{eq:0WW3l}), the maximum in
  the mixture lemma, Eq.~(\ref{eq:0WAPN}), is for~$\ketbra{1,1}{1,1}$
  and yields
  \begin{equation}
    \label{eq:0gd7m}
    R\le\max\{1,R_{1,1}\}\,,
  \end{equation}
  with $R_{1,1}$ the ratio~(\ref{eq:0IirY}) of~$\ket{1,1}$, the other
  two components, $\ket{2,0}$ and~$\ket{0,2}$, having $R=1$ wherever
  they are detected: $\ket{1,1}$ is the most violating of these
  states. Through~$\gamma$, which is $0$ for
  $\left|1,1\right\rangle$, $(n-1)/n$ for $\left|n,n\right\rangle$,
  $2\bar n/(2\bar n+1)$ for a two-mode squeezed vacuum with~$\bar n$
  photons per mode, $1$ for RPCS and $2$ for thermal states, the
  balanced states are moreover nested: a state of smaller~$\gamma$
  violates the CSI wherever one of larger~$\gamma$ does, the RPCS
  being the border, as it is for the classical bound of
  Ref.~\cite{salazar26a}.

\begin{figure}[htbp]
  \begin{minipage}[c]{0.5\linewidth}
    \centering
    \includegraphics{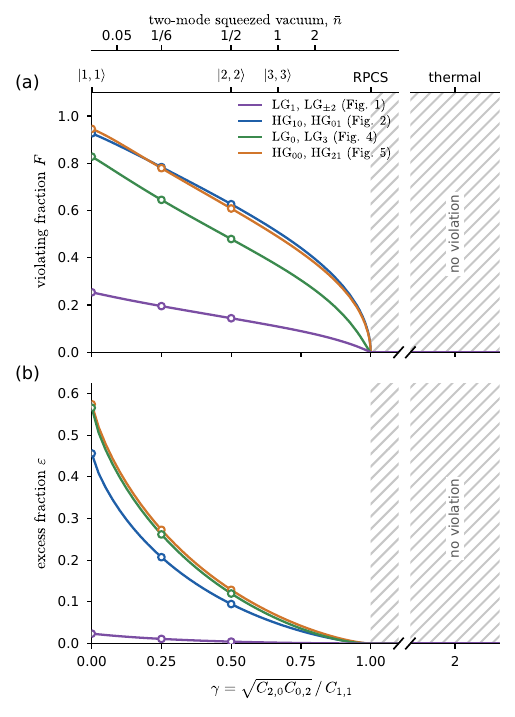}
  \end{minipage}\hfill
  \begin{minipage}[c]{0.46\linewidth}
    \caption{How much balanced phase-free states violate the CSI, as a
      function of the pair-to-split ratio~$\gamma$, for the pairs of
      modes of Figs.~\ref{fig:0YC13},
        \ref{fig:0Hk2qR}, \ref{fig:0YG8K} and~\ref{fig:0gY6D}
      ($\mathrm{LG}_1$ with $\mathrm{LG}_2$ and with
      $\mathrm{LG}_{-2}$ give the same curves). (a)~Fraction~$F$ of
      the detected pairs of photons that violate the CSI,
      Eq.~(\ref{eq:0YXMQ}). (b)~Excess fraction $\varepsilon$ of the
      coincidences, Eq.~(\ref{eq:0YHEs}). Circles: the states of the
      maps, $\gamma=0$, $1/4$ and~$1/2$. Above: the Fock states
      $\left|n,n\right\rangle$, with $\gamma=(n-1)/n$, RPCS and
      thermal states, and the two-mode squeezed vacuum, with
      $\gamma=2\bar n/(2\bar n+1)$. Hatched: $\gamma\ge1$, where no
      state violates, for any modes; the axis is broken between $1.1$
      and~$1.9$. Monte Carlo integration over $3\times10^6$ pairs of
      points for each pair of modes.}
    \label{fig:0YIPj}
  \end{minipage}
\end{figure}

Since $R$ is prone to divergence---recovering the naked two-mode
  structure in presence of nodes of the fields---how efficiently the
profiles redistribute the underlying mode correlations in space
is better quantified over the photons actually detected, i.e., over pairs of points
distributed as~$G^{(2)}(\mathbf r_1,\mathbf r_2)$, as a camera records
them, all at once, rather than at two chosen points as in
Eq.~(\ref{eq:0gwL0}). The fraction of them that violate the CSI,
\begin{equation}
  \label{eq:0YXMQ}
  F\equiv\frac{\iint_{R>1}G^{(2)}(\mathbf r_1,\mathbf r_2)\,d\mathbf r_1d\mathbf r_2}{\iint G^{(2)}(\mathbf r_1,\mathbf r_2)\,d\mathbf r_1d\mathbf r_2}\,,
\end{equation}
is shown in Fig.~\ref{fig:0YIPj} for balanced states,
$C_{2,0}=C_{0,2}$, against~$\gamma$, for the four pairs of modes of
Figs.~\ref{fig:0YC13},
  \ref{fig:0Hk2qR}, \ref{fig:0YG8K} and~\ref{fig:0gY6D}. It decreases
with~$\gamma$ for all of them, drops steeply to zero at~$\gamma=1$,
and orders the states in the same way whatever the modes:
$\left|1,1\right\rangle$ first, then the two-mode squeezed vacuum and
the Fock states $\left|n,n\right\rangle$, interleaved according to
their~$\gamma$, and none from the RPCS on. States with the
same~$\gamma$ are in fact indistinguishable here, since for balanced
states, $C_{2,0}=C_{0,2}=\gamma C_{1,1}$, Eq.~(\ref{eq:0WW3l}) reads
  \begin{equation}
    \label{eq:0YsFK}
    \rho^{(2)}=\frac{\gamma\ketbra{2,0}{2,0}+2\ketbra{1,1}{1,1}+\gamma\ketbra{0,2}{0,2}}{2(1+\gamma)}\,:
  \end{equation}
  $\gamma$ fixes the pair state itself, not only~$R$. The Fock state
  $\left|2,2\right\rangle$, with $C_{2,0}=C_{0,2}=2$ and $C_{1,1}=4$,
  and the two-mode squeezed vacuum
  $\sum_n\tanh^nr\left|n,n\right\rangle/\cosh r$ with
  $\bar n=\sinh^2r=1/2$ photon per mode, with
  $C_{2,0}=C_{0,2}=2\bar n^2=1/2$ and $C_{1,1}=2\bar n^2+\bar n=1$,
  both have $\gamma=1/2$ and thus the same pair state
  $\rho^{(2)}=(\ketbra{2,0}{2,0}+4\ketbra{1,1}{1,1}+\ketbra{0,2}{0,2})/6$,
  and more generally $\left|n,n\right\rangle$ and the squeezed vacuum
  with $\bar n=(n-1)/2$ share their pair state. By
  Eq.~(\ref{eq:0XOuJ}), their $G^{(2)}(\mathbf r_1,\mathbf r_2)$ then
  differ only by the pair rate~$\mathcal P$ ($6$ and~$3/2$), so that
  their~$R$ coincide at every pair of points and for any modes,
  although the two states differ completely beyond the second order:
  $\left|2,2\right\rangle$ has exactly four photons, the squeezed
  vacuum a thermal-like spread of photon numbers.

  The fraction~$F$ counts the
  violating pairs regardless of how much they violate. Weighting each
  of them by $1-R^{-1/2}$, which goes from~$0$ at saturation to~$1$ as
  $R\to\infty$, gives instead the excess fraction
  \begin{equation}
    \label{eq:0YHEs}
    \varepsilon\equiv\frac{\iint\big[G^{(2)}(\mathbf r_1,\mathbf r_2)-\sqrt{G^{(2)}(\mathbf r_1,\mathbf r_1)\,G^{(2)}(\mathbf r_2,\mathbf r_2)}\big]_+\,d\mathbf r_1d\mathbf r_2}{\iint G^{(2)}(\mathbf r_1,\mathbf r_2)\,d\mathbf r_1d\mathbf r_2}\,,
  \end{equation}
  with $[x]_+\equiv\max(x,0)$, i.e., the share of the coincidences
  that no classical field could produce with the same local rates
  (weighting by~$R$ itself would not do, since for
  $\left|1,1\right\rangle$ its mean over the detected pairs can
  diverge near the nodes of the modes). It is shown in Fig.~\ref{fig:0YIPj}(b) and falls much faster with~$\gamma$
  than~$F$: for the dipoles, $F$ goes from $0.93$ to $0.63$ between
  $\left|1,1\right\rangle$ and $\left|2,2\right\rangle$, but
  $\varepsilon$ from $0.46$ to~$0.09$, the violations that remain
  being many but small. The two measures need not rank the modes
  alike: $\mathrm{LG}_0$ and~$\mathrm{LG}_3$ have a smaller~$F$ than
  the dipoles but a larger~$\varepsilon$, their violations
  being fewer but larger. $\mathrm{HG}_{00}$ and~$\mathrm{HG}_{21}$ come first for both
    with $\left|1,1\right\rangle$ ($F=0.95$ and $\varepsilon=0.57$) and
    keep the largest~$\varepsilon$ for every state, while $\mathrm{LG}_1$ and~$\mathrm{LG}_{\pm2}$
  come last for both ($F=0.25$ and $\varepsilon=0.02$
  for~$\left|1,1\right\rangle$). Integrating the CSI themselves
    over the two points,
    $\iint G^{(2)}(\mathbf r_1,\mathbf r_2)\,d\mathbf r_1d\mathbf
    r_2\le\big(\int\!\sqrt{G^{(2)}(\mathbf r,\mathbf r)}\,d\mathbf
    r\big)^2$ for any classical field, gives a third quantity, global
    and in closed form for the Fock pair: the fraction by which its
    coincidences exceed, on balance, their classical bound,
    \begin{equation}
      \label{eq:0gXfh}
      E\equiv1-\frac{\big(\int\!\sqrt{G^{(2)}(\mathbf r,\mathbf r)}\,d\mathbf r\big)^2}{\iint G^{(2)}(\mathbf r_1,\mathbf r_2)\,d\mathbf r_1d\mathbf r_2}=1-2B^2\quad\text{with}\quad B\equiv\int|\phi_a(\mathbf r)|\,|\phi_b(\mathbf r)|\,d\mathbf r\,,
    \end{equation}
    fixed by the overlap~$B$ of the moduli of the two modes alone,
    whatever their phases. It is a witness rather than a measure:
    $E>0$ implies that some pairs violate the CSI, but not conversely.
    For the pairs of modes of Fig.~\ref{fig:0YIPj}, $E\approx-0.77$
    for $\mathrm{LG}_1$ and~$\mathrm{LG}_{\pm2}$, although $F=0.25$,
    $E=1-8/\pi^2\approx0.19$ for the dipoles, $0.41$ for
    $\mathrm{LG}_0$ and~$\mathrm{LG}_3$ and $0.40$ for
    $\mathrm{HG}_{00}$ and~$\mathrm{HG}_{21}$; vortices of opposite
    charges have $E=-1$, of any~$\ell$, and vortex pairs
    $B=\Gamma\big(\tfrac{|\ell_a|+|\ell_b|}2+1\big)/\sqrt{|\ell_a|!\,|\ell_b|!}$.

Superpositions show that the basis matters as much as the state.
  Among all the two-photon states of the first-order subspace of
  $\mathrm{HG}_{10}$ and~$\mathrm{HG}_{01}$ (or~$\mathrm{LG}_{\pm1}$),
  the largest excess fraction~$\varepsilon$ is that of the dipole pair
  $\left|1_{10},1_{01}\right\rangle$, in any orientation
  ($\varepsilon=0.46$, $F=0.93$, $E=1-8/\pi^2$), and the smallest that
  of the vortex pair $\left|1_{+1},1_{-1}\right\rangle$ ($\varepsilon=0$,
  $E=-1$), although both are biphotons with $\mathcal K=1$. In other
  two-mode spaces, the optimum is the biphoton of the two modes of the
  space whose moduli overlap least, up to a small imbalance of its
  two-photon weights.

\subsection{Other profiles}
\label{sec:0HlNPR}

\begin{figure}[htbp]
  \centering
  \includegraphics{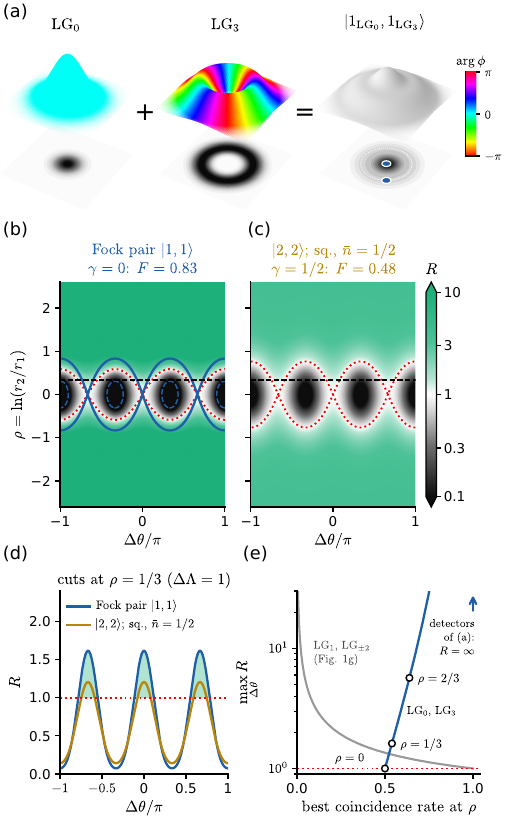}
  \caption{CSI for the modes $\mathrm{LG}_0$ and~$\mathrm{LG}_3$, to compare with
      Fig.~\ref{fig:0YC13}. (a)~The two modes and their Fock pair, as in
      Fig.~\ref{fig:0YC13}, with two detectors (blue disks) on the
      maxima of the two modes: one at the center, where $\mathrm{LG}_3$
      vanishes and only $\mathrm{LG}_0$ is seen, the other on the ring
      $r^2=3w^2/2$ of~$\mathrm{LG}_3$ (dotted circle). There, the Fock
      pair has $R=\infty$ at the largest coincidence rate, which only
      recovers the naked two-mode structure. (b),~(c)~$R$ in the plane of the
      angle~$\Delta\theta$ between the two detectors and of the
      log-ratio $\rho\equiv\ln(r_2/r_1)$ of their radii, for the Fock
      pair~(b) and for $\left|2,2\right\rangle$ or the squeezed vacuum
      with $\bar n=1/2$~(c), with the colors of
      Fig.~\ref{fig:0Hk2qR} (with $\mathrm{LG}_{-3}$, the maps are the
      same). For the Fock pair, $R$ depends on $(\Delta\theta,\rho)$
      only; for the other states it also depends on the
      mean~$\bar\Lambda$ over the two points, and is shown at
      $\bar\Lambda=0$, i.e., $r_1r_2=(3/4)^{1/3}w^2$, where the
      violation is largest. Dotted red: $R=1$. Blue, in~(b): the best
      coincidence rate of two detectors at that $(\Delta\theta,\rho)$,
      Eqs.~(\ref{eq:0gwL0})--(\ref{eq:0gXfp}), at $50\%$ (solid) and
      $10\%$ (dashed) of its largest value, reached for
      $|\rho|\to\infty$; $F$: the violating fraction of the detected
      pairs (Fig.~\ref{fig:0YIPj}). (d)~The cuts at $\rho=1/3$ (dashed
      lines in~(b) and~(c)), where $\Delta\Lambda=3\rho=1$ as in
      Fig.~\ref{fig:0YC13}(f): the Fock pair has there the cut of
      $\mathrm{LG}_1$ with~$\mathrm{LG}_{-2}$. (e)~The largest~$R$
      over~$\Delta\theta$ at a given~$\rho$ against the best
      coincidence rate at that~$\rho$ with $\Delta\varphi=0$, relative
      to its largest value, with $\rho$ along the curve, and the same
      for $\mathrm{LG}_1$ with~$\mathrm{LG}_{\pm2}$ (gray,
      Fig.~\ref{fig:0YC13}(g)): violation and coincidences grow together
      here, up to the configuration of~(a), because the node
      of~$\mathrm{LG}_3$ sits on the maximum of~$\mathrm{LG}_0$,
      whereas $\mathrm{LG}_1$ and~$\mathrm{LG}_{\pm2}$ share their
      node, so that approaching it costs the coincidences.}
  \label{fig:0YG8K}
\end{figure}

\begin{figure}[htbp]
  \centering
  \includegraphics{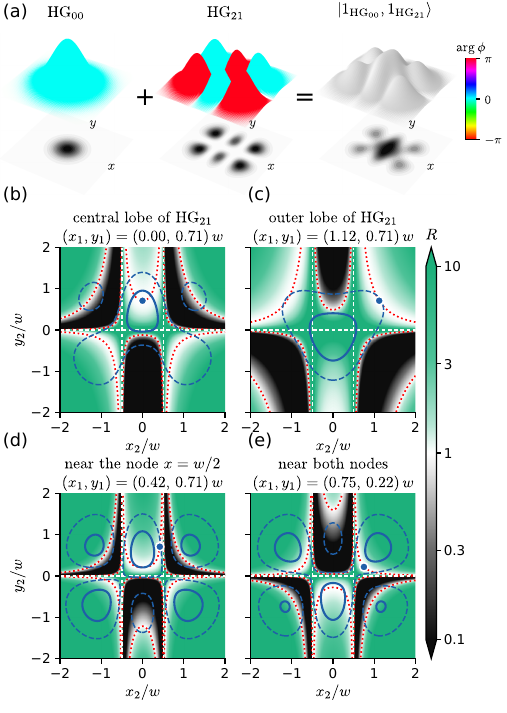}
  \caption{CSI for $\mathrm{HG}_{00}$ and~$\mathrm{HG}_{21}$, for the
      Fock pair. Their ratio $\phi_b/\phi_a\propto(4x^2/w^2-1)\,y/w$ is
      real but depends on both coordinates, so that $R$ depends on the
      positions of both detectors in the plane. (a)~The two modes and
      their Fock pair, as in Fig.~\ref{fig:0Hk2qR}. (b)--(e)~$R$
      against the position of the second detector, the first one (blue
      disk) being on a central lobe of~$\mathrm{HG}_{21}$~(b), on an
      outer lobe~(c), near the nodal line $x=w/2$~(d) and near both
      nodal lines~(e), with the colors of Fig.~\ref{fig:0Hk2qR}. White
      dashed: the nodal lines of~$\mathrm{HG}_{21}$, $x=\pm w/2$ and
      $y=0$, where $R=\infty$. Red dotted: $R=1$, on the curve where
      the ratio has the same value as at the first detector and on the
      boundaries of the violation across a nodal line. Blue: the
      coincidence rate with the first detector where it is, at $50\%$
      (solid) and $10\%$ (dashed) of its largest value. Over all the
      detected pairs, $F=0.95$ (Fig.~\ref{fig:0YIPj}).}
  \label{fig:0gY6D}
\end{figure}

We have considered low-order modes of the two bases, $\mathrm{LG}_1$
with $\mathrm{LG}_{\pm2}$ and $\mathrm{HG}_{10}$ with
$\mathrm{HG}_{01}$, but our conditions extend naturally to other
modes, including higher excited states, whose greater variations in
phase and amplitude imbalances can allow for higher violations of the
inequalities, over the detected pairs, for the same quantum states, if
the two modes differ more. We specifically revisit the pairs of the
ground state (which is the same in both bases, LG$_0$=HG$_{00}$) with
a higher-excited vortex state LG$_3$ in Fig.~\ref{fig:0YG8K} and a
six-lobe excited state~HG$_{21}$ in Fig.~\ref{fig:0gY6D}.

For $\mathrm{LG}_0$ and~$\mathrm{LG}_3$,
$\phi_b/\phi_a\propto r^3e^{3i\theta}$, so that $R$ depends on the
angle~$\Delta\theta$ between the detectors, through
$\Delta\varphi=3\Delta\theta$, and on their radii, through
$\rho\equiv\ln(r_2/r_1)$, with $\Delta\Lambda=3\rho$, and, except for
the Fock pair, through their geometric mean. At $\Delta\theta=0$ (or
$\pm2\pi/3$), the Fock pair violates everywhere except at $\rho=0$
(condition~\ref{it:0I02W}), while at $\Delta\theta=\pi/3$, where the
relative phase of the two modes is opposite at the two points, it
violates only where $|\rho|>\frac23\ln\delta_S\approx0.59$. The most
important variation brought by this configuration is shown in
Fig.~\ref{fig:0YG8K}(e), where infinite violation was asymptotically
out of reach for the two LG vortices of Fig.~\ref{fig:0YC13} (gray),
since it was coming with vanishing intensities, as both fields were
going to zero together, but wherever only one field has a node, as
$\mathrm{LG}_3$ at the center, a detector placed there captures, for
the Fock pair, the naked two-mode structure of Eq.~(\ref{eq:0H87VR}),
and thus maximizes correlations (this was the case of the HG
configuration and is the reason why it is superior to the vortex one).
As a result, although the CSI landscapes of Fig.~\ref{fig:0YG8K}(b--c)
look similar to those of Fig.~\ref{fig:0YC13}(b--c), they actually
correspond to two drastically opposite cases, one that struggles to
violate the inequalities (Fig.~\ref{fig:0YC13}) and one that violates
them trivially (Fig.~\ref{fig:0YG8K}). For the Fock pair, the map
  of $\mathrm{LG}_0$ and~$\mathrm{LG}_3$ is that of $\mathrm{LG}_1$
  and~$\mathrm{LG}_{-2}$ compressed threefold in~$\rho$, since
  $|\phi_b/\phi_a|$ grows as~$r^3$ instead of~$r$, but the detected
  pairs fall elsewhere: the rings of $\mathrm{LG}_0$ and~$\mathrm{LG}_3$
  are apart, so that most pairs have $|\rho|\approx1$, where the Fock
  pair violates, while those of $\mathrm{LG}_1$
  and~$\mathrm{LG}_{\pm2}$ nearly coincide, so that most pairs have
  $\rho\approx0$, where it violates only near $\Delta\varphi=0$:
  $F=0.83$ against~$0.25$ (Fig.~\ref{fig:0YIPj}). This gives another illustration
of how counterintuitive and subtle the mapping of spatial correlations
can be.

For $\mathrm{HG}_{00}$ and~$\mathrm{HG}_{21}$,
$\phi_b/\phi_a\propto(4x^2/w^2-1)\,y/w$ is real but depends on both
coordinates in the absence of strong symmetries, so that $R$ depends
on the positions of both detectors in the plane, which cannot be fully
mapped in two variables as previously. Figure~\ref{fig:0gY6D} shows it
over the position of the second detector instead, for four positions
of the first, showing another aspect of such correlations landscapes:
they bear the complexity of high-dimensional abstract spaces. The
three nodal lines of~$\mathrm{HG}_{21}$, $x=\pm w/2$ and $y=0$, where
$R=\infty$, cut the plane into six cells in which the ratio has
alternate signs. With the two detectors in cells of the same sign, the
Fock pair violates the CSI everywhere (condition~\ref{it:0I02W})
except on the curve $(4x^2/w^2-1)\,y=(4x_1^2/w^2-1)\,y_1$, where the
ratio is the same at both points, which saturates them however far
apart the detectors are. Across cells of opposite signs, it violates
only with a large contrast of amplitudes
(condition~\ref{it:0IVdF}). With the first detector on an outer lobe
of~$\mathrm{HG}_{21}$, the second photon lands mostly near the center,
where the CSI are violated; on a central lobe, mostly near the first
one, in its own cell, where $R$ is close to one.

For these profiles too, the Fock pair violates most, as
  the other states violate less as~$\gamma$ grows and not at all from
$\gamma=1$ on (Sec.~\ref{sec:0X2TM}): their violating fractions~$F$
fall to zero at~$\gamma=1$ (Fig.~\ref{fig:0YIPj}), and
Fig.~\ref{fig:0YG8K}(c--d) shows the case $\gamma=1/2$ for
$\mathrm{LG}_0$ and~$\mathrm{LG}_3$.

The ratio~$R$ involves the two modes through their ratio
$\phi_b/\phi_a$ only, cf.~Eq.~(\ref{eq:0IfGJ}), so that what they have
in common (the size and envelope of the beam, a common vortex or
Hermite factor) drops out: for instance, $\mathrm{LG}_0$ with
$\mathrm{LG}_1$ and $\mathrm{LG}_3$ with $\mathrm{LG}_4$ have the
same~$R$ at the same points for the Fock pair. A higher order therefore matters
through the contrast between the two modes and through where the
photons are, not by itself. Over the detected pairs, the excess fraction~$\varepsilon$ of Eq.~(\ref{eq:0YHEs})
grows from $7\%$ to $98\%$ for $\mathrm{LG}_0$ with $\mathrm{LG}_\ell$
($\ell=1$ to~$8$), whose~$E$, Eq.~(\ref{eq:0gXfh}), tends to~$1$
  exponentially, and from $46\%$ to $91\%$ for
$\mathrm{HG}_{n0}$ with $\mathrm{HG}_{0n}$ ($n=1$ to~$7$), with a
median~$R$ over the detected pairs that gains about a decade per unit
of~$\ell$ or~$n$.  Higher orders do not violate more, however, when
the two modes remain alike: this share \emph{decreases} from $7\%$ to
$0.3\%$ for vortices of neighboring charges $\ell-1$ and~$\ell$
as $\ell$ grows to~$8$, since their two rings then overlap ($B\to1$),
it stays at $23\%$ for the neighbors $\mathrm{HG}_{n-1,0}$ and
$\mathrm{HG}_{n0}$, and vortices of opposite charges never violate.
It is thus the amplitude imbalance between the two modes that sets the
violation---in the limit of which one recovers the antibunching of two
single photons that sit at different places---and a winding relative
phase can only reduce it: with the same moduli, the mode $\ell=1$ and
the mode $\ell=1$ with one radial node have $89\%$ of their detected
pairs violating the CSI, against $58\%$ if the second one has
$\ell=-1$.

\section{Structured violation}
\label{sec:0H4PBR}

The SPDC spatial correlations were concerned with structureless
violation, that is, with the quality of uniformity (i.e., constant
intensity $G^{(1)}(\mathbf r)=\mathrm{const}$), as well as homogeneity
of the correlations, (i.e., remaining the same as the two detectors
are translated together in the plane
$G^{(2)}(\mathbf r_1,\mathbf r_2)=\mathscr{G}(\mathbf r_1-\mathbf
r_2)$, in which case~$R$ also depends on~$\mathbf{r}_1-\mathbf{r}_2$
only although the converse is not true in general), and also violation
everywhere (i.e., any pair of distinct points results in a
violation). Structured fields by nature are prone to display
structured violation, although we shall see that they can be
structured in a way as to satisfy some of those criteria. However, we
will find that two-mode fields, in their Fock pair
$\left|1_a,1_b\right\rangle$, cannot provide all of them. We do so for
the CSI only: the BI have no comparable local structure, being never violated between nearby points with the fixed settings, and open to
violation in every direction with adapted measurements, although to
fourth order only (Sec.~\ref{sec:0nuXc}).

Structureless fields can implement further properties, such as
isotropy (i.e.,
$R(\mathbf r_1,\mathbf r_2)=\mathscr{R}(|\mathbf r_1-\mathbf r_2|)$
does not depend on the direction) and even an extreme case where
violation does not depend on the distance, though in this case, since
$G^{(2)}(\mathbf r_1,\mathbf r_2)=G^{(2)}(\mathbf r,\mathbf r)$
implies~$R=1$ by definition (no violation), and $R\to1$ continuously
as the detectors approach, the only exception is when
$G^{(2)}(\mathbf r,\mathbf r)=0$ in which case violation is infinite
everywhere (and thus equal). This is possible with infinite-rank
fields, as demonstrated with SPDC~\cite{caetano03a,nogueira04a}, that
can also violate isotropically, as shown below Eq.~(\ref{eq:0HxOvR})
for a Gaussian pump.

\subsection{Local structure of the violation}
\label{sec:0HAGAR}

So far we have worked with the global properties of the fields. In
absence of symmetries, this requires a four dimensional space (mapping
two 2D position vectors). Thanks to symmetries, we have been able to
provide comprehensive pictures in 2D plots. But even though complete,
such 2D plots provide a non-intuitive picture of the phenomenon, for
instance, they convey the notion that violations concern limited
regions of space (those that are green in the figures), when they in
fact occur around almost every point, as we shall now show by focusing on their local
structure, i.e., asking for any point in space, in which direction one
should move to most violate CSI? Our first result is that for Fock
states, there is almost always such a direction.

Such a local structure of CSI violation can be obtained from the
differential form of Eq.~(\ref{eq:0IoQZ})'s
$\cosh\Delta\Lambda+\cos\Delta\varphi>2$ which reads
$1+(\boldsymbol\delta\cdot\nabla\Lambda)^2/2+1-(\boldsymbol\delta\cdot\nabla\varphi)^2/2>2$,
i.e., with
$\hat{\boldsymbol\delta}\equiv\boldsymbol\delta/|\boldsymbol\delta|$
the unit vector of distance separation:

\begin{equation}
  \label{eq:00iBv}
  (\hat{\boldsymbol\delta}\cdot\nabla\Lambda)^2-(\hat{\boldsymbol\delta}\cdot\nabla\varphi)^2>0\,.
\end{equation}
Calling $\mathbf g\equiv\nabla\Lambda$ the direction of steepest
increase of the log amplitude ratio
$\Lambda(\mathbf{r})\equiv\ln\big|\phi_b(\mathbf{r})/\phi_a(\mathbf{r})\big|$
and $\mathbf k\equiv\nabla\varphi$ the local wavevector of the
relative phase $\theta_b-\theta_a$, i.e., the direction of its
steepest increase, the local CSI violation criterion
Eq.~(\ref{eq:00iBv}) becomes
$Q(\hat{\boldsymbol\delta})\equiv\big(\hat{\boldsymbol\delta}\cdot(\mathbf
g+\mathbf k)\big)\big(\hat{\boldsymbol\delta}\cdot(\mathbf g-\mathbf
k)\big)$ 
which should be $>0$ for violation, i.e., they should have the same
sign. This is the local version of the violation as defined in
Eq.~(\ref{eq:0IirY}) as a ratio, with
$R(\mathbf r,\mathbf
r+\boldsymbol\delta)=1+\tfrac12|\boldsymbol\delta|^2\,Q(\hat{\boldsymbol\delta})+O(|\boldsymbol\delta|^3)$,
so that $Q$ is the rate at which~$R$ leaves its saturated value~$1$ as
the detectors separate, with $Q>0\iff R>1$. This can be informed
usefully since, in the form just given, there exists $\mathbf Q$ such
that
$Q(\hat{\boldsymbol\delta})=\hat{\boldsymbol\delta}^{\mathsf T}\mathbf
Q\,\hat{\boldsymbol\delta}$
with
\begin{equation}
  \label{eq:0HKUpR}
  \mathbf Q\equiv \mathbf g\mathbf g^{\mathsf T}-\mathbf k\mathbf k^{\mathsf T}=\begin{pmatrix}g_x^2-k_x^2 & g_xg_y-k_xk_y\\ g_xg_y-k_xk_y & g_y^2-k_y^2\end{pmatrix}\,.
\end{equation}
Since $\det \mathbf Q=-(\mathbf g\wedge \mathbf k)^2\le0$ (where
$\wedge$ is the $z$-component of the vector product), it is indefinite
(in the sense of, it is neither positive definite [making $Q>0$
always], negative definite [$Q<0$] or semi-definite [one sign + zero]
but \emph{indefinite}, i.e., taking \emph{both} signs). This means
that there is violation of CSI in some directions, and not in
others, except if $\mathbf g$ and $\mathbf k$ are collinear, or if
either $\mathbf g$ or $\mathbf k$ is zero.

The case where $\det \mathbf Q=0$ is interesting, and corresponds to
different configurations, some being the local version of the ones
we have been seeing already:
\begin{itemize}
\item $\nabla\varphi=0$, i.e., no phase structure: real fields. Then
  $\mathbf Q=\mathbf g\mathbf g^{\mathsf T}$ is positive
  semi-definite: there is CSI violation in every direction except
  along the level curve of $\Lambda$, where $Q=0$. This is the local
  version of the ``real fields violate CSI everywhere their amplitude
  differs''.
\item $\nabla\Lambda=0$, i.e., amplitude ratio locally flat. Then
  $\mathbf Q=-\mathbf k\mathbf k^{\mathsf T}$ is negative
  semi-definite: no violation in any direction.
  This is the local version of condition~\ref{it:0Ifi0}, which extends
  to the whole plane for LG$_{\pm\ell}$.
\item $\mathbf g$ and $\mathbf k$ both nonzero but collinear, fully non-violating when $|\nabla\Lambda|<|\nabla\varphi|$, fully violating otherwise.
\end{itemize}

For the general case: no point of a rank-2 2D structured beam can be
non-violating in all directions, unless the two gradients are
collinear (or zero).  There is therefore a local cone of violation.
In particular, away from such points, there is always a direction where CSI are violated.

\begin{figure}[htbp]
  \centering
  \includegraphics{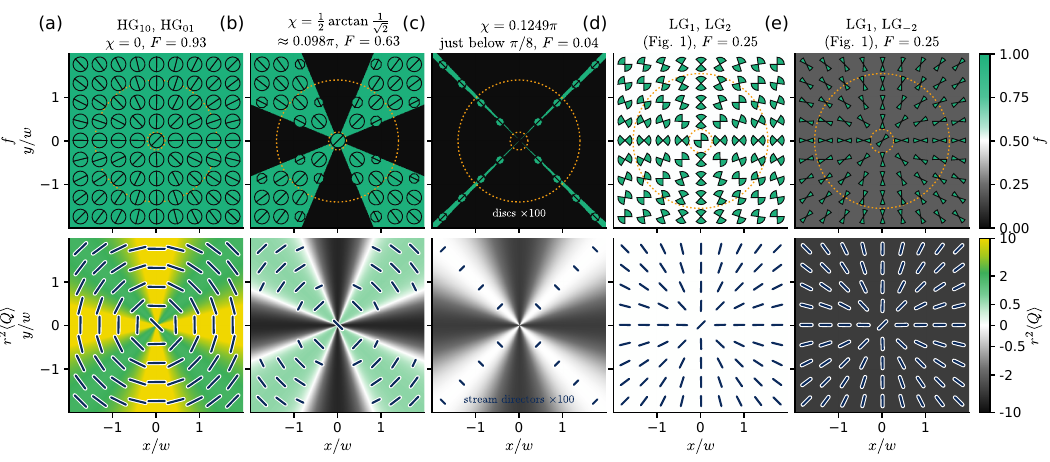}
  \caption{Local structure of the violation for the Fock pair
      $\left|1_u,1_v\right\rangle$. Top: the fraction~$f$ of the
      directions around each point in which the CSI are violated,
      Eq.~(\ref{eq:0HLtrR}). Bottom: the angular
      average~$\langle Q\rangle$, Eq.~(\ref{eq:0HgbBR}), shown as
      $r^2\langle Q\rangle$, since all these cases scale as~$1/r^2$.
      Top, green, with black edges: the local cones of violation, two opposite sectors of
      opening~$\pi f$ about the direction of largest violation,
      Eq.~(\ref{eq:0HEZuR}), closing into full disks where $f=1$, every
      direction violating but one, the diameter (black; radial in the first
      three columns). Bottom, blue: the stream directors, along the
      direction of largest violation, headless since a step and its
      opposite violate alike. Both are larger for larger~$Q_{\max}$,
      Eq.~(\ref{eq:0HsDGR}), and absent where $Q_{\max}=0$. The first
      three columns are the modes
      $u=\cos\chi\,\mathrm{HG}_{10}+i\sin\chi\,\mathrm{HG}_{01}$ and
      $v=\sin\chi\,\mathrm{HG}_{10}-i\cos\chi\,\mathrm{HG}_{01}$ at
      $\chi=0$, the dipoles of Fig.~\ref{fig:0Hk2qR}, at
      $\chi=\frac12\arctan(1/\sqrt2)$, where half of the polar angles
      violate, and at $\chi=0.1249\pi$, just below $\chi=\pi/8$, beyond
      which nothing is violated, where only two slices of $3\%$ of the
      polar angles still violate, so weakly ($r^2Q_{\max}=4\cos4\chi\approx0.005$
      on the diagonals) that their disks and stream directors are drawn with
      $Q_{\max}$ magnified $100$ times;
      the last two are $\mathrm{LG}_1$ with $\mathrm{LG}_2$ and
      with~$\mathrm{LG}_{-2}$, of Fig.~\ref{fig:0YC13}. Dotted, top:
      the ring holding $90\%$ of the one-photon intensity
      $|u|^2+|v|^2$, the same donut for the first three columns
      ($0.21<r/w<1.40$) and slightly wider for the last two
      ($0.27<r/w<1.55$).
      $F$ is the violating fraction of the detected pairs,
      Eq.~(\ref{eq:0YXMQ}).}
  \label{fig:0YL5y}
\end{figure}

What the differential treatment brings us is a 2D \textbf{violation
  field} which allows us, in absence of symmetries, to prospect a 4D
$(\mathbf{r}_1,\mathbf{r}_2)$ space (the nonlocal cases previously
considered correspond to highly-symmetric cases, e.g., the bowtie of
Fig.~\ref{fig:0Hk2qR}) through its local violations, which happen to
have much structure. One way to characterize such violation is 
to quantify how much of the neighborhood of each point violates. At
$\mathbf{r}_1=\mathbf{r}_2$, we always have saturation, as already
mentioned. Stepping a little bit, one can, or not, violate CSI between
the neighboring points. Introducing
$\mathbf g_+\equiv \mathbf g+\mathbf k$ and
$\mathbf g_-\equiv \mathbf g-\mathbf k$, there is CSI violation iff
\begin{equation}
  \label{eq:0HouIR}
  Q=(\hat{\boldsymbol\delta}\cdot \mathbf g_+)(\hat{\boldsymbol\delta}\cdot \mathbf g_-)>0
\end{equation}
i.e., as already noted, they should have the same sign. Let us assume
$\hat{\boldsymbol\delta}\cdot \mathbf g_+>0$. That happens for the
full half-circle centered around the vector $\mathbf g_+$. 
The two vectors $\mathbf g_+$ and $\mathbf g_-$ define an angle $\Theta$
between them. 
Two arcs of length $\pi$ whose centers are separated by
the angle $\Theta$ between  $\mathbf g_+$ and $\mathbf g_-$ overlap on
an arc of length $\pi-\Theta$. The both-negative case is the antipodal
copy, and provides another $\pi-\Theta$. So out of the full $2\pi$, we
have $f=\frac{2(\pi-\Theta)}{2\pi}=1-\frac{\Theta}{\pi}$ of same-sign
quantities and thus CSI violation. This angle $\Theta$ we can get from
the law of cosines:
\begin{equation}
  \label{eq:0HDr8R}
  \cos\Theta=\frac{\mathbf g_+\cdot \mathbf g_-}{|\mathbf g_+||\mathbf g_-|}=\frac{(\mathbf g+\mathbf k)\cdot(\mathbf g-\mathbf k)}{|\mathbf g+\mathbf k||\mathbf g-\mathbf k|}=\frac{|\mathbf g|^2-|\mathbf k|^2}{|\mathbf g+\mathbf k||\mathbf g-\mathbf k|}\,.
\end{equation}
Therefore, the amount of area violating CSI around each point~$\mathbf{r}$ is:
\begin{equation}
  \label{eq:0HLtrR}
  f(\mathbf r)\equiv 1-\frac{1}{\pi}\arccos\frac{|\mathbf g|^2-|\mathbf k|^2}{|\mathbf g+\mathbf k|\,|\mathbf g-\mathbf k|}\in[0,1]\,,
\end{equation}
This defines a first useful 2D map of local violations, Fig.~\ref{fig:0YL5y}, top row.

The map of local violation of Eq.~(\ref{eq:0HLtrR}) counts directions,
weighting a barely-violating one the same as a strongly-violating
one. We can quantify the amount of violation by averaging its amount
over all angles. That gives us:
\begin{equation}
  \label{eq:0HgbBR}
  \langle Q\rangle=\tfrac12\big(|\mathbf g|^2-|\mathbf k|^2\big)=\tfrac12\big(|\nabla\Lambda|^2-|\nabla\varphi|^2\big)\,.
\end{equation}

A third, and maybe the most interesting characterization of local
violation of CSI: the direction of maximum violation. To find the direction where
$Q(\hat{\boldsymbol\delta})=\hat{\boldsymbol\delta}^{\mathsf T}\mathbf
Q\,\hat{\boldsymbol\delta}$ increases the most, we diagonalize its
$\mathbf Q=\lambda_+\hat e_+\hat e_+^{\mathsf T}+\lambda_-\hat e_-\hat
e_-^{\mathsf T}$, with $\hat e_\pm$ orthonormal. Now, writing
$\hat{\boldsymbol\delta}=\cos\psi\,\hat e_++\sin\psi\,\hat e_-$, we
have
\begin{equation}
  \label{eq:0HRjWR}
  Q(\hat{\boldsymbol\delta})=\lambda_+\cos^2\psi+\lambda_-\sin^2\psi=\lambda_-+(\lambda_+-\lambda_-)\cos^2\psi
\end{equation}
which is a convex combination of the two eigenvalues, so
$\lambda_-\le Q\le\lambda_+$, with the maximum at $\psi=0$,
i.e. $\hat{\boldsymbol\delta}=\hat e_+$. The direction of highest $Q$
(CSI violation) is thus the eigenvector of $\lambda_+$, and
$Q_{\max}=\lambda_+$.  So we are left with the eigenproblem of
$\mathbf Q$. For a $2\times2$ symmetric matrix the characteristic
polynomial is $\lambda^2-T\lambda+D=0$ where
$T\equiv\operatorname{tr}\mathbf Q$ and $D\equiv\det \mathbf Q$, so
$\lambda_\pm=({T\pm\sqrt{T^2-4D}})/{2}$.  We already previously
calculated $T=|\mathbf g|^2-|\mathbf k|^2$ and
$D=-(\mathbf g\wedge \mathbf k)^2$, so that
$ \lambda_\pm=\frac{1}{2}\left[\big(|\mathbf g|^2-|\mathbf
  k|^2\big)\pm\sqrt{\big(|\mathbf g|^2-|\mathbf k|^2\big)^2+4(\mathbf
    g\wedge \mathbf k)^2}\right]$, where
$\mathbf g\wedge \mathbf k={}$$g_xk_y-g_yk_x$, or explicitly, as the $z$
component of the vector product of the gradients of $\Lambda$ and
$\varphi$, i.e.,
$\mathbf g\wedge \mathbf
k=\partial_x\Lambda\,\partial_y\varphi-\partial_y\Lambda\,\partial_x\varphi$.
Therefore, the direction of greatest violation is the unit vector
which makes the angle $\theta_\mathrm{max}$ (with respect to
$\hat{\mathbf{x}}$) where
\begin{equation}
  \label{eq:0HEZuR}
  \theta_\mathrm{max}={1\over2}\arg\big[(g_x^2-k_x^2-g_y^2+k_y^2)+2i\,(g_xg_y-k_xk_y)\big]
\end{equation}

and the corresponding maximum value of this violation is:
\begin{equation}
  \label{eq:0HsDGR}
  Q_{\max}\equiv\lambda_+(\mathbf Q)=\tfrac12\big[T+\sqrt{T^2+4(\mathbf g\wedge \mathbf k)^2}\big]
\end{equation}
where $\lambda_+$ is the positive-value eigenvalue of $\mathbf Q$
(which is indefinite, so it has one $\ge0$) and
$T\equiv|\mathbf g|^2-|\mathbf k|^2$. This gives the anisotropy of the
landscape.

\begin{figure}[htbp]
  \centering
  \includegraphics{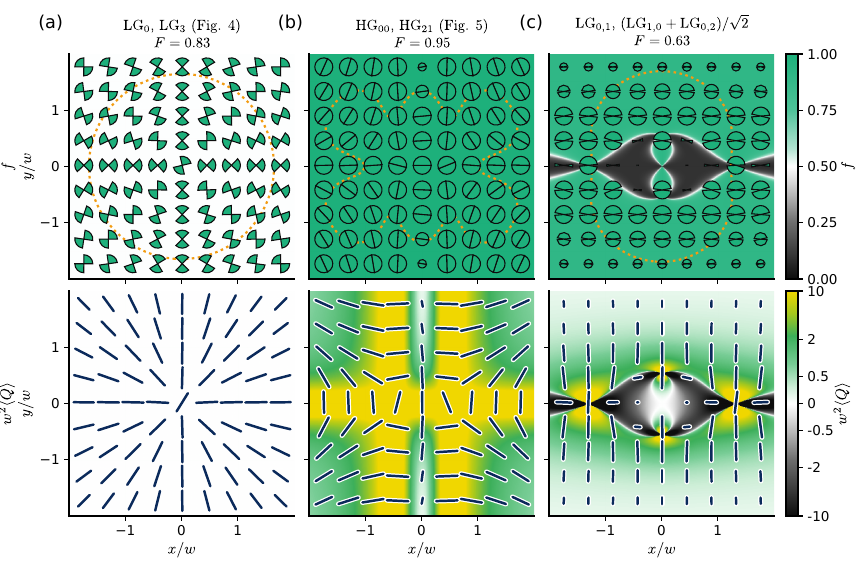}
  \caption{Same as Fig.~\ref{fig:0YL5y} for modes whose
      one-photon density is not a donut: $\mathrm{LG}_0$
      with~$\mathrm{LG}_3$ of Fig.~\ref{fig:0YG8K}, $\mathrm{HG}_{00}$
      with~$\mathrm{HG}_{21}$ of Fig.~\ref{fig:0gY6D},
      and $\mathrm{LG}_{0,1}$ with
      $(\mathrm{LG}_{1,0}+\mathrm{LG}_{0,2})/\sqrt2$, which has
      neither radial nor angular symmetry. Bottom:
      $w^2\langle Q\rangle$. In~(b), $f=1$ everywhere and the diameter of
      every disk, the one non-violating direction, lies
      along~the curve of equal ratio through its center; in~(c), the disks outside the eye miss two
      narrow wedges of opening~$\pi(1-f)$ about their diameter. Dotted: the region holding $90\%$ of the one-photon
      intensity $|\phi_a|^2+|\phi_b|^2$.}
  \label{fig:0YKNV}
\end{figure}

We can now plot $f$ and $\langle Q\rangle$ with, as an overlay on
them, the vector field from Eq.~(\ref{eq:0HEZuR}). This is shown in
Figs.~\ref{fig:0YL5y} and \ref{fig:0YKNV} for the most violating Fock
case~$\ket{1_u,1_v}$ (there are similar degradations to this optimum
case as those already discussed for other violating states, e.g.,
squeezing).  Figure~\ref{fig:0YL5y} shows the highly-symmetric cases
that all result in the same donut as the final one-particle density
profile (contours of~90\% intensity shown as dots). The three leftmost
columns show
$u=\cos\chi\ket{\mathrm{HG}_{10}}+i\sin\chi\ket{\mathrm{HG}_{01}}$ and
$v=\sin\chi\ket{\mathrm{HG}_{10}}-i\cos\chi\ket{\mathrm{HG}_{01}}$ for
various~$\chi$, starting with~$\chi=0$ in column~(a), i.e., the
$u=\ket{\mathrm{HG}_{10}}$ and~$v=\ket{\mathrm{HG}_{01}}$ case of
Fig.~\ref{fig:0Hk2qR}, where violation is in all directions (full
circles) except the radial one, represented by a full disk excluding
the angles of no violation. The corresponding rotational streamflow of
violation is shown in the bottom row. The maximum violation falls on a
Maltese cross, that corresponds to the pinches of Fig.~\ref{fig:0Hk2qR}
or, back to the geometry and in agreement with our two-mode statement,
to the cases where one detector sits on a node of one of the
fields. Degree of violation is the same regardless of the radial
distance. The exact same donut in intensity but with~$\chi>0$ opens
non-violating wedges around the nodal cross as~$\chi$ grows,
with~$\chi=\tfrac12\arctan(1/\sqrt2)$ violating CSI in half of the
space, as shown in column~(b), with no violation where it was
previously infinite (the Maltese cross is now dark). Pushing to
$\chi\to\pi/8$, violation is lost everywhere (at $\chi=\pi/8$, the top
plot gets completely black and all remaining faint green areas from
the bottom row get white). The case $\chi=0.1249\pi$ ($1/8=0.125$)
is shown in column~(c).  This is not yet the LG$_{\ell=\pm1}$ case
that is reached at~$\chi=\pi/4$~\cite{beijersbergen93a}, through increasingly circular
vortices. There is no violation anymore from $\chi=\pi/8$ till
$\pi/4$, and CSI hold between any two points of any distance. The
local CSI violation of LG$_{p=0}$ beams of differing $\ell$ is shown
in columns~(d) and~(e) of Fig.~\ref{fig:0YL5y} between~LG$_1$ and
LG$_{\pm2}$.  For charges of opposite signs, $\langle Q\rangle$ is
negative everywhere, although every point violates the CSI in some
directions, in a cone of opening~$\pi f$ along the radial direction,
as indicated by the presence of the stream directors. A map
of~$\langle Q\rangle$ alone would thus suggest violation nowhere,
whereas~$f$ shows it is everywhere (Fig.~\ref{fig:0YL5y}(e)).
Explicitly, since $\mathbf g=(|\ell_b|-|\ell_a|)\hat{\mathbf r}/r$ and
$\mathbf k=(\ell_b-\ell_a)\hat{\boldsymbol\theta}/r$ are orthogonal,
$\langle Q\rangle=(\ell_a\ell_b-|\ell_a\ell_b|)/r^2$ and
$f=\frac{2}{\pi}\arctan\frac{||\ell_b|-|\ell_a||}{|\ell_b-\ell_a|}$.
For charges of opposite signs, $|\ell_b-\ell_a|=|\ell_a|+|\ell_b|$
exceeds $||\ell_b|-|\ell_a||$, so that $|\mathbf k|>|\mathbf g|$. This
makes $\langle Q\rangle=-2|\ell_a\ell_b|/r^2<0$ and $f<1/2$. For
instance, with $\mathrm{LG}_1$ with~$\mathrm{LG}_{-2}$,
$f=\frac2\pi\arctan\frac13\approx0.20$ and $\langle
Q\rangle=-4/r^2$. For $\pm\ell$, $f=0$ as follows from
condition~\ref{it:0Ifi0}, and nothing is violated at all. For charges
of the same sign, or when one of them vanishes,
$|\mathbf g|=|\mathbf k|$ instead, so that $\langle Q\rangle=0$ and
$f=1/2$ (cf.~Fig.~\ref{fig:0YL5y}'s penultimate column).

Figure~\ref{fig:0YKNV} is a similar map of local violation but for
modes whose one-photon density is not a donut. For $\mathrm{LG}_0$
  and~$\mathrm{LG}_3$ (Fig.~\ref{fig:0YG8K}), one of the charges
  vanishes, so that $f=1/2$ and $\langle Q\rangle=0$ everywhere, with
  radial stream directors and cones of opening~$\pi/2$, as for
  $\mathrm{LG}_1$ with~$\mathrm{LG}_2$. For $\mathrm{HG}_{00}$
  and~$\mathrm{HG}_{21}$ (Fig.~\ref{fig:0gY6D}), which are real,
  $\mathbf k=0$ and
  $\mathbf g=\nabla\ln|(4x^2/w^2-1)\,y|=\big(8x/(4x^2-w^2),\,1/y\big)$,
  so that $f=1$ everywhere and $\langle Q\rangle=|\mathbf g|^2/2$
  diverges on the three nodal lines of~$\mathrm{HG}_{21}$. The stream
  directors follow~$\mathbf g$, across the curves of equal ratio, and
  any step violates the CSI but the one along such a curve, which
  changes neither mode with respect to the other.  Admixing $\mathrm{LG}_{p,\ell}$
with different $p$~radial nodes and~$\ell$~charge breaks both the
radial and the angular symmetry. The case $\phi_a=\mathrm{LG}_{0,1}$
and $\phi_b=(\mathrm{LG}_{1,0}+\mathrm{LG}_{0,2})/\sqrt2$ is shown in
column~(c) of Fig.~\ref{fig:0YKNV}. There, $\Lambda$ and~$\varphi$
depend on both $r$ and~$\theta$, and so does the map of local
violations. The cones close ($f\to0$) on curves that join the four
vortices of~$\phi_b$, at $(\pm1.31w,0)$ and $(0,\pm0.54w)$, which sit in the yellowish areas of the bottom panel~(c), forming an eye
around the vortex of~$\phi_a$ at the center, where $f=1/2$. Outside
the eye, nearly all directions violate.

\subsection{Violation everywhere}
\label{sec:0HXcWR}

Since CSI are saturated (and thus not violated) on the diagonal
$\mathbf{r}_1=\mathbf{r}_2$, violation ``everywhere'' means
``everywhere it can''. Besides the diagonal, for bimodal fields, there
must furthermore also exist points of no violation since
$\Lambda(\mathbf r_1)\neq\Lambda(\mathbf r_2)$ is a necessary
condition for violation (say from Eq.~(\ref{eq:0Ha0bR})), i.e.,
$\Lambda$ should be injective, but there is no continuous injection
from $\Omega\subset\mathbb R^2\to\mathbb R$, so there must exist
distinct points for which
$\Lambda(\mathbf{r}_1)=\Lambda(\mathbf{r}_2)$. These points consist
of, at least, the level curve
$\{\mathbf{r}_2~:~\Lambda(\mathbf r_1)=\Lambda(\mathbf r_2)\}$
of~$\mathbf{r}_1$ for each~$\mathbf{r}_1$.  Now that we have
established that non-violation must appear somewhere, it is still possible
to violate almost everywhere, i.e., with the measure of the
non-violating set being zero (curves of no-violation in a 2D space
measured by areas).

Now, $|\Delta\varphi|<|\Delta\Lambda|$ is a sufficient condition for
violation, Eq.~(\ref{eq:0HFjlR}). This is achieved when the phase is a function of the
amplitude ratio alone, $\varphi=g(\Lambda)$, that never varies faster
than its argument,
$|g(\Lambda_2)-g(\Lambda_1)|\le|\Lambda_2-\Lambda_1|$, i.e., with $g$
a 1-Lipschitz function, with $|g'|\le1$. This ensures, by definition,
that $|\Delta\varphi|\le|\Delta\Lambda|$ for all
$\mathbf r_1$, $\mathbf r_2$. It is not strict, otherwise we would be set, but since
$0\le x\le y<\pi/2\implies\sin^2(x)\le\sin^2(y)<\sinh^2(y)$ (for
$y\neq0$, with $x=|\Delta\varphi|/2$ and $y=|\Delta\Lambda|/2$) then
as long as $|\Delta\Lambda|<\pi$, we have the iff condition for CSI
violation.  Now the case $|\Delta\Lambda|\ge\pi$ is even more
straightforward as we do not need the Lipschitz condition, since we always have
$\sinh^2(\Delta\Lambda/2)\ge\sinh^2(\pi/2)\approx5.30>1\ge\sin^2(\Delta\varphi/2)$
and therefore CSI are violated again. We have established, therefore,
the following theorem:

For $\varphi=g(\Lambda)$ a 1-Lipschitz function, the CSI of the Fock
  pair~$\left|1_a,1_b\right\rangle$ are violated
\emph{everywhere} except at the set
$\{\Lambda(\mathbf r_1)=\Lambda(\mathbf r_2)\}$ which includes at
least $\boldsymbol{r}_1=\boldsymbol{r}_2$ and necessarily other points
but that can be of measure zero.

The set of saturation
  $S\equiv\{(\mathbf r_1,\mathbf r_2):\Lambda(\mathbf r_1)=\Lambda(\mathbf r_2)\}$
  has zero measure iff no level set of~$\Lambda$ has positive area:
  for each~$\mathbf r_1$, the points~$\mathbf r_2$ of no violation are
  its level set, while a level set of area~$A>0$ would provide pairs of
  measure~$A^2$. Violation thus fails to be almost everywhere only if
  $|\phi_b/\phi_a|$ is constant over a region, the extreme case being
  LG$_{\pm\ell}$, where it is constant over the whole plane.

Otherwise, CSI are violated almost everywhere. We provide an example in
the next Section as we can further constrain such case to display
still other properties, such as uniform intensity.

\subsection{A uniform field violating almost everywhere}
\label{sec:0Hbi5R}

A uniform bimodal field further satisfies
$|\phi_a(\mathbf r)|^2+|\phi_b(\mathbf r)|^2=\mathrm{const}$. We show
that such a field exists that can violate CSI almost everywhere by exhibiting
an example, albeit mathematically contrived.  Let us take as our two
modes:
\begin{equation}
  \label{eq:0HGjZR}
  \phi_a(x,y)\equiv\frac{\sqrt2}{\sqrt{1+e^{2\Lambda(x)}}},\quad\text{and}\quad \phi_b(x,y)\equiv\phi_a(x,y)\;e^{(1+i)\Lambda(x)}
\end{equation}
where $\Lambda$, we remind, is
$\Lambda(\mathbf{r})\equiv\ln\big|\phi_b(\mathbf{r})/\phi_a(\mathbf{r})\big|$
so here we are making a self-referential definition, and one can check
that the log of the modulus of their ratio produces $\Lambda$ again
(the complex exponential goes with the modulus and the log then
evaluates $e^\Lambda$). Note that there is only $x$ dependence in the
amplitude, but we are looking for a uniform field anyway---and indeed
$|\phi_a|^2+|\phi_b|^2=2$ everywhere---so invariance of $y$ is
ensuring even more constraints. Now for $\Lambda$, one can find:
\begin{equation}
  \label{eq:0HcSLR}
  \Lambda(x)\equiv\operatorname{arcsinh}\!\big((2x-1)\sinh\pi\big)\,.
\end{equation}
The arcsinh is chosen to ensure orthonormality of the modes, since, using $e^{\Lambda}/(1+e^{2\Lambda})=1/(2\cosh\Lambda)$,
\begin{equation}
  \label{eq:0HJO9R}
  \int_0^1\!\!\int_0^1\phi_a^*\phi_b\,dx\,dy=\int_0^1\frac{dx}{\cosh\Lambda(x)}e^{i\Lambda(x)}=\frac{1}{2\sinh\pi}\int_{-\pi}^{\pi}e^{i\Lambda}\,d\Lambda=0\,.
\end{equation}
Since $\Lambda$ is real, $\theta_a=0$ and $\theta_b=\Lambda$ so that
$\varphi=\Lambda$, i.e.,
  $\Delta\varphi=\Delta\Lambda$, and that is the 1-Lipschitz
criterion of Sec.~\ref{sec:0HXcWR}. Therefore CSI are violated
everywhere except on the set
$\{\Lambda(\mathbf r_1)=\Lambda(\mathbf r_2)\}$ but this is simply the
set where $x_1=x_2$, which is a cube in the hypervolume of dimension
4, and a cube has four-dimensional volume zero.

\begin{figure}[htbp]
  \centering
  \includegraphics{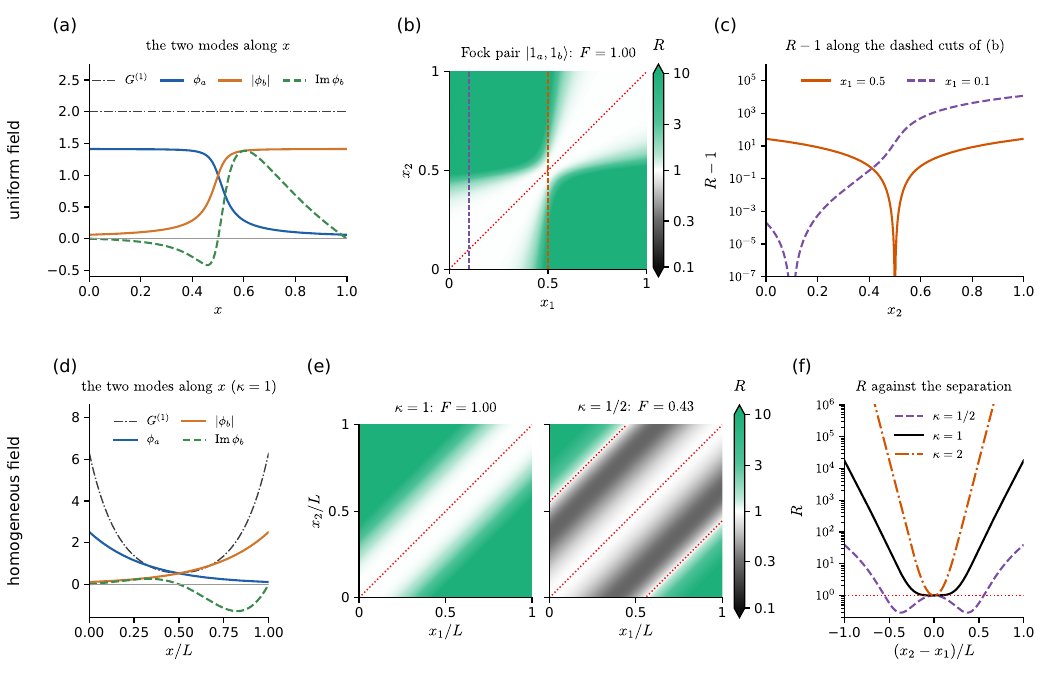}
  \caption{Bimodal uniform field violating CSI almost everywhere
    (top row) and bimodal homogeneous field (bottom row).
      (a)~The two modes of Eq.~(\ref{eq:0HGjZR}) along~$x$ and the
      intensity $G^{(1)}=|\phi_a|^2+|\phi_b|^2$, which is constant.
      (b)~$R$ between the positions $x_1$, $x_2$ of the two detectors,
      whatever their~$y$, with the colors of Fig.~\ref{fig:0Hk2qR};
      all the detected pairs violate ($F=1$). (c)~$R-1$ on a
      logarithmic scale along the two dashed cuts of~(b): it is
      positive everywhere and vanishes only at $x_2=x_1$. (d)~The two
      modes of Eq.~(\ref{eq:0HyBXR}) for $\kappa\equiv kL/2\pi=1$,
      with the bathtub profile of~$G^{(1)}$. (e)~$R$ for $\kappa=1$,
      where the CSI are violated everywhere off the diagonal, and for
      $\kappa=1/2$, where they hold in the band $|x_2-x_1|<0.55L$
      around it. (f)~$R$ depends on the separation only, shown for
      three values of~$\kappa$.}
  \label{fig:0HdLOR}
\end{figure}

Therefore, we have exhibited a two-mode uniform field which violates
CSI almost everywhere (in all cases, except where the CS inequalities
saturate by construction).  The modes and the violation are
  shown in the top row of Fig.~\ref{fig:0HdLOR}. The sum of the two modes is what is
uniform. Each varies in $x$ (not in $y$) and they compensate. This is
only true at the plane where the fields are thus defined. In a beam,
they will distort, not being eigenmodes of the paraxial propagator.

Note that we do not even need to refer to the Lipschitz condition in this explicit case, we can also check directly that since both $\Delta\Lambda$ and $\Delta\varphi$ are the same $\Lambda(x_2)-\Lambda(x_1)$, the iff criterion reads
\begin{equation}
  \label{eq:0Ht2DR}
  \sinh^2\!\left(\frac{\Delta\Lambda}{2}\right)>\sin^2\!\left(\frac{\Delta\Lambda}{2}\right)
\end{equation}
which, for $\Delta\Lambda\neq0$, is always true since $\sinh|x|>|x|\ge|\sin x|$.

\subsection{Uniform and homogeneous: no violation}
\label{sec:0HTD7R}

Following the previous Section, we now turn to homogeneous violation,
i.e., invariant by translation of the detectors. We will show,
however, that one cannot have CSI violation for a bi-modal field
in the Fock pair~$\left|1_a,1_b\right\rangle$ that
is \emph{both} uniform and homogeneous. 
Indeed, homogeneity, i.e.,
$G^{(2)}(\mathbf r_1,\mathbf r_2)$ depending only on
$\mathbf{r}_1-\mathbf{r}_2$ alone, forces
$|\phi_a(\mathbf{r})\phi_b(\mathbf{r})|=c$ a constant. Indeed, since
$\Psi^{(2)}(\mathbf r,\mathbf r)=2\phi_a(\mathbf r)\phi_b(\mathbf r)$,
then
$G^{(2)}(\mathbf r,\mathbf r)=|\Psi^{(2)}(\mathbf r,\mathbf
r)|^2=4|\phi_a\phi_b|^2$ and since
$G^{(2)}(\mathbf{r}_1,\mathbf{r}_2)=\mathscr{G}(\mathbf{r}_1-\mathbf{r}_2)$,
then $G^{(2)}(\mathbf{r},\mathbf{r})=\mathscr{G}(\mathbf{0})$ pinning the value
of $|\phi_a\phi_b|$ (to the square root of this over 4).

On the other hand, uniformity, pins
$|\phi_a|^2+|\phi_b|^2=\text{const}$. But sum and product both constant
means $|\phi_a|$ and $|\phi_b|$ are themselves constant, so
uniformity+homogeneity$\implies\Delta\Lambda=0$. And this invalidates
the condition for CSI violations anywhere.

\subsection{A homogeneous field violating everywhere}
\label{sec:0HELTR}

All three properties---uniformity, homogeneity and violation---cannot be
combined. We relax the demand for uniformity, and show that a
homogeneous everywhere violating bi-modal field is possible, again by
providing an explicit example, namely, one which has the shape of a
bathtub with $G^{(1)}=2c\cosh k(x-L/2)$ over $x\in[0,L]$
(translational over $y$), see Fig.~\ref{fig:0HdLOR}(d). The violation
is \emph{everywhere} on $(0,L]$ iff $k\ge2\pi/L$ (it is only somewhere
otherwise).  We work on the domain $[0,L]^2$, and thus now consider:
\begin{equation}
  \label{eq:0HyBXR}
  \phi_a(\mathbf{r})\equiv\sqrt c\,e^{-k(x-L/2)/2},\qquad \phi_b(\mathbf{r})\equiv\sqrt c\,e^{+k(x-L/2)/2}\,e^{2\pi ix/L}
\end{equation}
also only $x$-dependent. Then, we can check that:
\begin{equation}
  \label{eq:0HnUiR}
  \Lambda=k(x-L/2)\quad\text{and}\quad \varphi=2\pi x/L
\end{equation}
and also that
\begin{equation}
  \label{eq:0HcWmR}
  \Psi^{(2)}(\mathbf r_1,\mathbf r_2)=2c\,e^{i\pi(x_1+x_2)/L}\cosh\!\Big[(k+2\pi i/L)\tfrac{x_2-x_1}{2}\Big]
\end{equation}
so that, from $|\cosh(a+ib)|^2={1\over2}\big(\cos(2b)+\cosh(2a)\big)$:
\begin{equation}
  \label{eq:0HjR0R}
  G^{(2)}(\mathbf r_1,\mathbf r_2)=|\Psi^{(2)}(\mathbf r_1,\mathbf r_2)|^2=2c^2\big[\cosh(k\delta)+\cos(2\pi\delta/L)\big],
\end{equation}
depends on  $\delta\equiv x_2-x_1$ alone, and thus on $\mathbf{r}_2-\mathbf{r}_1$ alone. This is homogeneous.

Now for the violation: $G^{(2)}(0)=4c^2$ so that we get the violation $G^{(2)}(\boldsymbol\delta)>G^{(2)}(0)$ iff $\cosh(k\delta)+\cos(2\pi\delta/L)>2$. Interestingly, this looks very similar to the iff statement $\cosh\Delta\Lambda+\cos\Delta\varphi>2$. We can choose $k$ so let us define $\kappa\equiv kL/2\pi$ and also $s\equiv 2\pi\delta/L\in(0,2\pi].$ The condition for violation becomes $\cosh(\kappa s)+\cos s>2$ but since
\begin{equation}
  \label{eq:0H1i2R}
  \cosh s+\cos s=2\sum_{n\ge0}\frac{s^{4n}}{(4n)!}=2+\frac{s^4}{12}+\frac{s^8}{20160}+\cdots
\end{equation}
then we have violation of CSI for all $s$, i.e., everywhere on
$(0,L]$. Reciprocally, if $\kappa<1$, there is a region of no
violation, which we can see from the series expansion
$\cosh(\kappa s)+\cos
s-2=\frac{s^2}{2}\big(\kappa^2-1\big)+\frac{s^4}{24}\big(\kappa^4+1\big)+O(s^6)$. The
leading term is strictly negative, so there exists $s_0>0$ with
$\cosh(\kappa s)+\cos s<2$ on $(0,s_0]$, i.e., a whole interval
around the diagonal where $G^{(2)}(\delta)<G^{(2)}(0)$, i.e., CSI are
satisfied (and exhibiting bunching).  This thus provides quite a
flexible homogeneous beam that can violate wholly or partly the CSI.

We have considered all variations of interest (a homogeneous, uniform
but non-violating field is trivial) to arrive at the conclusions that
$\text{uniform }G^{(1)}\ \wedge\ \text{homogeneous }G^{(2)}\ \wedge\
\text{rank }2\ \Longrightarrow\ \text{CSI never violated}$, for
  the Fock pair~$\left|1_a,1_b\right\rangle$. 

\section{Time and polarization}
\label{sec:0HxdSR}

We now briefly touch upon how time and polarization alter the picture
for the Fock pair in two orthogonal spatial modes.

\subsection{Temporal correlations}
\label{subsec:csi-time}

Time enters the problem in much the same way as space. For modes of
frequencies~$\omega_a$ and~$\omega_b$ decaying at rates~$\kappa_a$
and~$\kappa_b$, respectively, we now have
$\alpha_i=\phi_a(\mathbf r_i)e^{-(i\omega_a+\kappa_a/2)t_i}$ and
$\beta_i=\phi_b(\mathbf r_i)e^{-(i\omega_b+\kappa_b/2)t_i}$, up to
normalization factors. Calling $\tau\equiv t_2-t_1$,
$\Delta\omega\equiv\omega_b-\omega_a$ and
$\Delta\kappa\equiv\kappa_b-\kappa_a$, we obtain, for the ratio of
the two amplitudes~$p$ and~$q$,
\begin{equation}
  \frac pq=e^{\Delta\Lambda+i\Delta\varphi}
  e^{-(\Delta\kappa/2+i\Delta\omega)\tau}\,.
\end{equation}
Therefore, all the results for the Fock pair with identical
polarizations get straightforwardly generalized to detections at
different times through the replacements
\begin{equation}
  \label{eq:0HnouR}
  \begin{aligned}
    \Delta\Lambda&\longrightarrow\Delta\Lambda_\mathrm{eff}
    \equiv\Delta\Lambda-\frac{\Delta\kappa}{2}\tau\,,\\
    \Delta\varphi&\longrightarrow\Delta\varphi_\mathrm{eff}
    \equiv\Delta\varphi-\Delta\omega\tau\,.
  \end{aligned}
\end{equation}
Unequal frequencies and lifetimes act on the CSI much as changes of
relative phase and amplitude in space, still with a competition
between them (phase/frequency against vs amplitude/lifetime in
favour). One conceptual twist is that one can now violate the CSI at a
single point: for $\mathbf r_1=\mathbf r_2$, Eq.~(\ref{eq:0IirY})
becomes
\begin{equation}
  \label{eq:csi-pure-time}
  \sqrt R=\frac{\cosh(\Delta\kappa\tau/2)+\cos(\Delta\omega\tau)}{2}\,.
\end{equation}
For modes with the same lifetime, the temporal beats yield
$R=\cos^4(\Delta\omega\tau/2)\leq1$, much as the azimuthal phase of
the opposite vortices of Sec.~II~C. For modes with the same frequency,
on the other hand, $R=\cosh^4(\Delta\kappa\tau/4)>1$ at any nonzero
delay if their lifetimes differ. At small delays,
$R=1+\frac12[(\Delta\kappa/2)^2-\Delta\omega^2]\tau^2+O(\tau^4)$, so
one needs $|\Delta\kappa|/2>|\Delta\omega|$ for violation to second
order. At equality, $|\Delta\kappa|/2=|\Delta\omega|\neq0$, violation persists to
fourth order, $R-1=(\Delta\omega\tau)^4/12+O(\tau^8)$. In fact,
$|\Delta\kappa|/2\geq|\Delta\omega|$, with $\Delta\kappa\ne0$,
suffices at \emph{all} nonzero delays. Below this threshold one can
wait for the phase to come back into alignment,
$\Delta\omega\tau=2n\pi$, when any nonzero amplitude contrast
suffices. This is shown in Fig.~\ref{fig:csi-time-pol}(a), where the
CSI hold below the red curve
$|\Delta\kappa|/(2|\Delta\omega|)=2\operatorname{arcsinh}|\sin(\Delta\omega\tau/2)|/|\Delta\omega\tau|$. As
previously mentioned, they saturate at zero delay. For unequal
lifetimes, the largest violations are found at long delays, when the
photons are scarce: at fixed first detection time and position, for
$\tau\geq0$,
$G^{(2)}_{12}/G^{(2)}_{11}=e^{-(\kappa_a+\kappa_b)\tau/2}\sqrt R$,
which goes to zero even as $R$ grows without bound, much as for the
vortices in Fig.~\ref{fig:0YC13}.

For the LG modes of Sec.~II~C, the effective contrasts are
\begin{equation}
  \label{eq:0HW8MR}
  \begin{aligned}
    \Delta\Lambda_\mathrm{eff}&=(|\ell_b|-|\ell_a|)\rho
       -\frac{\Delta\kappa}{2}\tau\,,\\
    \Delta\varphi_\mathrm{eff}&=(\ell_b-\ell_a)\Delta\theta
       -\Delta\omega\tau\,,
  \end{aligned}
\end{equation}
where $\rho\equiv\ln(r_2/r_1)$ as before. For LG$_1$ and LG$_{-2}$,
the CSI at equal azimuth thus hold in a band about
$\rho=\Delta\kappa\tau/2$, with half-width
$2\operatorname{arcsinh}|\sin(\Delta\omega\tau/2)|$, shown in
Fig.~\ref{fig:csi-time-pol}(c). In the neighborhood of the origin, the
separatrices are the two straight lines
$\rho=(\Delta\kappa/2\pm\Delta\omega)\tau$. Away from the origin, the
exact band is narrower than the quadratic approximation would
suggest. At a given delay, on the other hand, the effect is to
translate the whole map of Fig.~\ref{fig:0YC13}(c) in~$\rho$ by
$\Delta\kappa\tau/2$ and in $\Delta\theta$ by $-\Delta\omega\tau/3$,
as seen in Fig.~\ref{fig:csi-time-pol}(d). If the mode that is
relatively stronger at the later detection has the shorter lifetime,
the amplitude contrast is at first reduced.  A time delay can thus
bring a pair of points out of a region of spatial violation, or into
one.

The BI follow in the same way for identical polarizations, each
observer now recombining the light collected at~$\mathbf r_1$ with
that collected at~$\mathbf r_2$ a delay~$\tau$ later, as in Franson's
interferometer~\cite{franson89a}. Besides Eq.~(\ref{eq:0HnouR}), the
contrasts of the product of the modes, Eq.~(\ref{eq:0nk1q}), are
replaced according to
\begin{equation}
  \label{eq:0nP71}
  \Delta\Lambda_+\longrightarrow\Delta\Lambda_+-\frac{\kappa_a+\kappa_b}{2}\tau\,,\qquad
  \Delta\varphi_+\longrightarrow\Delta\varphi_+-(\omega_a+\omega_b)\tau\,,
\end{equation}
in Eqs.~(\ref{eq:0naZS}) and~(\ref{eq:0nYqP}). Unlike the CSI, the BI
thus also involve the sums of the decay rates and of the frequencies:
the decay unbalances the two amplitudes for pair localization, which
reduces~$|S|_{\max}$ unless it is compensated in space, while~$|S|$
for fixed settings oscillates with the delay at the sum of the
frequencies.

\subsection{Polarization and exchange symmetry}
\label{subsec:csi-polarization}

At equal times, let us now allow for an arbitrary polarization state
of the photons in~$a$ and~$b$. For a joint polarization
state $\ket{\chi}=\sum_{\sigma,\sigma'}c_{\sigma\sigma'}\ket{\sigma,\sigma'}$,
with $\sigma,\sigma'=H,V$ referring to the two modes, the amplitude
for detecting polarizations~$\sigma_1$ and~$\sigma_2$ is
$p c_{\sigma_1\sigma_2}+q c_{\sigma_2\sigma_1}$. If we do not resolve
polarization, summing the four squared moduli gives
\begin{equation}
  \label{eq:csi-pol-G}
  G^{(2)}_\eta=|p|^2+|q|^2+2\eta\operatorname{Re}(pq^*)\,,\qquad
  \eta=\Tr(\rho_\mathrm{pol}S)\,,
\end{equation}
where $S\ket{\sigma,\sigma'}=\ket{\sigma',\sigma}$ is the exchange of
polarizations and
$\rho_\mathrm{pol}=\ketbra{\chi}{\chi}$ for a pure state (the formula
also holds for mixtures). Since $S$ has eigenvalues $\pm1$,
$\eta\in[-1,1]$ is the difference of the weights of the symmetric and
antisymmetric polarization components. In particular,
$G^{(2)}_\eta=\frac{1+\eta}{2}|p+q|^2+\frac{1-\eta}{2}|p-q|^2$.  For
product polarizations $\eta$ is their squared overlap, hence
$\eta=\cos^2\chi$ for linear polarizations at an
angle~$\chi$, from $\eta=1$ for identical to $\eta=0$ for orthogonal
polarizations.  Negative~$\eta$ requires entanglement: the family
$(\ket{HV}+e^{i\nu}\ket{VH})/\sqrt2$ has $\eta=\cos\nu$, ranging from
the symmetric state to the singlet, with $\eta=-1/2$ at
$\nu=2\pi/3$. At $\nu=\pi/2$, the exchange term vanishes as for
$\ket{HV}$.

Relative to the coincidences in the absence of exchange,
$G^{(2)}_0=|p|^2+|q|^2$, one has
\begin{equation}
  \label{eq:csi-pol-relative}
  \frac{G^{(2)}_\eta}{G^{(2)}_0}
  =1+\eta\frac{\cos\Delta\varphi}{\cosh\Delta\Lambda}\,.
\end{equation}
Since the geometric mean of the diagonal rates is
$\sqrt{G^{(2)}_{\eta,11}G^{(2)}_{\eta,22}}=2(1+\eta)|pq|$,
the classical bound in these units is
$(1+\eta)/\cosh\Delta\Lambda$. In particular, even with $\eta=0$,
the Fock pair violates wherever the two amplitudes differ in modulus.
For $\eta>-1$ and nonzero diagonal rates,
$\sqrt{R_\eta}=(\cosh\Delta\Lambda+\eta\cos\Delta\varphi)/(1+\eta)$,
which decreases with~$\eta$ since
$\partial_\eta\sqrt{R_\eta}=(\cos\Delta\varphi-\cosh\Delta\Lambda)/(1+\eta)^2\leq0$:
exchange favors the coincidences at the same point more than those
between the two points, as far as the violation is concerned.

This is most striking for the opposite vortices, LG$_1$ and LG$_{-1}$,
which do not violate at all with identical polarizations. Since
$\Delta\Lambda=0$, the bound just obtained is~$1+\eta$ and
$G^{(2)}_\eta/G^{(2)}_0=1+\eta\cos(2\Delta\theta)$. At equal radii,
$G^{(2)}_0$ is independent of the angle and the two diagonal rates
are equal. Thus, in Fig.~\ref{fig:csi-time-pol}(b), one has to compare
each curve to its own value at $\Delta\theta=0$: with positive
exchange, no curve exceeds it, while with negative exchange, it is
the minimum of the curve. For instance, at $\Delta\theta=\pi/2$,
there are no coincidences for $\eta=1$, whereas $\eta=-1/2$ yields
$R_{-1/2}=9$, with the very same one-photon intensity.

The singlet ($\eta=-1$) fermionizes the spatial amplitude:
$G^{(2)}_{-1}=|p-q|^2$ and $G^{(2)}_{-1,ii}=0$. Every coincidence then
violates Eq.~(\ref{eq:0IE0L}) and the ratio~$R_{-1}$ is undefined. The
spatial and polarization amplitudes are both antisymmetric, the total
state bosonic. This also lifts the restriction of Sec.~III~D on
uniform and homogeneous fields: two orthogonal plane waves of equal
moduli give coincidences proportional to
$1+\eta\cos[(\mathbf k_b-\mathbf k_a)\cdot(\mathbf r_2-\mathbf r_1)]$,
violating for $\eta<0$ wherever the cosine differs from one. The
field, however, is no longer scalar as in Sec.~III~D.

\subsection{Combined spatiotemporal and polarization effects}
\label{subsec:csi-combined}

Including both time and polarization, Eq.~(\ref{eq:0HnouR}) gives
\begin{equation}
  \label{eq:0H3b1R}
  \sqrt{R_\eta}=\frac{\cosh(\Delta\Lambda-\frac{\Delta\kappa}{2}\tau)
    +\eta\cos(\Delta\varphi-\Delta\omega\tau)}{1+\eta}\,,
\end{equation}
for $\eta>-1$, away from the nodes. The condition for violation is
then
\begin{equation}
  \label{eq:0HqshR}
  \sinh^2\left(\frac{\Delta\Lambda_\mathrm{eff}}2\right)
   >\eta\sin^2\left(\frac{\Delta\varphi_\mathrm{eff}}2\right)\,.
\end{equation}
As in Sec.~II~A, bringing the phases into alignment,
$\Delta\varphi_\mathrm{eff}=0\bmod2\pi$, leaves any amplitude contrast
to violate the CSI. With time and polarization, one can also violate
when the delay compensates the amplitude contrast,
$\Delta\Lambda_\mathrm{eff}=0$, provided $\eta<0$ and the effective
phase is nonzero modulo~$2\pi$. The phase then works towards violation
and the amplitude threshold
$|\Delta\Lambda_\mathrm{eff}|>2\operatorname{arcsinh}\sqrt\eta$ for
violation at any phase ($\eta>0$) has no counterpart for $\eta<0$.
For the singlet, the diagonal rates vanish as before. In short, time
only shifts the two contrasts, while polarization decides which side
the phase is on: against the violation for $\eta>0$, as with identical
polarizations though less so as $\eta$ decreases, on neither side for
$\eta=0$, and with the violation for $\eta<0$, when the CSI hold only
where both contrasts are compensated.

\begin{figure}[!t]
  \centering
  \includegraphics[width=\linewidth]{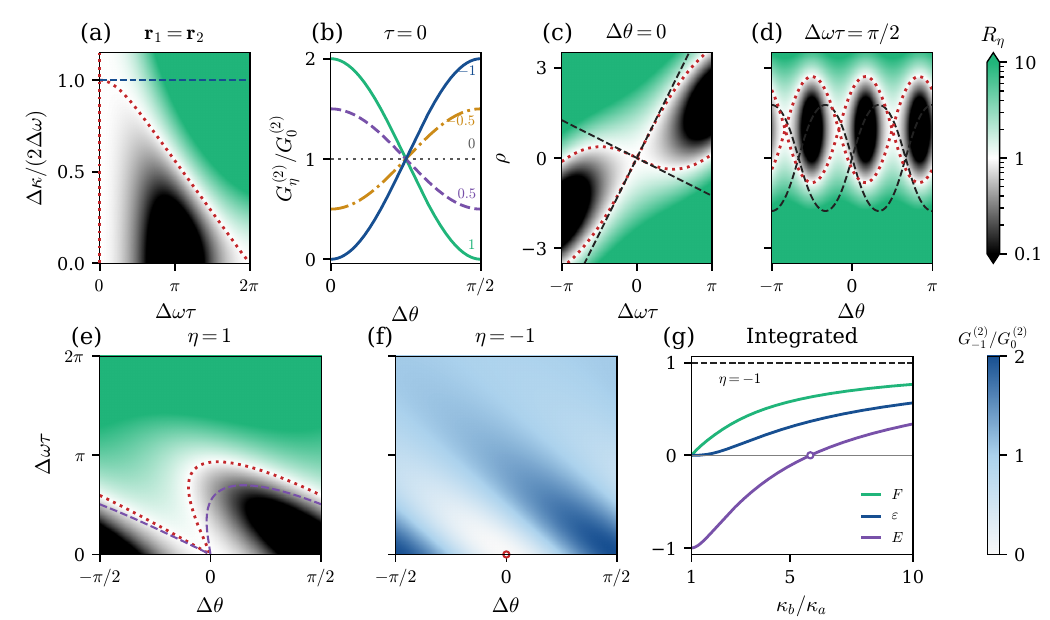}
  \caption{CSI in time and polarization for the Fock pair.
    (a)~$R$ at one position, with identical polarizations, as a
    function of delay and of the ratio of the rates of change of
    amplitude and phase. Dotted red: separatrix $R=1$ (violation
    above); dashed blue: its small-delay limit, unity. At zero delay (vertical dotted red line)
    the CSI saturate. (b)~LG$_1$ and LG$_{-1}$ at equal radii and equal
    times: coincidences relative to those without exchange, for the
    indicated values of~$\eta$. The classical bound is the value of
    each curve at~$\Delta\theta=0$.
    (c,d)~LG$_1$ and LG$_{-2}$ with identical polarizations.
    (c)~The radial contrast and delay at equal azimuth: red dotted,
    $R=1$; black dashed, the two tangents at the origin (local limit).
    (d)~The spatial map at $\Delta\omega\tau=\pi/2$, with the
    nonviolating band translated by~$0.3\pi$ in~$\rho$ and by
    $-\pi/6$ in~$\Delta\theta$ from its position at zero delay
    (black dashed). (e,f)~LG$_1$ and LG$_{-1}$ at different times and
    azimuths, with equal radii. (e)~$R$ for $\eta=1$, with the
    separatrix in red dotted; purple dashed: separatrix for
    $\eta=1/2$, showing how the region of violation widens.
    (f)~The singlet, for which $R_{-1}$ is undefined: blue scale,
    $G^{(2)}_{-1}/G^{(2)}_0$, all nonzero values violating (red circle:
    saturation). In (c--f),
    $\Delta\kappa/(2\Delta\omega)=0.6$ and $\Delta\omega>0$.
    (g)~$F$, $\varepsilon$ and~$E$ for the opposite vortices, with
    identical polarizations, over all detected pairs in space and
    time. Circle: $E=0$ at $\kappa_b/\kappa_a=3+2\sqrt2$. The
    three quantities are unity for the singlet (black dashed).}
  \label{fig:csi-time-pol}
\end{figure}

For opposite vortices, time creates an amplitude contrast rather than
shifting an existing one, as in Fig.~\ref{fig:csi-time-pol}(d).  The
maxima follow $2\Delta\theta+\Delta\omega\tau=2n\pi$: the frequency
difference moves the coincidence pattern in angle at a
rate~$-\Delta\omega/2$, while the difference of lifetimes widens the
violating bands. For positive~$\eta$, all angles violate once
$|\Delta\kappa\tau|>4\operatorname{arcsinh}\sqrt\eta$. The
purple separatrix in Fig.~\ref{fig:csi-time-pol}(e) shows that
reducing exchange to~$1/2$ brings this about sooner. The singlet has
no such nonviolating bands [Fig.~\ref{fig:csi-time-pol}(f)]: in this
case
$G^{(2)}_{-1}/G^{(2)}_0=1-\cos\Delta\varphi_\mathrm{eff}/\cosh\Delta\Lambda_\mathrm{eff}$
and the CSI are violated wherever this ratio is nonzero. At long
delays, for unequal lifetimes, one of the amplitudes~$p$ and~$q$
dominates and the ratio tends to unity.

To quantify the violations over all detected pairs as in
Sec.~II~E, we include time in the integrations of
Eqs.~(\ref{eq:0YXMQ}) and~(\ref{eq:0YHEs}). For normalized exponential
profiles from the same time origin and complete collection, the
spatial overlap~$B$ in Eq.~(\ref{eq:0gXfh}) is multiplied by the
temporal overlap of the moduli, $2\sqrt{\kappa_a\kappa_b}/(\kappa_a+\kappa_b)$,
so that
\begin{equation}
  \label{eq:csi-time-E}
  E=1-(1+\eta)B^2\frac{4\kappa_a\kappa_b}{(\kappa_a+\kappa_b)^2}\,.
\end{equation}
For identical lifetimes and polarizations we recover $E=1-2B^2$.
For $\eta\leq0$ the excess is nowhere negative, so $\varepsilon=E$,
and for the singlet $F=\varepsilon=E=1$.

For the opposite vortices, these quantities are particularly simple.
Writing $2\varphi_\mathrm{v}$ for the half-width of the violating window in
effective phase, for $\eta>0$ one has
$\sin\varphi_\mathrm{v}=\sinh(|\Delta\kappa\tau|/4)/\sqrt\eta$ until the
window spans a whole period, after which $\varphi_\mathrm{v}=\pi/2$.
Integrating the coincidences over that window and the excess over
the bound gives, at a given delay,
\begin{equation}
  \label{eq:csi-time-F}
  \begin{aligned}
    F(\tau)&=\frac{2\varphi_\mathrm{v}}{\pi}+
       \frac{\eta\sin(2\varphi_\mathrm{v})}{\pi\cosh(\Delta\kappa\tau/2)}\,,\\
    \varepsilon(\tau)&=F(\tau)-
       \frac{2(1+\eta)\varphi_\mathrm{v}}{\pi\cosh(\Delta\kappa\tau/2)}\,.
  \end{aligned}
\end{equation}
The violating share of the pairs exceeds the angular fraction,
since violation occurs about the coincidence maxima. The frequency difference
translates these windows without changing their integrals. Integrating over the absolute delay
$u=|\tau|$, distributed as
$\kappa_a\kappa_b(e^{-\kappa_a u}+e^{-\kappa_b u})/(\kappa_a+\kappa_b)$,
we obtain Fig.~\ref{fig:csi-time-pol}(g). With $B=1$ and $\eta=1$,
any difference of lifetimes gives some violations, but one needs
$\kappa_b/\kappa_a>3+2\sqrt2$ (taking $\kappa_b\geq\kappa_a$) for
$E$ to be positive. For lifetimes differing by a factor of two, e.g.,
$23\%$ of the coincidences violate, but the excess is a mere $3\%$
and $E=-7/9$. As in the spatial case, the violations can be rather
widespread without being particularly strong.

\subsection{Local spacetime geometry}
\label{subsec:csi-local}

In Sec.~III~A, we sought  the directions in which to step from a given
point to violate the CSI. We can now also wait. With detections at
$(\mathbf r,t)$ and $(\mathbf r+\boldsymbol\delta,t+\tau)$, the
differential contrasts are
$\boldsymbol\delta\cdot\mathbf g-\Delta\kappa\tau/2$ and
$\boldsymbol\delta\cdot\mathbf k-\Delta\omega\tau$, where
$\mathbf g=\nabla\Lambda$ and $\mathbf k=\nabla\varphi$ as before.
The expansion of Eq.~(\ref{eq:0H3b1R}) gives
$R_\eta-1\simeq Q_\eta/(1+\eta)$, with
\begin{equation}
  \label{eq:csi-Q-st}
  Q_\eta(\boldsymbol\delta,\tau)=
  \left(\boldsymbol\delta\cdot\mathbf g-\tfrac{\Delta\kappa}{2}\tau\right)^2
  -\eta\left(\boldsymbol\delta\cdot\mathbf k-\Delta\omega\tau\right)^2\,.
\end{equation}
This is the spacetime counterpart of the quadratic form of
Sec.~III~A: $Q_1(\boldsymbol\delta,0)=|\boldsymbol\delta|^2
Q(\hat{\boldsymbol\delta})$. To quadratic order, the CSI are violated for $Q_\eta>0$.
The extension of the matrix~(\ref{eq:0HKUpR}) is
\begin{equation}
  \label{eq:csi-matrix-st}
  \mathbf Q_\eta=
  \begin{pmatrix}\mathbf g\\-\Delta\kappa/2\end{pmatrix}
  \begin{pmatrix}\mathbf g\\-\Delta\kappa/2\end{pmatrix}^{\mathsf T}
  -\eta
  \begin{pmatrix}\mathbf k\\-\Delta\omega\end{pmatrix}
  \begin{pmatrix}\mathbf k\\-\Delta\omega\end{pmatrix}^{\mathsf T}\,.
\end{equation}
For $\eta>0$, this generically still has a positive and a negative
eigenvalue, but now also a zero one, since its rank cannot exceed
two. The boundaries of the cone of violation are the two planes
$\boldsymbol\delta\cdot(\mathbf g\pm\sqrt\eta\,\mathbf k)
=(\Delta\kappa/2\pm\sqrt\eta\,\Delta\omega)\tau$. Their intersection
is the direction of simultaneous compensation of the two contrasts.
With independent contrasts, the nonviolating directions of the
quadratic form shrink to a plane for $\eta=0$ and to a line for
$-1<\eta<0$. The symmetry between opposite
steps, which was instrumental in Sec.~III~A, now relates
$(\boldsymbol\delta,\tau)$ to $(-\boldsymbol\delta,-\tau)$ rather than
the two opposite spatial steps at a given delay. For the singlet,
the corresponding expansion is $G^{(2)}_{-1}/G^{(2)}_0\simeq Q_{-1}/2$,
a sum of squares with no nonviolating sector at this order.

\begin{figure}[!t]
  \centering
  \includegraphics[width=\linewidth]{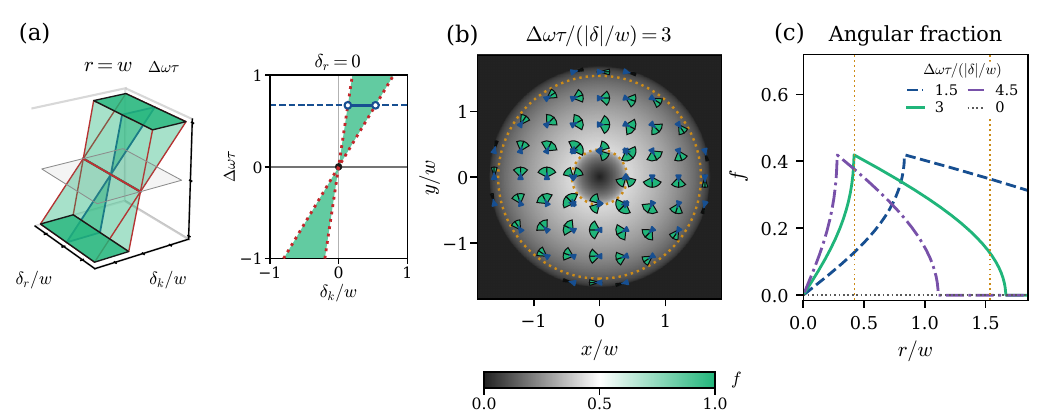}
  \caption{Local structure of the spacetime violation for LG$_1$ and
    LG$_{-1}$, with identical polarizations and
    $\Delta\kappa/(2\Delta\omega)=0.6$, $\Delta\omega>0$.
    (a)~Cone of violation at $r=w$, in the coordinates of radial
    separation~$\delta_r/w$, separation along the relative phase
    gradient~$\delta_k/w$, and delay~$\Delta\omega\tau$. Green:
    $Q_1>0$; red: the two boundary planes; gray: zero delay, where
    there is no violation. On the right, the cut~$\delta_r=0$
    (outlined in blue on the cone), with boundaries (red dotted)
    $\delta_k/w=(1\pm0.6)\Delta\omega\tau/2$. Blue dashed: a fixed
    delay; blue solid: the interval of spatial steps that violate
    at that delay (open circles: its endpoints). (b)~The violation
    field as in Fig.~\ref{fig:0YL5y}, now for a fixed ratio of delay
    to spatial separation, $\Delta\omega\tau/(|\boldsymbol\delta|/w)=3$.
    Background: fraction~$f$ of the spatial directions that violate;
    green sectors: these directions; blue arrows: the direction(s)
    of largest~$Q_1$ (the glyphs are drawn at a fixed scale). The
    arrows have heads since opposite spatial steps no longer violate
    alike. Orange dotted: the annulus holding $90\%$ of the one-photon
    intensity. The central node is excluded. (c)~$f$ as a function
    of radius for the indicated ratios of delay to separation.
    Green: the case shown in (b); gray dotted: equal times; orange
    dotted: the radii of the annulus in (b). The maxima of~$f$ occur
    where the two violating sectors meet, and the outer zeros where
    the spatial phase can no longer compensate the temporal one
    sufficiently for violation. All boundaries and sectors are in
    the quadratic limit.}
  \label{fig:csi-local-st}
\end{figure}

For the opposite vortices, $\mathbf g=0$ (same moduli) and the
phase gradient is azimuthal,
$\mathbf k=(\ell_b-\ell_a)\hat{\boldsymbol\theta}/r$. Writing
the spatial step as $\boldsymbol\delta\equiv\delta_r\hat{\mathbf r}+
\delta_k\hat{\mathbf k}$, with $\delta_r$ its radial component and
$\delta_k$ its projection onto the local wavevector direction
$\hat{\mathbf k}=\mathbf k/|\mathbf k|$ (clockwise for the pair
LG$_\pm1$), we have, in these coordinates:
\begin{equation}
  Q_\eta=(\Delta\kappa\tau/2)^2-\eta(2\delta_k/r-\Delta\omega\tau)^2\,.
\end{equation}
An azimuthal step can compensate the temporal phase,
$2\delta_k/r=\Delta\omega\tau$, leaving only the amplitude contrast.
There is thus a cone of spacetime violation for vortices that have
none in space and, for the parameters of Fig.~\ref{fig:csi-local-st}(a),
none locally in time either. The interval of azimuthal steps that
violate at a given delay (blue in the cut through the cone) extends
along the radial direction since $Q_\eta$ is independent of~$\delta_r$.

To map the local fraction~$f$ as in Fig.~\ref{fig:0YL5y}, we fix
the length of the spatial step~$|\boldsymbol\delta|$ relative to the
delay. With~$\psi$ its angle to~$\mathbf k$, the opposite vortices
for $\eta>0$ require
\begin{equation}
  \label{eq:csi-local-angle}
  \big||\boldsymbol\delta|\,|\mathbf k|\cos\psi-\Delta\omega\tau\big|
      <\frac{|\Delta\kappa\tau|}{2\sqrt\eta}\,.
\end{equation}
The allowed angles thus have their cosines between
$c_\pm=(\Delta\omega\tau\pm|\Delta\kappa\tau|/(2\sqrt\eta)) /
(|\boldsymbol\delta||\mathbf k|)$. Calling $c\equiv\cos\psi$, the
fraction of directions is
\begin{equation}
  \label{eq:csi-st-f}
  f=\frac1\pi\int_{(c_-,c_+)\cap(-1,1)}\frac{dc}{\sqrt{1-c^2}}\,.
\end{equation}
When both limits lie between~$-1$ and~$1$, this evaluates to
$(\arccos c_--\arccos c_+)/\pi$; when the intervals do not overlap,
$f=0$. Near the center of the donut, where $|\mathbf k|$ is large, a
small azimuthal component suffices and the two violating sectors are
nearly radial. Moving outwards, one needs larger and larger azimuthal
steps until the two sectors meet in the direction of $\mathbf k$ (for
positive $\Delta\omega\tau$), and then narrow and disappear, since
even a purely azimuthal step is not enough to compensate the temporal
phase. For $0<|\Delta\kappa|/2<\sqrt\eta|\Delta\omega|$ these two
radii are
$|\ell_b-\ell_a||\boldsymbol\delta|/(|\Delta\omega\tau|\pm
|\Delta\kappa\tau|/(2\sqrt\eta))$, respectively, i.e., $5w/12$ and
$5w/3$ for the case shown in Fig.~\ref{fig:csi-local-st}(b). These
give the cusp of the green curve in (c) and its outer zero.
Increasing the delay relative to the spatial step moves the pattern
inwards, as compared to where the photons are (orange annulus).

Averaging Eq.~(\ref{eq:csi-Q-st}) over the directions of a spatial
step of fixed length at a given delay yields
\begin{equation}
  \label{eq:csi-st-average}
  \langle Q_\eta\rangle=\frac{|\boldsymbol\delta|^2}{2}
   (|\mathbf g|^2-\eta|\mathbf k|^2)
   +\tau^2[(\Delta\kappa/2)^2-\eta\Delta\omega^2]\,.
\end{equation}
In Fig.~\ref{fig:csi-local-st}(b),
$\langle
Q_1\rangle$${}=-2|\boldsymbol\delta|^2/r^2-0.64(\Delta\omega\tau)^2$
(not shown) is negative throughout, despite the sectors of violation,
which did not exist for these vortices at equal times.

Beyond two modes and two photons, two remarks. For a classical field,
the matrix $[G^{(2)}(\mathbf r_i,\mathbf
r_j)]_{i,j=1}^n$ of the coincidences between any
$n$ points is positive semi-definite: its principal minors cannot be
negative. Those of order two are the CSI and the larger ones give
classical inequalities of higher
orders~\cite{shchukin05b,vogel08a,miranowicz10a}. A pair satisfies
them all, and thus violates no CSI anywhere, if the modulus
$|\Psi^{(2)}(\mathbf r_1,\mathbf
r_2)|$ of its two-photon amplitude is itself a positive semi-definite
kernel, i.e., if every matrix $[|\Psi^{(2)}(\mathbf r_i,\mathbf
r_j)|]_{i,j=1}^n$ is, since
$G^{(2)}=|\Psi^{(2)}|^2$ is then positive semi-definite too, by the
Schur product theorem.  With more than two modes, the natural tool is
the Takagi decomposition $\Psi^{(2)}=\sum_k\lambda_k w_k\otimes
w_k$ of the symmetric two-photon kernel~\cite{houde24a}, whose
rank---the Schmidt rank---counts the modes that matter; for
$N\ge3$ photons its analogue, the Waring decomposition
$\Psi^{(N)}=\sum_k c_k\,v_k(\mathbf r_1)\cdots v_k(\mathbf
r_N)$, has non-orthogonal
$v_k$, possibly more terms than there are modes and no guarantee of
uniqueness: two-photon physics is quite distinct from multiphoton
physics.

\section{Discussion and Conclusions}

Spatial photon correlations can be counterintuitive. One of their
landmark features---photon bunching---can be shown to arise from an
amalgamation paradox for classical states (such as thermal states) in
a purely classical picture, as opposed to intrinsic boson correlations
powered by coalescence and photon
indistinguishability~\cite{salazar26a,arXiv_karavelas26a}. In this
context, the violation of Cauchy--Schwarz and Bell inequalities is an important
aspect of spatial correlations as it establishes the breakdown of any
classical theory and confirms that photons get distributed in space
with delocalized cross-correlations that exceed their local
fluctuations, in a way that no classical and, in the case of BI, no
local hidden variable, picture can accommodate.

We have considered the case of the simplest structured quantum field:
that of two photons in two modes. For the Fock
pair~$\left|1_a,1_b\right\rangle$, we have provided a sufficient and
necessary condition (Eq.~(\ref{eq:0Ha0bR})) for CSI violation between
two points in space, which compares the variation of the two modes'
amplitudes at these two points to the variation of their relative
phases.  Changes in amplitude always work towards the violation while
the phase opposes it. As a result, vortices of opposite charges never
violate the CSI while dipoles do between most pairs of points,
although both span the same space with the same intensity. For the BI,
with measurements adapted to each pair of points, both work towards
the violation and either one suffices, Eq.~(\ref{eq:0naZS}). Such a
choice of analyzers is part of a Bell test with no counterpart for the
CSI, taken between the two points as they are. With analyzers fixed
once and for all, as in our landscapes, the BI are violated over a
much smaller part of the maps than the CSI, and neither violation
implies the other: most of the region where the CSI are violated shows
no violation of the BI, which can in turn be violated where the CSI
are satisfied.  Other states of the two modes violate the CSI less,
and in particular, thermal states and random-phase coherent states do
not violate anywhere, their correlations being indeed always
attributable to confounding factors and averaging over heterogeneous
sets. Only entangled pairs can violate the CSI, for which entanglement
is not sufficient, while any pure entangled pair violates the BI, with
suitable analyzers, between two points where the modes differ, and for
the states without phase between the modes, a single
parameter~$\gamma$, fixed by the CSI ratio of the two modes
themselves, nests the regions of violation and suppresses them
altogether for $\gamma\ge1$ (which includes all classical states).

An important case underpins the whole theory, where one of the modes
has nodes, i.e., points of zero intensity. A detector placed at such a
point, by construction, only sees the other mode. With each detector
on a node of a different mode, the spatial CSI thus reduce to those of
the two modes themselves, $R=R_{ab}=1/\gamma^2$, the naked two-mode
structure, which is infinite for the Fock pair, for which a single
detector on a node already suffices. The BI are also violated
maximally there, $|S|=2\sqrt2$ for the Fock pair, but they need both
detectors on nodes. Such divergences are therefore no achievement of
the spatial structure, but a window onto the two structureless modes
themselves, where the correlations are largest.  Everywhere else, the
spatial extension impacts how much the detected pairs violate, and
whether large violations come with high coincidence rates. The
principles that rule the CSI of two modes carry over to their spatial
counterpart. In particular, the LG and HG bases, which provide the two
canonical (polar and cartesian) bases for Gaussian beams, give
qualitatively different violations of the inequalities from intensity
profiles that are nevertheless identical.  This can be traced back to
the quantum state: vortices and dipoles span the same space, but not
with the same state. For instance, with
$\mathrm{LG}_{\pm1}=(\mathrm{HG}_{10}\pm i\,\mathrm{HG}_{01})/\sqrt2$,
the vortex pair
$\left|1_{+1},1_{-1}\right\rangle=(\left|2_{10}\right\rangle+\left|2_{01}\right\rangle)/\sqrt2$,
never violates the CSI, while the dipole pair
$\left|1_{10},1_{01}\right\rangle=(\left|2_{+1}\right\rangle-\left|2_{-1}\right\rangle)/(i\sqrt2)$
violates them in most places. Yet the two cannot be told apart at
first order: with one photon in each of two orthonormal modes of the
same space, they have the same $G^{(1)}(\mathbf r_1,\mathbf r_2)$,
which a unitary transformation of the two modes leaves unchanged, and
thus the same intensity, the donut~$2|\mathrm{LG}_1|^2$. This holds
for any charge: the cosine and sine combinations of
$\mathrm{LG}_{\pm\ell}$, $c\propto\cos\ell\theta$ and
$s\propto\sin\ell\theta$, give a pair $\left|1_c,1_s\right\rangle$
with the same donut as the vortex pair
$\left|1_{+\ell},1_{-\ell}\right\rangle$, which never violates,
whereas $\left|1_c,1_s\right\rangle$ violates the CSI between $93\%$
of its detected pairs whatever~$\ell$. A violation in a structured
beam is thus no mere reflection of its bright and dark regions---a
single mode gives $R=1$ whatever its profile, and a uniform field can
violate almost everywhere---but of the two-photon state, and the modes
it is written in matter as much as how they are occupied. Not so for
the BI with suitable analyzers, whose violation is a property of the
pair whatever the modes it is written in.

We have also provided details of both the local and the global
structure of CSI violations. There is generically, around each point,
a cone of directions in which the CSI are violated. The BI have no
such local structure: between nearby points they are not violated at
all with fixed analyzers and, with suitable ones, in every direction
but to fourth order only in the separation. And while a two-mode field
can violate the CSI almost everywhere with a uniform intensity, or
everywhere and homogeneously, for the Fock pair it cannot do both at
once, in contrast to the structureless violations of SPDC
biphotons. Time and polarization provide a similar competition between
amplitude and phase: unequal lifetimes of the two modes act as an
amplitude contrast and the difference of their frequencies as a phase,
so that with a time delay the CSI can be violated at the same point in
space, even by vortices of opposite charges, which never violate them
at equal times. For the BI, a delay also brings in the sums of the
decay rates and of the frequencies. Polarization weights the exchange
term of the coincidences, down to the singlet, for which every
coincidence violates the CSI, even with a uniform and homogeneous
field.  The Bell landscapes illustrate another aspect of this
redistribution: bringing the two amplitudes for pair localization to
interfere, one can violate the BI maximally even where there is not a
single cross coincidence. With suitable analyzer settings, even
opposite vortices reach the quantum bound, although they never violate
the spatial CSI.

Photon correlations in space are still a fairly nascent field, despite
the considerable interest behind them for applications such as in
quantum imaging. From a fundamental quantum optical viewpoint, they
bring the considerable advantage of providing an image indeed of the
concepts that subtend them. The one picture we have provided is,
maybe, that of a redistribution of the two-mode correlations as their
photons get spread in space: it dilutes the violation of the CSI,
which is largest where the naked two-mode structure is recovered, but
gives the BI other routes to their largest violation, through the
coherence between localized pairs.

\begin{acknowledgments}
  We acknowledge support from the ``Spatial Quantum Optical Annealer
  for Spin Hamiltonians'' EU Research and Innovation Project
  \textsc{Heisingberg} under Grant Agreement No.~101114978.
\end{acknowledgments}

\bibliographystyle{naturemag}
\bibliography{sci,Books,arXiv}

\end{document}